\documentclass[longauth]{aa}

\usepackage{graphicx}
\usepackage{scalerel}

\usepackage[table]{xcolor}

\usepackage{txfonts}
\usepackage[pdfencoding=auto,psdextra]{hyperref}
\hypersetup{
    colorlinks=true,
    linkcolor=blue,
    filecolor=magenta,      
    urlcolor=blue,
    citecolor=blue
}

\usepackage[utf8]{inputenc}

\usepackage[switch, modulo]{lineno}
\let\linenumbers\nolinenumbers

\usepackage{euclid}
\newcommand*{\pdcTracklets}{16\,292\xspace}
\newcommand*{\pdcDetections}{54\,304\xspace}
\newcommand*{\pdcKnownTracklets}{11\,992\xspace}
\newcommand*{\pdcKnownDetections}{40\,199\xspace}
\newcommand*{\pdcKnownDetectionsPercent}{74.0\%\xspace}

\newcommand*{\pdcUnknownTracklets}{4300\xspace}
\newcommand*{\pdcUnknownTrackletsPercent}{26.4\%\xspace}
\newcommand*{\pdcUnknownDetections}{14\,105\xspace}
\newcommand*{\pdcUnknownDetectionsPercent}{26.0\%\xspace}
\newcommand*{\pdcKnownObjects}{2720\xspace}
\newcommand*{\pdcDetectionsPerKnownObject}{14.8\xspace}
\newcommand*{\pdcTrackletsPerSqDeg}{225\xspace}
\newcommand*{\pdcFourStreakTracklets}{5428\xspace}
\newcommand*{\pdcThreeStreakTracklets}{10\,864\xspace}
\newcommand*{\pdcProbeRemovedTracklets}{283\xspace}
\newcommand*{\pdcProbeRemovedVisits}{126\xspace}

\newcommand*{\pdcFalsePositiveTracklets}{22\xspace}
\newcommand*{\pdcFalsePositivePercent}{0.13\%\xspace}
\newcommand*{\pdcFalsePositiveUnknownPercent}{0.5\%\xspace}
\newcommand*{\pdcRecallVisits}{12\,744\xspace}
\newcommand*{\pdcRecallObjects}{2585\xspace}
\newcommand*{\pdcRecallFoundObjects}{2541\xspace}
\newcommand*{\pdcRecallFoundObjectsPercent}{98.3\%\xspace}
\newcommand*{\pdcRecallFoundVisits}{11\,181\xspace}
\newcommand*{\pdcRecallPercent}{87.7\%\xspace}
\newcommand*{\pdcRecallPercentUnc}{0.4\xspace}
\newcommand*{\pdcRecallPlateauPercent}{96.0\%\xspace}
\newcommand*{\pdcRecallHalfMag}{24.02\xspace}
\newcommand*{\pdcRecallHalfMagUnc}{0.06\xspace}
\newcommand*{\pdcRecallWidthMag}{0.60\xspace}
\newcommand*{\pdcRecallPreciseOrbitPlateauPercent}{96.0\%\xspace}
\newcommand*{\pdcRecallPreciseOrbitHalfMag}{24.12\xspace}
\newcommand*{\pdcRecallSlowVisits}{6779\xspace}
\newcommand*{\pdcRecallSlowObjects}{1488\xspace}
\newcommand*{\pdcRecallSlowHalfMag}{24.14\xspace}
\newcommand*{\pdcRecallSlowHalfMagUnc}{0.09\xspace}
\newcommand*{\pdcRecallSlowPreciseOrbitHalfMag}{24.18\xspace}
\newcommand*{\pdcRecallMidVisits}{4248\xspace}
\newcommand*{\pdcRecallMidObjects}{866\xspace}
\newcommand*{\pdcRecallMidHalfMag}{24.00\xspace}
\newcommand*{\pdcRecallMidHalfMagUnc}{0.14\xspace}
\newcommand*{\pdcRecallMidPreciseOrbitHalfMag}{24.05\xspace}
\newcommand*{\pdcRecallFastVisits}{1717\xspace}
\newcommand*{\pdcRecallFastObjects}{294\xspace}
\newcommand*{\pdcRecallFastHalfMag}{23.32\xspace}
\newcommand*{\pdcRecallFastHalfMagUnc}{0.05\xspace}
\newcommand*{\pdcRecallFastPreciseOrbitHalfMag}{23.41\xspace}
\newcommand*{\pdcRecallSlowMaxSpeed}{33\xspace}
\newcommand*{\pdcRecallFastMinSpeed}{50\xspace}
\newcommand*{\pdcRecallJplDroppedVisits}{327\xspace}

\newcommand*{\pdcRecallContestedVisits}{two\xspace}
\newcommand*{\pdcRecallBrightMissVisits}{20\xspace}
\newcommand*{\pdcRecallBrightMissObjects}{17\xspace}

\newcommand*{\pdcRecallBrightMissEdgeZone}{ten\xspace}
\newcommand*{\pdcRecallBrightMissStarSpike}{four\xspace}
\newcommand*{\pdcRecallBrightMissGalaxyBlend}{three\xspace}
\newcommand*{\pdcRecallBrightMissAstrometry}{two\xspace}
\newcommand*{\pdcRecallBrightMissCosmicRay}{one\xspace}
\newcommand*{\pdcSkybotQueryErrPosArcsec}{120\xspace}
\newcommand*{\pdcAstroDetections}{37\,326\xspace}
\newcommand*{\pdcAstroObjects}{2541\xspace}

\newcommand*{\pdcAstroOutlierPercent}{5.1\%\xspace}
\newcommand*{\pdcAstroDetScatterAlong}{35\xspace}
\newcommand*{\pdcAstroDetScatterAcross}{13\xspace}
\newcommand*{\pdcAstroVisitScatterAlong}{37\xspace}
\newcommand*{\pdcAstroVisitScatterAcross}{9\xspace}
\newcommand*{\pdcAstroVisitPairs}{8640\xspace}
\newcommand*{\pdcAstroVisitObjects}{2377\xspace}
\newcommand*{\pdcVisDelay}{9.64\xspace}
\newcommand*{\pdcPhotTracklets}{16\,286\xspace}
\newcommand*{\pdcPhotLeTracklets}{8418\xspace}
\newcommand*{\pdcPhotLeTrackletsPercent}{51.7\%\xspace}
\newcommand*{\pdcPhotLeMagErr}{0.03\xspace}
\newcommand*{\pdcPhotLeDitherScatter}{0.08\xspace}
\newcommand*{\pdcPhotLeDitherMinutes}{18\xspace}
\newcommand*{\pdcPhotLeBrightPercent}{94.4\%\xspace}
\newcommand*{\pdcPhotSdMinusLe}{0.35\xspace}
\newcommand*{\pdcPhotSdMinusLeScatter}{0.06\xspace}
\newcommand*{\pdcPhotSdMinusLeSpeedChange}{0.01\xspace}
\newcommand*{\pdcPhotLeVTracklets}{8018\xspace}
\newcommand*{\pdcPhotLeMinusV}{\ensuremath{-0.13}\xspace}
\newcommand*{\pdcPhotLeMinusVScatter}{0.18\xspace}
\newcommand*{\pdcPhotLeMinusVSpeedChange}{\ensuremath{-0.06}\xspace}
\newcommand*{\pdcPhotLeMinusVInner}{\ensuremath{-0.19}\xspace}
\newcommand*{\pdcPhotLeMinusVOuter}{\ensuremath{-0.07}\xspace}

\newcommand*{\pdcPhotLeFlaggedRows}{4351\xspace}
\newcommand*{\pdcPhotLeTotalCorr}{0.06\xspace}
\newcommand*{\pdcPhotLeTotalCorrErr}{0.01\xspace}
\newcommand*{\pdcNispTracklets}{8648\xspace}
\newcommand*{\pdcNispObjects}{2220\xspace}
\newcommand*{\pdcNispLeTracklets}{4724\xspace}
\newcommand*{\pdcNispDitherMinutes}{18\xspace}
\newcommand*{\pdcNispFlaggedPercent}{3.1\%\xspace}
\newcommand*{\pdcNispTrackletsY}{7076\xspace}
\newcommand*{\pdcNispObjectsY}{1896\xspace}
\newcommand*{\pdcNispMagErrY}{0.06\xspace}
\newcommand*{\pdcNispDitherScatterY}{0.11\xspace}
\newcommand*{\pdcNispPadovaMinusLeMeasurementsY}{3242\xspace}
\newcommand*{\pdcNispPadovaMinusLeY}{0.08\xspace}
\newcommand*{\pdcNispPadovaMinusLeScatterY}{0.06\xspace}
\newcommand*{\pdcNispTrackletsJ}{7536\xspace}
\newcommand*{\pdcNispObjectsJ}{2012\xspace}

\newcommand*{\pdcNispDitherScatterJ}{0.11\xspace}
\newcommand*{\pdcNispPadovaMinusLeMeasurementsJ}{3390\xspace}
\newcommand*{\pdcNispPadovaMinusLeJ}{0.08\xspace}
\newcommand*{\pdcNispPadovaMinusLeScatterJ}{0.07\xspace}
\newcommand*{\pdcNispTrackletsH}{6601\xspace}
\newcommand*{\pdcNispObjectsH}{1847\xspace}

\newcommand*{\pdcNispDitherScatterH}{0.13\xspace}
\newcommand*{\pdcNispPadovaMinusLeMeasurementsH}{2966\xspace}
\newcommand*{\pdcNispPadovaMinusLeH}{0.09\xspace}
\newcommand*{\pdcNispPadovaMinusLeScatterH}{0.07\xspace}
\newcommand*{\pdcSolarElongation}{\ang{95}\xspace}
\newcommand*{\pdcPhaseMin}{\ang{14.7}\xspace}
\newcommand*{\pdcPhaseMax}{\ang{59.5}\xspace}
\newcommand*{\pdcPhaseMedian}{\ang{22.5}\xspace}
\newcommand*{\pdcPhasePercentileFive}{\ang{17.3}\xspace}
\newcommand*{\pdcPhasePercentileNinetyFive}{\ang{30.4}\xspace}
\newcommand*{\pdcPhaseInner}{\ang{25.4}\xspace}
\newcommand*{\pdcPhaseOuter}{\ang{19.8}\xspace}
\newcommand*{\pdcPhaseMaxChange}{\ang{0.30}\xspace}
\newcommand*{\pdcClassFromSsodnetObjects}{135\xspace}
\newcommand*{\pdcPhotPillImages}{17\xspace}
\newcommand*{\pdcPhotPillFields}{five\xspace}
\newcommand*{\pdcPhotPillDetections}{148\xspace}
\newcommand*{\pdcPhotSdMinusPill}{0.22\xspace}
\newcommand*{\pdcPhotSdMinusPillScatter}{0.04\xspace}
\newcommand*{\pdcPhotPillControlPercent}{0.1\%\xspace}
\newcommand*{\pdcPhotPillCorrectedDetections}{1331\xspace}
\newcommand*{\pdcPhotSdMinusPillCorrected}{0.21\xspace}
\newcommand*{\pdcPhotPillTracklets}{56\xspace}
\newcommand*{\pdcPhotPillMinusLe}{0.11\xspace}
\newcommand*{\pdcPhotPillMinusLeScatter}{0.06\xspace}
\newcommand*{\pdcPhotPillSdMinusLe}{0.34\xspace}

\newcommand*{\pdcKnownMedianMag}{22.3\xspace}
\newcommand*{\pdcUnknownMedianMag}{23.7\xspace}
\newcommand*{\pdcUnknownMinusKnownMedianMag}{1.4\xspace}
\newcommand*{\pdcUnknownBrightTracklets}{145\xspace}
\newcommand*{\pdcUnknownFaintPercent}{79.1\%\xspace}
\newcommand*{\pdcUnknownHalfMag}{23.3\xspace}
\newcommand*{\pdcUnknownHalfMagV}{23.2\xspace}
\newcommand*{\pdcUnknownHalfToRecallMag}{0.8\xspace}
\newcommand*{\pdcUnknownBrighterThanHalfPercent}{19.6\%\xspace}
\newcommand*{\pdcKnownFainterThanHalfPercent}{9.8\%\xspace}
\newcommand*{\pdcUnknownHalfAboveKnownMedian}{1.1\xspace}
\newcommand*{\pdcUnknownHalfBelowUnknownMedian}{0.3\xspace}
\newcommand*{\pdcRedetPredictions}{74\,337\xspace}
\newcommand*{\pdcRedetTracklets}{16\,120\xspace}

\newcommand*{\pdcRedetChancePercent}{2.0\%\xspace}
\newcommand*{\pdcRedetExposureBright}{0.97\xspace}
\newcommand*{\pdcRedetExposureFaintA}{0.77\xspace}
\newcommand*{\pdcRedetExposureFaintB}{0.61\xspace}
\newcommand*{\pdcRedetThreeBright}{0.96\xspace}
\newcommand*{\pdcRedetThreeFaintA}{0.67\xspace}
\newcommand*{\pdcRedetThreeFaintB}{0.48\xspace}
\newcommand*{\pdcRedetLinkBright}{0.99\xspace}
\newcommand*{\pdcRedetLinkFaintA}{0.90\xspace}
\newcommand*{\pdcRedetLinkFaintB}{0.77\xspace}
\newcommand*{\pdcRedetAngleStopPercent}{48.9\%\xspace}
\newcommand*{\pdcRedetFluxRailStopPercent}{35.1\%\xspace}
\newcommand*{\pdcRedetFluxRailNarrowPercent}{71.7\%\xspace}

\newcommand*{\pdcRedetRecallMaxDiff}{0.06\xspace}
\newcommand*{\pdcRedetUnknownExposureGapA}{0.03\xspace}
\newcommand*{\pdcRedetUnknownExposureGapB}{0.03\xspace}
\newcommand*{\pdcRedetUnknownExposureGapC}{0.04\xspace}
\newcommand*{\pdcRedetUnknownLinkGapA}{0.00\xspace}
\newcommand*{\pdcRedetUnknownLinkGapB}{0.02\xspace}
\newcommand*{\pdcRedetUnknownLinkGapC}{0.00\xspace}
\newcommand*{\pdcRedetUnknownGapMin}{0.05\xspace}
\newcommand*{\pdcRedetUnknownGapMax}{0.07\xspace}
\newcommand*{\pdcRedetUnknownGapUnc}{0.04\xspace}
\newcommand*{\pdcRedetUnknownShiftMin}{0.1\xspace}
\newcommand*{\pdcRedetUnknownShiftMax}{0.2\xspace}
\newcommand*{\pdcRedetSelectionEstimate}{0.03\xspace}
\newcommand*{\pdcRotGateSplitTracklets}{1753\xspace}
\newcommand*{\pdcRotGatePairs}{114\xspace}
\newcommand*{\pdcRotGateSameSignPercent}{88.6\%\xspace}
\newcommand*{\pdcWidthCometZMin}{31\xspace}
\newcommand*{\pdcWidthCometZMax}{54\xspace}
\newcommand*{\pdcWidthCandidateZMin}{5\xspace}
\newcommand*{\pdcWidthCandidateZMax}{12\xspace}
\newcommand*{\pdcWidthCandidateRatioMin}{1.6\xspace}
\newcommand*{\pdcWidthCandidateRatioMax}{3.0\xspace}

\newcommand*{\pdcColorKnownIEY}{1478\xspace}
\newcommand*{\pdcColorKnownYJ}{1540\xspace}
\newcommand*{\pdcColorKnownJH}{1504\xspace}
\newcommand*{\pdcColorKnownThree}{1346\xspace}
\newcommand*{\pdcColorGoodThree}{1315\xspace}
\newcommand*{\pdcColorOutliers}{31\xspace}
\newcommand*{\gnbAccTrain}{77\%\xspace}
\newcommand*{\gnbAccTest}{85\%\xspace}
\newcommand*{\pdcColorUnknownIEY}{8\xspace}
\newcommand*{\pdcColorUnknownYJ}{18\xspace}
\newcommand*{\pdcColorUnknownJH}{45\xspace}

\newcommand*{\pdcColorKBO}{19\xspace}
\newcommand*{\pdcColorTaxoAll}{324\xspace}
\newcommand*{\pdcColorTaxoSel}{265\xspace}
\newcommand*{\pdcColorTaxoNew}{991\xspace}

\newcommand*{\pdcSlowObjects}{34\xspace}
\newcommand*{\pdcSlowKbos}{29\xspace}
\newcommand*{\pdcSlowKboVmin}{22.0\xspace}
\newcommand*{\pdcSlowKboVmax}{25.6\xspace}
\newcommand*{\pdcSlowKboMaxRate}{0.56\xspace}
\newcommand*{\pdcSlowKboMultiVisit}{26\xspace}
\newcommand*{\pdcSlowKboDetections}{1087\xspace}

\usepackage{natbib}
\bibpunct{(}{)}{;}{a}{}{,} %

\usepackage{comment}

\usepackage{csquotes}

\usepackage{pgf}
   \def\mathdefault#1{#1}

\newcommand{\ska}{\texttt{SKA}\xspace}
\newcommand{\ssodnet}{\texttt{SsODNet}\xspace}
\newcommand{\skybot}{\texttt{SkyBoT}\xspace}
\newcommand{\rocks}{\texttt{rocks}\xspace}
\newcommand{\sklearn}{\texttt{sklearn}\xspace}

\renewcommand{\deg}{^\circ}
\newcommand{\h}{^\mathrm{h}}

\newcommand{\au}{\,\mathrm{au}}

\newcommand{\meter}{\,\mathrm{m}}

\newcommand{\second}{\,\mathrm{s}}

\graphicspath{ {./Images/} }

\begin{document}

\title{\Euclid: Asteroid and comet detections from the \\ Euclid Ecliptic Survey\thanks{This paper is published on behalf of the Euclid Consortium.}}

\newcommand{\orcid}[1]{} %
\author{M.~P\"ontinen\orcid{0000-0001-5442-2530}\thanks{\email{mikko.pontinen@helsinki.fi}}\inst{\ref{aff1}}
\and M.~Granvik\orcid{0000-0002-5624-1888}\inst{\ref{aff1},\ref{aff2}}
\and A.~A.~Nucita\inst{\ref{aff3},\ref{aff4},\ref{aff5}}
\and A.~Franco\orcid{0000-0002-4761-366X}\inst{\ref{aff3},\ref{aff4},\ref{aff5}}
\and B.~Carry\orcid{0000-0001-5242-3089}\inst{\ref{aff6}}
\and E.~Balbi\orcid{0000-0003-4756-1449}\inst{\ref{aff7}}
\and B.~Y.~Irureta-Goyena\orcid{0009-0004-5327-8767}\inst{\ref{aff8},\ref{aff9}}
\and J.~Berthier\orcid{0000-0003-1846-6485}\inst{\ref{aff10}}
\and I.~Ruvolo\inst{\ref{aff11}}
\and E.~Vilenius\orcid{0000-0002-6184-7681}\inst{\ref{aff12}}
\and D.~Chioetto\inst{\ref{aff13}}
\and Y.~Copin\orcid{0000-0002-5317-7518}\inst{\ref{aff14}}
\and B.~Altieri\orcid{0000-0003-3936-0284}\inst{\ref{aff11}}
\and S.~Kruk\orcid{0000-0001-8010-8879}\inst{\ref{aff11}}
\and S.~Sacquegna\orcid{0000-0002-8433-6630}\inst{\ref{aff3}}
\and F.~De~Paolis\orcid{0000-0001-6460-7563}\inst{\ref{aff3},\ref{aff4},\ref{aff5}}
\and S.~Tosi\orcid{0000-0002-7275-9193}\inst{\ref{aff15},\ref{aff16},\ref{aff7}}
\and C.~Sirignano\orcid{0000-0002-0995-7146}\inst{\ref{aff17},\ref{aff18}}
\and A.~Chegeni\orcid{0000-0003-0251-9319}\inst{\ref{aff17},\ref{aff18}}
\and G.~Testera\orcid{0000-0003-2970-766X}\inst{\ref{aff7}}
\and K.~Kuijken\orcid{0000-0002-3827-0175}\inst{\ref{aff19}}
\and S.~Andreon\orcid{0000-0002-2041-8784}\inst{\ref{aff16}}
\and N.~Auricchio\orcid{0000-0003-4444-8651}\inst{\ref{aff20}}
\and C.~Baccigalupi\orcid{0000-0002-8211-1630}\inst{\ref{aff21},\ref{aff22},\ref{aff23},\ref{aff24}}
\and M.~Baldi\orcid{0000-0003-4145-1943}\inst{\ref{aff25},\ref{aff20},\ref{aff26}}
\and A.~Balestra\orcid{0000-0002-6967-261X}\inst{\ref{aff27}}
\and S.~Bardelli\orcid{0000-0002-8900-0298}\inst{\ref{aff20}}
\and P.~Battaglia\orcid{0000-0002-7337-5909}\inst{\ref{aff20}}
\and A.~Biviano\orcid{0000-0002-0857-0732}\inst{\ref{aff22},\ref{aff21}}
\and R.~P.~Blake\inst{\ref{aff28}}
\and E.~Branchini\orcid{0000-0002-0808-6908}\inst{\ref{aff15},\ref{aff7},\ref{aff16}}
\and M.~Brescia\orcid{0000-0001-9506-5680}\inst{\ref{aff29},\ref{aff30}}
\and S.~Camera\orcid{0000-0003-3399-3574}\inst{\ref{aff31},\ref{aff32},\ref{aff33}}
\and G.~Ca\~nas-Herrera\orcid{0000-0003-2796-2149}\inst{\ref{aff19}}
\and V.~Capobianco\orcid{0000-0002-3309-7692}\inst{\ref{aff33}}
\and C.~Carbone\orcid{0000-0003-0125-3563}\inst{\ref{aff34}}
\and J.~Carretero\orcid{0000-0002-3130-0204}\inst{\ref{aff35},\ref{aff36}}
\and R.~Casas\orcid{0000-0002-8165-5601}\inst{\ref{aff9},\ref{aff37}}
\and M.~Castellano\orcid{0000-0001-9875-8263}\inst{\ref{aff38}}
\and G.~Castignani\orcid{0000-0001-6831-0687}\inst{\ref{aff20}}
\and S.~Cavuoti\orcid{0000-0002-3787-4196}\inst{\ref{aff30},\ref{aff39}}
\and A.~Cimatti\inst{\ref{aff40}}
\and C.~Colodro-Conde\inst{\ref{aff41}}
\and G.~Congedo\orcid{0000-0003-2508-0046}\inst{\ref{aff28}}
\and C.~J.~Conselice\orcid{0000-0003-1949-7638}\inst{\ref{aff42}}
\and L.~Conversi\orcid{0000-0002-6710-8476}\inst{\ref{aff43},\ref{aff11}}
\and F.~Courbin\orcid{0000-0003-0758-6510}\inst{\ref{aff44},\ref{aff45},\ref{aff46}}
\and H.~M.~Courtois\orcid{0000-0003-0509-1776}\inst{\ref{aff47}}
\and M.~Cropper\orcid{0000-0003-4571-9468}\inst{\ref{aff12}}
\and A.~Da~Silva\orcid{0000-0002-6385-1609}\inst{\ref{aff48},\ref{aff49}}
\and H.~Degaudenzi\orcid{0000-0002-5887-6799}\inst{\ref{aff50}}
\and G.~De~Lucia\orcid{0000-0002-6220-9104}\inst{\ref{aff22}}
\and H.~Dole\orcid{0000-0002-9767-3839}\inst{\ref{aff51},\ref{aff52}}
\and F.~Dubath\orcid{0000-0002-6533-2810}\inst{\ref{aff50}}
\and X.~Dupac\inst{\ref{aff11}}
\and M.~Fabricius\orcid{0000-0002-7025-6058}\inst{\ref{aff53},\ref{aff54}}
\and M.~Farina\orcid{0000-0002-3089-7846}\inst{\ref{aff55}}
\and R.~Farinelli\inst{\ref{aff20}}
\and F.~Faustini\orcid{0000-0001-6274-5145}\inst{\ref{aff38}}
\and S.~Ferriol\inst{\ref{aff14}}
\and F.~Finelli\orcid{0000-0002-6694-3269}\inst{\ref{aff20},\ref{aff56}}
\and N.~Fourmanoit\orcid{0009-0005-6816-6925}\inst{\ref{aff57}}
\and M.~Frailis\orcid{0000-0002-7400-2135}\inst{\ref{aff22}}
\and E.~Franceschi\orcid{0000-0002-0585-6591}\inst{\ref{aff20}}
\and M.~Fumana\orcid{0000-0001-6787-5950}\inst{\ref{aff34}}
\and L.~Gabarra\orcid{0000-0002-8486-8856}\inst{\ref{aff58}}
\and S.~Galeotta\orcid{0000-0002-3748-5115}\inst{\ref{aff22}}
\and K.~George\orcid{0000-0002-1734-8455}\inst{\ref{aff59}}
\and C.~Giocoli\orcid{0000-0002-9590-7961}\inst{\ref{aff20},\ref{aff26}}
\and J.~Gracia-Carpio\orcid{0000-0003-4689-3134}\inst{\ref{aff53}}
\and A.~Grazian\orcid{0000-0002-5688-0663}\inst{\ref{aff27}}
\and F.~Grupp\inst{\ref{aff53},\ref{aff54}}
\and S.~V.~H.~Haugan\orcid{0000-0001-9648-7260}\inst{\ref{aff60}}
\and H.~Hoekstra\orcid{0000-0002-0641-3231}\inst{\ref{aff19}}
\and W.~Holmes\orcid{0009-0007-8554-4646}\inst{\ref{aff61}}
\and I.~M.~Hook\orcid{0000-0002-2960-978X}\inst{\ref{aff62}}
\and F.~Hormuth\inst{\ref{aff63}}
\and A.~Hornstrup\orcid{0000-0002-3363-0936}\inst{\ref{aff64},\ref{aff65}}
\and K.~Jahnke\orcid{0000-0003-3804-2137}\inst{\ref{aff66}}
\and M.~Jhabvala\inst{\ref{aff67}}
\and S.~Kermiche\orcid{0000-0002-0302-5735}\inst{\ref{aff57}}
\and B.~Kubik\orcid{0009-0006-5823-4880}\inst{\ref{aff14}}
\and M.~K\"ummel\orcid{0000-0003-2791-2117}\inst{\ref{aff54}}
\and M.~Kunz\orcid{0000-0002-3052-7394}\inst{\ref{aff68}}
\and H.~Kurki-Suonio\orcid{0000-0002-4618-3063}\inst{\ref{aff1},\ref{aff69}}
\and R.~Laureijs\inst{\ref{aff70}}
\and A.~M.~C.~Le~Brun\orcid{0000-0002-0936-4594}\inst{\ref{aff71}}
\and S.~Ligori\orcid{0000-0003-4172-4606}\inst{\ref{aff33}}
\and P.~B.~Lilje\orcid{0000-0003-4324-7794}\inst{\ref{aff60}}
\and V.~Lindholm\orcid{0000-0003-2317-5471}\inst{\ref{aff1},\ref{aff69}}
\and I.~Lloro\orcid{0000-0001-5966-1434}\inst{\ref{aff72}}
\and M.~Magliocchetti\orcid{0000-0001-9158-4838}\inst{\ref{aff55}}
\and G.~Mainetti\orcid{0000-0003-2384-2377}\inst{\ref{aff73}}
\and O.~Mansutti\orcid{0000-0001-5758-4658}\inst{\ref{aff22}}
\and O.~Marggraf\orcid{0000-0001-7242-3852}\inst{\ref{aff74}}
\and M.~Martinelli\orcid{0000-0002-6943-7732}\inst{\ref{aff38},\ref{aff75}}
\and N.~Martinet\orcid{0000-0003-2786-7790}\inst{\ref{aff76}}
\and F.~Marulli\orcid{0000-0002-8850-0303}\inst{\ref{aff77},\ref{aff20},\ref{aff26}}
\and R.~J.~Massey\orcid{0000-0002-6085-3780}\inst{\ref{aff78}}
\and N.~Mauri\orcid{0000-0001-8196-1548}\inst{\ref{aff40},\ref{aff26}}
\and S.~Maurogordato\inst{\ref{aff6}}
\and E.~Medinaceli\orcid{0000-0002-4040-7783}\inst{\ref{aff20}}
\and S.~Mei\orcid{0000-0002-2849-559X}\inst{\ref{aff79},\ref{aff80}}
\and M.~Melchior\inst{\ref{aff81}}
\and M.~Meneghetti\orcid{0000-0003-1225-7084}\inst{\ref{aff20},\ref{aff26}}
\and E.~Merlin\orcid{0000-0001-6870-8900}\inst{\ref{aff27}}
\and G.~Meylan\orcid{0000-0001-6503-0209}\inst{\ref{aff82}}
\and A.~Mora\orcid{0000-0002-1922-8529}\inst{\ref{aff83}}
\and M.~Moresco\orcid{0000-0002-7616-7136}\inst{\ref{aff77},\ref{aff20},\ref{aff26}}
\and C.~Moretti\orcid{0000-0003-3314-8936}\inst{\ref{aff22},\ref{aff21},\ref{aff23}}
\and L.~Moscardini\orcid{0000-0002-3473-6716}\inst{\ref{aff77},\ref{aff20},\ref{aff26}}
\and R.~Nakajima\orcid{0009-0009-1213-7040}\inst{\ref{aff74}}
\and C.~Neissner\orcid{0000-0001-8524-4968}\inst{\ref{aff84},\ref{aff36}}
\and S.-M.~Niemi\orcid{0009-0005-0247-0086}\inst{\ref{aff85}}
\and J.~W.~Nightingale\orcid{0000-0002-8987-7401}\inst{\ref{aff86}}
\and C.~Padilla\orcid{0000-0001-7951-0166}\inst{\ref{aff84}}
\and S.~Paltani\orcid{0000-0002-8108-9179}\inst{\ref{aff50}}
\and F.~Pasian\orcid{0000-0002-4869-3227}\inst{\ref{aff22}}
\and W.~J.~Percival\orcid{0000-0002-0644-5727}\inst{\ref{aff87},\ref{aff88},\ref{aff89}}
\and V.~Pettorino\orcid{0000-0002-4203-9320}\inst{\ref{aff85}}
\and G.~Polenta\orcid{0000-0003-4067-9196}\inst{\ref{aff90}}
\and M.~Poncet\inst{\ref{aff91}}
\and L.~A.~Popa\inst{\ref{aff92}}
\and L.~Pozzetti\orcid{0000-0001-7085-0412}\inst{\ref{aff20}}
\and F.~Raison\orcid{0000-0002-7819-6918}\inst{\ref{aff53}}
\and A.~Renzi\orcid{0000-0001-9856-1970}\inst{\ref{aff17},\ref{aff18}}
\and J.~Rhodes\orcid{0000-0002-4485-8549}\inst{\ref{aff61}}
\and G.~Riccio\inst{\ref{aff30}}
\and I.~Risso\orcid{0000-0003-2525-7761}\inst{\ref{aff15},\ref{aff7},\ref{aff16}}
\and F.~Rizzo\orcid{0000-0002-9407-585X}\inst{\ref{aff22}}
\and E.~Romelli\orcid{0000-0003-3069-9222}\inst{\ref{aff22}}
\and M.~Roncarelli\orcid{0000-0001-9587-7822}\inst{\ref{aff20}}
\and B.~Rusholme\orcid{0000-0001-7648-4142}\inst{\ref{aff93}}
\and R.~Saglia\orcid{0000-0003-0378-7032}\inst{\ref{aff54},\ref{aff53}}
\and Z.~Sakr\orcid{0000-0002-4823-3757}\inst{\ref{aff94},\ref{aff95},\ref{aff96}}
\and D.~Sapone\orcid{0000-0001-7089-4503}\inst{\ref{aff97}}
\and B.~Sartoris\orcid{0000-0003-1337-5269}\inst{\ref{aff6}}
\and M.~Schirmer\orcid{0000-0003-2568-9994}\inst{\ref{aff66}}
\and P.~Schneider\orcid{0000-0001-8561-2679}\inst{\ref{aff74}}
\and A.~Secroun\orcid{0000-0003-0505-3710}\inst{\ref{aff57}}
\and E.~Sihvola\orcid{0000-0003-1804-7715}\inst{\ref{aff1},\ref{aff69}}
\and G.~Sirri\orcid{0000-0003-2626-2853}\inst{\ref{aff26}}
\and L.~Stanco\orcid{0000-0002-9706-5104}\inst{\ref{aff18}}
\and P.~Tallada-Cresp\'{i}\orcid{0000-0002-1336-8328}\inst{\ref{aff35},\ref{aff36}}
\and A.~N.~Taylor\inst{\ref{aff28}}
\and I.~Tereno\orcid{0000-0002-4537-6218}\inst{\ref{aff48},\ref{aff49}}
\and N.~Tessore\orcid{0000-0002-9696-7931}\inst{\ref{aff12}}
\and S.~Toft\orcid{0000-0003-3631-7176}\inst{\ref{aff65},\ref{aff98}}
\and R.~Toledo-Moreo\orcid{0000-0002-2997-4859}\inst{\ref{aff99}}
\and F.~Torradeflot\orcid{0000-0003-1160-1517}\inst{\ref{aff36},\ref{aff35}}
\and I.~Tutusaus\orcid{0000-0002-3199-0399}\inst{\ref{aff37},\ref{aff9},\ref{aff95}}
\and J.~Valiviita\orcid{0000-0001-6225-3693}\inst{\ref{aff1},\ref{aff69}}
\and T.~Vassallo\orcid{0000-0001-6512-6358}\inst{\ref{aff22},\ref{aff59}}
\and G.~Verdoes~Kleijn\orcid{0000-0001-5803-2580}\inst{\ref{aff70}}
\and Y.~Wang\orcid{0000-0002-4749-2984}\inst{\ref{aff93}}
\and J.~Weller\orcid{0000-0002-8282-2010}\inst{\ref{aff54},\ref{aff53}}
\and G.~Zamorani\orcid{0000-0002-2318-301X}\inst{\ref{aff20}}
\and F.~M.~Zerbi\orcid{0000-0002-9996-973X}\inst{\ref{aff16}}
\and E.~Zucca\orcid{0000-0002-5845-8132}\inst{\ref{aff20}}
\and C.~M.~Gutierrez\orcid{0000-0001-7854-783X}\inst{\ref{aff41},\ref{aff100}}
\and K.~Tanidis\orcid{0000-0001-9843-5130}\inst{\ref{aff101}}
\and T.~M\"{u}ller\orcid{0000-0002-0717-0462}\inst{\ref{aff53}}
\and D.~Scott\orcid{0000-0002-6878-9840}\inst{\ref{aff102}}
\and C.~Snodgrass\orcid{0000-0001-9328-2905}\inst{\ref{aff28}}}
										   
\institute{Department of Physics, P.O. Box 64, University of Helsinki, 00014 Helsinki, Finland\label{aff1}
\and
Asteroid Engineering Laboratory, Lule\aa{} University of Technology, Box 848, 98128 Kiruna, Sweden\label{aff2}
\and
Department of Mathematics and Physics E. De Giorgi, University of Salento, Via per Arnesano, CP-I93, 73100, Lecce, Italy\label{aff3}
\and
INFN, Sezione di Lecce, Via per Arnesano, CP-193, 73100, Lecce, Italy\label{aff4}
\and
INAF-Sezione di Lecce, c/o Dipartimento Matematica e Fisica, Via per Arnesano, 73100, Lecce, Italy\label{aff5}
\and
Universit\'e C\^{o}te d'Azur, Observatoire de la C\^{o}te d'Azur, CNRS, Laboratoire Lagrange, Bd de l'Observatoire, CS 34229, 06304 Nice cedex 4, France\label{aff6}
\and
INFN-Sezione di Genova, Via Dodecaneso 33, 16146, Genova, Italy\label{aff7}
\and
Institut de Ciencies de l'Espai (ICE, CSIC), Campus UAB, Carrer de Can Magrans, s/n, 08193 Bellaterra (Cerdanyola del Valles), Spain\label{aff8}
\and
Institut d'Estudis Espacials de Catalunya (IEEC),  Edifici RDIT, Campus UPC, 08860 Castelldefels, Barcelona, Spain\label{aff9}
\and
LTE, Observatoire de Paris, Universit\'{e} PSL, CNRS, Sorbonne Universit{\'e}, Univ. Lille, 77 av. Denfert-Rochereau, 75014 Paris, France\label{aff10}
\and
ESAC/ESA, Camino Bajo del Castillo, s/n., Urb. Villafranca del Castillo, 28692 Villanueva de la Ca\~nada, Madrid, Spain\label{aff11}
\and
Mullard Space Science Laboratory, University College London, Holmbury St Mary, Dorking, Surrey RH5 6NT, UK\label{aff12}
\and
Dipartimento di Fisica, Universit\`a degli studi di Genova, and INFN-Sezione di Genova, via Dodecaneso 33, 16146, Genova, Italy\label{aff13}
\and
Universit\'e Lyon 1, CNRS/IN2P3, IP2I Lyon, Villeurbanne, France\label{aff14}
\and
Dipartimento di Fisica, Universit\`a di Genova, Via Dodecaneso 33, 16146, Genova, Italy\label{aff15}
\and
INAF-Osservatorio Astronomico di Brera, Via Brera 28, 20122 Milano, Italy\label{aff16}
\and
Dipartimento di Fisica e Astronomia "G. Galilei", Universit\`a di Padova, Via Marzolo 8, 35131 Padova, Italy\label{aff17}
\and
INFN-Padova, Via Marzolo 8, 35131 Padova, Italy\label{aff18}
\and
Leiden Observatory, Leiden University, Einsteinweg 55, 2333 CC Leiden, The Netherlands\label{aff19}
\and
INAF-Osservatorio di Astrofisica e Scienza dello Spazio di Bologna, Via Piero Gobetti 93/3, 40129 Bologna, Italy\label{aff20}
\and
IFPU, Institute for Fundamental Physics of the Universe, via Beirut 2, 34151 Trieste, Italy\label{aff21}
\and
INAF-Osservatorio Astronomico di Trieste, Via G. B. Tiepolo 11, 34143 Trieste, Italy\label{aff22}
\and
INFN, Sezione di Trieste, Via Valerio 2, 34127 Trieste TS, Italy\label{aff23}
\and
SISSA, International School for Advanced Studies, Via Bonomea 265, 34136 Trieste TS, Italy\label{aff24}
\and
Dipartimento di Fisica e Astronomia, Universit\`a di Bologna, Via Gobetti 93/2, 40129 Bologna, Italy\label{aff25}
\and
INFN-Sezione di Bologna, Viale Berti Pichat 6/2, 40127 Bologna, Italy\label{aff26}
\and
INAF-Osservatorio Astronomico di Padova, Via dell'Osservatorio 5, 35122 Padova, Italy\label{aff27}
\and
Institute for Astronomy, University of Edinburgh, Royal Observatory, Blackford Hill, Edinburgh EH9 3HJ, UK\label{aff28}
\and
Department of Physics "E. Pancini", University Federico II, Via Cinthia 6, 80126, Napoli, Italy\label{aff29}
\and
INAF-Osservatorio Astronomico di Capodimonte, Via Moiariello 16, 80131 Napoli, Italy\label{aff30}
\and
Dipartimento di Fisica, Universit\`a degli Studi di Torino, Via P. Giuria 1, 10125 Torino, Italy\label{aff31}
\and
INFN-Sezione di Torino, Via P. Giuria 1, 10125 Torino, Italy\label{aff32}
\and
INAF-Osservatorio Astrofisico di Torino, Via Osservatorio 20, 10025 Pino Torinese (TO), Italy\label{aff33}
\and
INAF-IASF Milano, Via Alfonso Corti 12, 20133 Milano, Italy\label{aff34}
\and
Centro de Investigaciones Energ\'eticas, Medioambientales y Tecnol\'ogicas (CIEMAT), Avenida Complutense 40, 28040 Madrid, Spain\label{aff35}
\and
Port d'Informaci\'{o} Cient\'{i}fica, Campus UAB, C. Albareda s/n, 08193 Bellaterra (Barcelona), Spain\label{aff36}
\and
Institute of Space Sciences (ICE, CSIC), Campus UAB, Carrer de Can Magrans, s/n, 08193 Barcelona, Spain\label{aff37}
\and
INAF-Osservatorio Astronomico di Roma, Via Frascati 33, 00078 Monteporzio Catone, Italy\label{aff38}
\and
INFN -- Sezione di Napoli, Via Cinthia 6, 80126, Napoli, Italy\label{aff39}
\and
Dipartimento di Fisica e Astronomia "Augusto Righi" - Alma Mater Studiorum Universit\`a di Bologna, Viale Berti Pichat 6/2, 40127 Bologna, Italy\label{aff40}
\and
Instituto de Astrof\'{\i}sica de Canarias, E-38205 La Laguna, Tenerife, Spain\label{aff41}
\and
Jodrell Bank Centre for Astrophysics, Department of Physics and Astronomy, University of Manchester, Oxford Road, Manchester M13 9PL, UK\label{aff42}
\and
European Space Agency/ESRIN, Largo Galileo Galilei 1, 00044 Frascati, Roma, Italy\label{aff43}
\and
Institut de Ci\`{e}ncies del Cosmos (ICCUB), Universitat de Barcelona (IEEC-UB), Mart\'{i} i Franqu\`{e}s 1, 08028 Barcelona, Spain\label{aff44}
\and
Instituci\'o Catalana de Recerca i Estudis Avan\c{c}ats (ICREA), Passeig de Llu\'{\i}s Companys 23, 08010 Barcelona, Spain\label{aff45}
\and
Institut de Ciencies de l'Espai (IEEC-CSIC), Campus UAB, Carrer de Can Magrans, s/n Cerdanyola del Vall\'es, 08193 Barcelona, Spain\label{aff46}
\and
Universit\'e Lyon 1, CNRS/IN2P3, IUF, IP2I Lyon, Villeurbanne, France \label{aff47}
\and
Departamento de F\'isica, Faculdade de Ci\^encias, Universidade de Lisboa, Edif\'icio C8, Campo Grande, PT1749-016 Lisboa, Portugal\label{aff48}
\and
Instituto de Astrof\'isica e Ci\^encias do Espa\c{c}o, Faculdade de Ci\^encias, Universidade de Lisboa, Campo Grande, 1749-016 Lisboa, Portugal\label{aff49}
\and
Department of Astronomy, University of Geneva, ch. d'Ecogia 16, 1290 Versoix, Switzerland\label{aff50}
\and
Universit\'e Paris-Saclay, CNRS, Institut d'astrophysique spatiale, 91405, Orsay, France\label{aff51}
\and
Institut universitaire de France (IUF), 1 rue Descartes, 75231 PARIS CEDEX 05, France\label{aff52}
\and
Max Planck Institute for Extraterrestrial Physics, Giessenbachstr. 1, 85748 Garching, Germany\label{aff53}
\and
Universit\"ats-Sternwarte M\"unchen, Fakult\"at f\"ur Physik, Ludwig-Maximilians-Universit\"at M\"unchen, Scheinerstr.~1, 81679 M\"unchen, Germany\label{aff54}
\and
INAF-Istituto di Astrofisica e Planetologia Spaziali, via del Fosso del Cavaliere, 100, 00100 Roma, Italy\label{aff55}
\and
INFN-Bologna, Via Irnerio 46, 40126 Bologna, Italy\label{aff56}
\and
Aix-Marseille Universit\'e, CNRS/IN2P3, CPPM, Marseille, France\label{aff57}
\and
Department of Physics, University of Oxford, Keble Road, Oxford OX1 3RH, UK\label{aff58}
\and
University Observatory, LMU Faculty of Physics, Scheinerstr.~1, 81679 Munich, Germany\label{aff59}
\and
Institute of Theoretical Astrophysics, University of Oslo, P.O. Box 1029 Blindern, 0315 Oslo, Norway\label{aff60}
\and
Jet Propulsion Laboratory, California Institute of Technology, 4800 Oak Grove Drive, Pasadena, CA, 91109, USA\label{aff61}
\and
School of Physics and Astronomy, Lancaster University, Lancaster, LA1 4YB, UK\label{aff62}
\and
Felix Hormuth Engineering, Goethestr. 17, 69181 Leimen, Germany\label{aff63}
\and
Technical University of Denmark, Elektrovej 327, 2800 Kgs. Lyngby, Denmark\label{aff64}
\and
Cosmic Dawn Center (DAWN)\label{aff65}
\and
Max-Planck-Institut f\"ur Astronomie, K\"onigstuhl 17, 69117 Heidelberg, Germany\label{aff66}
\and
NASA Goddard Space Flight Center, Greenbelt, MD 20771, USA\label{aff67}
\and
Universit\'e de Gen\`eve, D\'epartement de Physique Th\'eorique and Centre for Astroparticle Physics, 24 quai Ernest-Ansermet, CH-1211 Gen\`eve 4, Switzerland\label{aff68}
\and
Helsinki Institute of Physics, Gustaf H{\"a}llstr{\"o}min katu 2, University of Helsinki, 00014 Helsinki, Finland\label{aff69}
\and
Kapteyn Astronomical Institute, University of Groningen, PO Box 800, 9700 AV Groningen, The Netherlands\label{aff70}
\and
Laboratoire d'etude de l'Univers et des phenomenes eXtremes, Observatoire de Paris, Universit\'e PSL, Sorbonne Universit\'e, CNRS, 92190 Meudon, France\label{aff71}
\and
SKAO, Jodrell Bank, Lower Withington, Macclesfield SK11 9FT, UK\label{aff72}
\and
Centre de Calcul de l'IN2P3/CNRS, 21 avenue Pierre de Coubertin 69627 Villeurbanne Cedex, France\label{aff73}
\and
Universit\"at Bonn, Argelander-Institut f\"ur Astronomie, Auf dem H\"ugel 71, 53121 Bonn, Germany\label{aff74}
\and
INFN-Sezione di Roma, Piazzale Aldo Moro, 2 - c/o Dipartimento di Fisica, Edificio G. Marconi, 00185 Roma, Italy\label{aff75}
\and
Aix-Marseille Universit\'e, CNRS, CNES, LAM, Marseille, France\label{aff76}
\and
Dipartimento di Fisica e Astronomia "Augusto Righi" - Alma Mater Studiorum Universit\`a di Bologna, via Piero Gobetti 93/2, 40129 Bologna, Italy\label{aff77}
\and
Department of Physics, Institute for Computational Cosmology, Durham University, South Road, Durham, DH1 3LE, UK\label{aff78}
\and
Universit\'e Paris Cit\'e, CNRS, Astroparticule et Cosmologie, 75013 Paris, France\label{aff79}
\and
CNRS-UCB International Research Laboratory, Centre Pierre Bin\'etruy, IRL2007, CPB-IN2P3, Berkeley, USA\label{aff80}
\and
University of Applied Sciences and Arts of Northwestern Switzerland, School of Engineering, 5210 Windisch, Switzerland\label{aff81}
\and
Institute of Physics, Laboratory of Astrophysics, Ecole Polytechnique F\'ed\'erale de Lausanne (EPFL), Observatoire de Sauverny, 1290 Versoix, Switzerland\label{aff82}
\and
Telespazio UK S.L. for European Space Agency (ESA), Camino bajo del Castillo, s/n, Urbanizacion Villafranca del Castillo, Villanueva de la Ca\~nada, 28692 Madrid, Spain\label{aff83}
\and
Institut de F\'{i}sica d'Altes Energies (IFAE), The Barcelona Institute of Science and Technology, Campus UAB, 08193 Bellaterra (Barcelona), Spain\label{aff84}
\and
European Space Agency/ESTEC, Keplerlaan 1, 2201 AZ Noordwijk, The Netherlands\label{aff85}
\and
School of Mathematics, Statistics and Physics, Newcastle University, Herschel Building, Newcastle-upon-Tyne, NE1 7RU, UK\label{aff86}
\and
Waterloo Centre for Astrophysics, University of Waterloo, Waterloo, Ontario N2L 3G1, Canada\label{aff87}
\and
Department of Physics and Astronomy, University of Waterloo, Waterloo, Ontario N2L 3G1, Canada\label{aff88}
\and
Perimeter Institute for Theoretical Physics, Waterloo, Ontario N2L 2Y5, Canada\label{aff89}
\and
Space Science Data Center, Italian Space Agency, via del Politecnico snc, 00133 Roma, Italy\label{aff90}
\and
Centre National d'Etudes Spatiales -- Centre spatial de Toulouse, 18 avenue Edouard Belin, 31401 Toulouse Cedex 9, France\label{aff91}
\and
Institute of Space Science, Str. Atomistilor, nr. 409 M\u{a}gurele, Ilfov, 077125, Romania\label{aff92}
\and
Caltech/IPAC, 1200 E. California Blvd., Pasadena, CA 91125, USA\label{aff93}
\and
Instituto de F\'isica Te\'orica UAM-CSIC, Campus de Cantoblanco, 28049 Madrid, Spain\label{aff94}
\and
Institut de Recherche en Astrophysique et Plan\'etologie (IRAP), Universit\'e de Toulouse, CNRS, UPS, CNES, 14 Av. Edouard Belin, 31400 Toulouse, France\label{aff95}
\and
Universit\'e St Joseph; Faculty of Sciences, Beirut, Lebanon\label{aff96}
\and
Departamento de F\'isica, FCFM, Universidad de Chile, Blanco Encalada 2008, Santiago, Chile\label{aff97}
\and
Niels Bohr Institute, University of Copenhagen, Jagtvej 128, 2200 Copenhagen, Denmark\label{aff98}
\and
Universidad Polit\'ecnica de Cartagena member of European University of Technology EUt+, Departamento de Electronica y Tecnolog\'ia de Computadoras, Plaza del Hospital 1, Cartagena, 30202, Spain\label{aff99}
\and
Universidad de La Laguna, Dpto. Astrof\'\i sica, E-38206 La Laguna, Tenerife, Spain\label{aff100}
\and
Center for Astrophysics and Cosmology, University of Nova Gorica, Nova Gorica, Slovenia\label{aff101}
\and
Department of Physics and Astronomy, University of British Columbia, Vancouver, BC V6T 1Z1, Canada\label{aff102}}

\abstract{
    \Euclid spent a week in December 2023 observing the asteroid-rich ecliptic, which the Euclid Wide Survey avoids. We used the 149 visits of the Euclid Ecliptic Survey to test a \texttt{StreakDet}-based detection pipeline optimised on simulated images. In raw images we reduced ourselves, the pipeline detects the streaks of moving objects and links those from three or four exposures of a visit into a tracklet. Of the final \pdcTracklets tracklets, \pdcKnownTracklets belong to \pdcKnownObjects known objects, nearly all main-belt asteroids but including near-Earth asteroids, Hildas, and a comet. The other \pdcUnknownTracklets match no known object and are \pdcUnknownMinusKnownMedianMag{}\,mag fainter in median magnitude. VIS magnitudes come, where available, from aperture photometry of the short exposures, since raw \texttt{StreakDet} magnitudes are typically \pdcPhotSdMinusLe{}\,mag fainter. For known objects with precise predictions and usable trails in three or more exposures, the fitted completeness per visit is 96\% for bright objects and decreases to 50\% at a predicted $V$ magnitude of \pdcRecallHalfMag{} overall and \pdcRecallFastHalfMag{} for objects faster than \pdcRecallFastMinSpeed{}\,arcsec\,h$^{-1}$. With our VIS epochs corrected for a start-up delay, positions agree with ephemerides on average, and the positional repeatability of single streaks is \pdcAstroDetScatterAlong{}\,mas along and \pdcAstroDetScatterAcross{}\,mas across the direction of motion. Tracklets linked between visits give arcs of at most about a day, too short for well-constrained orbits. Visible-to-near-infrared colours from VIS and NISP, the latter corrected for a non-stationary flux bias from onboard processing (about 0.2\,mag for bright asteroids), give \pdcColorTaxoNew previously unclassified known objects taxonomic classes whose main-belt distribution agrees with previous surveys. Streak detection optimised on simulations works on real VIS images, with losses near CCD quadrant edges, but the linking needed retuning against diffraction spikes, after which a visual review removed the remaining \pdcFalsePositivePercent of all tracklets as false positives.
}

   \titlerunning{\Euclid\/: Asteroid and comet detections from the Euclid Ecliptic Survey}
   \authorrunning{M. Pöntinen et al.}
   
   \maketitle
\section{\label{sc:Intro}Introduction}

The \textit{Euclid} space telescope of the European Space Agency (ESA) acquires multiband photometric data in the optical and near-infrared (NIR) parts of the electromagnetic spectrum. These data are useful for several aspects of Solar System object (SSO) science, particularly asteroid science. Observing asteroids in multiple bands helps determine their taxonomic classification \citep{demeo2009, popescu2018, mahlke2022} and gives hints of their composition \citep{reddy2015}. Classification is essential for understanding the distribution of different types of asteroids across the Solar System, which informs theories about the Solar System's formation and evolution \citep{demeo2014}. Understanding the dynamical and compositional distribution of asteroids today helps us to understand planetary migration and other processes that have shaped our Solar System during the last 4.5 billion years. In addition to scientific questions, studying asteroids is essential for planetary defence, that is, for preventing destructive impacts. Asteroids also contain many valuable resources, making asteroid mining an intriguing prospect.

The reflectance spectra of most asteroids appear quite similar in the visual wavelength range but differ much more in the NIR \citep{demeo2009}. NIR data for asteroids are currently scarce, because most multiband or spectral data are focused on visible wavelengths. The most extensive NIR catalogue contains colours of around 53\,000 objects \citep{popescu2016, popescu2018}. Furthermore, surveys such as ESA's \textit{Gaia} and the Vera C. Rubin Observatory Legacy Survey of Space and Time (LSST) observe only at wavelengths shorter than about 1\,\micron. In contrast, surveys like the European Southern Observatory's Visible and Infrared Survey Telescope for Astronomy (VISTA) and the UK Infrared Telescope (UKIRT) Infrared Deep Sky Survey (UKIDSS) observe only in the NIR. \textit{Euclid}'s strength is that it covers the full range from visible to NIR with one telescope.

The \textit{Euclid} space telescope, part of the Cosmic Vision programme, was launched on 1 July 2023 to explore dark energy, dark matter, and gravity. Stationed at the Sun--Earth Lagrange point \Ltwo, it will cover approximately one-third of the sky during its multi-year survey \citep{EuclidSkyOverview}. \Euclid carries a 600-megapixel Visible Camera (VIS) and a Near-Infrared Spectrometer and Photometer (NISP), with fields of view of 0.54 and 0.57\,deg$^2$ and pixel scales of \ang{;;0.1} and \ang{;;0.3}, respectively \citep{EuclidSkyVIS, EuclidSkyNISP}. VIS operates in the \IE{} band between wavelengths of about 530 and 920\,nm \citep{EuclidSkyOverview}. Its focal plane is a mosaic of $6\times6$ charge-coupled devices (CCDs), each read out through four nodes, one per quadrant, which gives 144 quadrants in total \citep{EuclidSkyVIS}.

One \textit{Euclid} reference observing sequence (ROS), which we call a `visit', lasts roughly 70\,min, consisting of four cycles of exposures with the VIS and NISP instruments \citep{Scaramella-EP1}. An observation cycle starts with a 566-s VIS exposure, taken at the same time as a 574-s NISP spectroscopic exposure, followed by NISP photometric (NISP-P) exposures in the \JE{}, \HE{}, and \YE{} filters, each lasting 112\,s \citep{EuclidSkyOverview}. In the first two cycles, VIS also takes a 95-s short exposure during the NISP-P exposures \citep{Q1-TP002}. The telescope adjusts, or dithers, its pointing direction slightly between each cycle to cover the gaps between detectors and minimise the effects of detector imperfections. SSOs, from near-Earth asteroids (NEAs) to Jupiter Trojans, appear as streaks in the 566-s VIS exposures. We call the (up to four) linked streaks of one object in one visit a `tracklet'.

\begin{figure*}
    \centering
    \includegraphics[width=\textwidth]{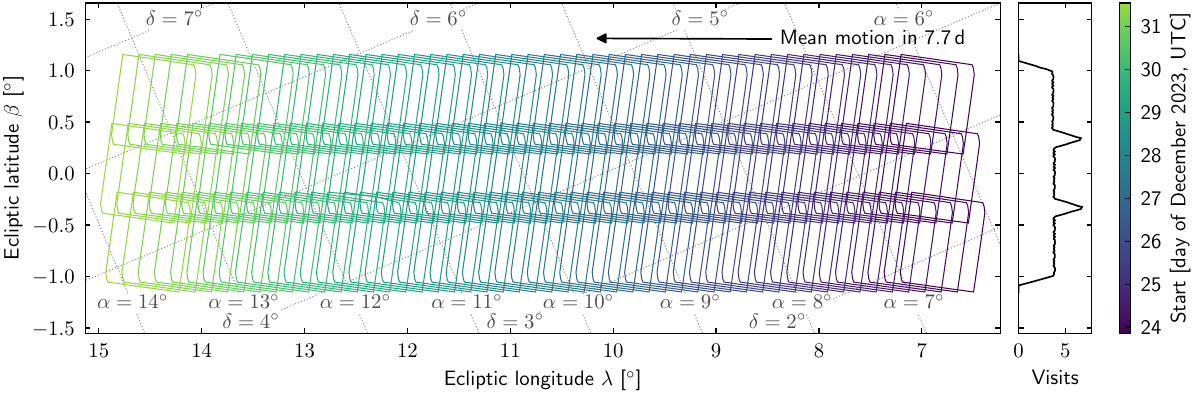}
    \caption{Map of the EES fields in ecliptic coordinates (J2000 mean ecliptic), with a grid of RA and Dec every \ang{1} (dotted). Each outline contains the four exposures of one visit and is coloured by the starting time of its first exposure, from 23 December 20:37 UTC (the bottom of the colour bar) to 31 December 13:07 UTC. Field 66333, which yielded no tracklets, is not shown. The arrow shows the mean apparent motion of the \pdcTracklets tracklets over the 7.7\,d between the first and last visit. \emph{Right}: mean number of visits covering a sky point, as a function of ecliptic latitude, averaged over the longitude range of the survey. A visit counts as covering a point if at least three of its four exposures include it.}
    \label{field_map_plot}
\end{figure*}

During its Phase Diversity Calibration (PDC) campaign, organised after the successful commissioning phase and before the start of the Euclid Wide Survey (EWS), \textit{Euclid} carried out a week-long campaign focused on the ecliptic plane and optimised for Solar System science. We refer to these observations as the Euclid Ecliptic Survey \citep[EES;][]{DR1-TP027, Irureta26}. They were acquired between 23 and 31 December 2023, in 149 visits with observation identifiers (ObsIDs) from 66202 to 66350. All exposures of a visit, in both instruments, share its ObsID, and we call the area of sky covered by a visit a `field', named by that ObsID. Every visit includes two short VIS exposures of the ROS, and 104 visits also include a third one in the third cycle. These data are part of the Euclid Data Release 1 \citep[DR1;][]{DR1cite}. The VIS exposures covered about 19\,deg$^2$ of sky between \ang{5.6} and \ang{14.1} in right ascension (RA) and between \ang{1.5} and \ang{6.9} in declination (Dec), 18\,deg$^2$ of it with at least three exposures of the same visit. In ecliptic coordinates, the survey spanned \ang{6.4} to \ang{15.0} in longitude and \ang{-1.2} to \ang{+1.2} in latitude. The observations started at the lower end of RA (and ecliptic longitude) and progressed to larger values, partly dictated by \textit{Euclid}'s observing geometry and partly to follow the apparent motion of most asteroids, increasing the probability of obtaining multiple observations of the same objects. Figure\,\ref{field_map_plot} shows the fields, coloured by observation time, and the mean apparent motion of the detected tracklets. For a six-year mission, \citet{carry2018} estimated that \textit{Euclid} would observe about 150\,000 SSOs. The EWS points away from the ecliptic and Galactic planes, whereas the EES focused on the ecliptic plane. Therefore, the density of SSOs is much higher in the EES images than in the EWS images.

The science outlined above begins with finding the SSOs in the images. The primary aims of this work were to test the performance of an SSO detection pipeline \citep{Pontinen20}, developed and optimised using simulated VIS images, and to provide an initial scientific analysis of the detected SSOs. We applied the detection pipeline to the EES images, analysed the properties of the detected objects, compared the detections with previously known objects, tested orbit calculations based on the detections, and extracted the corresponding NISP-P multiband data to determine their taxonomic classes. Rotation periods of asteroids from the same observations are presented by \citet{Irureta26}.

In what follows, we first describe the processing of the raw VIS images, followed by a summary of the SSO detection pipeline. We then describe the software used for orbit computations and the photometric tools. Next, we present the results: the detection pipeline's performance; the orbits and photometry of the detected objects; and their taxonomic classes. We then discuss the findings and, finally, provide our conclusions.

\section{\label{sc:Methods}Methods}

This section describes how we turned the EES images into the data products presented here: reduced images; catalogues of asteroid detections and their identifications; orbits; and magnitudes. Except for the input VIS source catalogues, which come from the standard \Euclid pipeline, the data products were produced by bespoke tools developed for analysing moving objects, as described below, rather than by the standard \Euclid pipeline \citep{EuclidSkyOverview}, which is tuned for cosmology. Because of this, the data products presented have not been validated by the Euclid Science Ground Segment.

\subsection{\label{sc:Pre}Preprocessing}

We preprocess raw Level 1 (LE1) images ourselves for asteroid detection, so that we can rapidly identify and report discoveries of objects needing quick follow-up, such as comets and near-Earth objects (NEOs). LE1 images are produced at the Science Operations Centre and become available sooner than standard VIS Level 2 (LE2) products \citep{Q1-TP002}.\footnote{See \citet{Laureijs11} for a description of the \Euclid data levels.} For example, our pipeline detected comet C/2026~S1 (Euclid) in \Euclid images from September 2026 \citep{MPEC2026T146}. For the VIS photometry, we later use the LE2 source catalogues from the DR1 processing of the EES data.

\subsubsection{\label{sc:Reduction}Reduction}

The data-reduction process was performed for each of the 144 CCD quadrants in any raw exposure file associated with a particular observation. It included standard bias and flat-field corrections (the bias is the average of the values estimated separately as the medians of the pre-scan and over-scan regions for each CCD). Cosmic rays were removed iteratively by using the Laplacian edge-detection algorithm described in \cite{vandokkum2001}, as implemented in the \texttt{Astro-SCRAPPY} package \citep{mccully2018}. The parameters of \texttt{Astro-SCRAPPY} were adapted to the specific case of \Euclid VIS images by requiring that the aperture counts of selected stars  remained unchanged after the cosmic-ray removal (see also \citealt{nucita2025}). The masks of the cosmic rays were then produced and used by the following software to flag sources possibly still affected by cosmic rays, the presence of these transients being particularly relevant for the purpose of this work. Each resulting image was then calibrated, first astrometrically and then photometrically.

\subsubsection{\label{sc:Astrometry}Astrometry}

The astrometric calibration of each quadrant is performed with a multi-step approach. First, for a given VIS quadrant, a linear astrometric solution (the $\mathrm{CD}_{ij}$ matrix of the FITS header, which sets the pixel scale and orientation) is estimated from the available keywords (namely, the reference coordinates in pixel and degree units, the known position angle, and the plate constants). Each quadrant is then analysed independently by using the algorithm implemented in \texttt{Astrometry.net} \citep{Lang2010} that performs an astrometric calibration by identifying known asterisms in an astronomical image and matching them to reference catalogues.\footnote{For each VIS quadrant, \texttt{Astrometry.net} uses the available reference indices built from \textit{Gaia} DR3 \citep{gaia2016, gaiaDR3}, Pan-STARRS DR1 \citep{chambers2016}, and unWISE \citep{Schlafly_2019}; see also \citet{nucita2025}. A quadrant with fewer than four \textit{Gaia} reference stars cannot form the four-star patterns of \texttt{Astrometry.net} from \textit{Gaia} alone.}

\begin{figure}
    \centering
    \includegraphics[width=\linewidth]{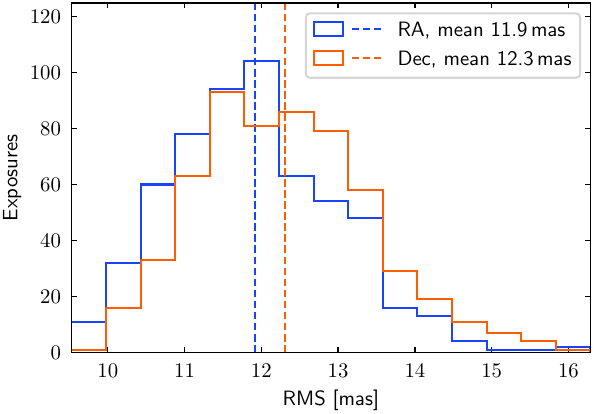}
    \caption{Distribution of the astrometric precision, in RA and Dec, of the EES VIS exposures: the RMS of each exposure's \texttt{SCAMP} solution against \textit{Gaia} DR3 stars.}
    \label{astro_prec}
\end{figure}

Using these matches, \texttt{Astrometry.net} determines the image astrometric solution, including the transformation between pixel coordinates and celestial coordinates, typically accounting for image rotation, scale, translation, and optical distortions. The output world coordinate system (WCS) solution is then attached to each quadrant. The last step is performed by \texttt{SCAMP} \citep{bertin2006}, which carries out an overall adjustment by using all the \textit{Gaia} DR3 reference stars found in the full focal plane and accounting also for the optical distortions in the field of view. The refined WCS is then attached to the image and the quality of the solution is estimated via the root mean square (RMS) differences in RA and Dec, defined as
\begin{equation}
    {\rm RMS}(\alpha)=\sqrt{\frac{1}{N}\sum_i(\Delta \alpha^*)_i^2}
\end{equation}
and
\begin{equation}
    {\rm RMS}(\delta)=\sqrt{\frac{1}{N}\sum_i(\Delta \delta)_i^2}\,,
\end{equation}
where $(\Delta \alpha^*)_i=(\alpha_i-\alpha_i^{\rm Ref})\cos\delta_i$, and $(\Delta \delta)_i=\delta_i-\delta_i^{\rm Ref}$ for the $i$th cross-matched star. Figure\,\ref{astro_prec} shows the distribution of the astrometric precision of the EES images. The average RMS is about 12\,mas in both coordinates. For comparison, the DR1 processing of VIS images reaches a dispersion of 5.6\,mas per measurement against \textit{Gaia} DR3, measured on EWS stars with $18.5 < \IE < 19.8$ \citep{DR1-TP002}. Our long-exposure positions are on our own solution, whereas LE2 positions are on the DR1 solution, which differ by a median of 12\,mas at our streak midpoints.

\subsection{\label{sc:Detection}Detecting asteroids}

\begin{figure}
    \centering
    \includegraphics[width=\hsize]{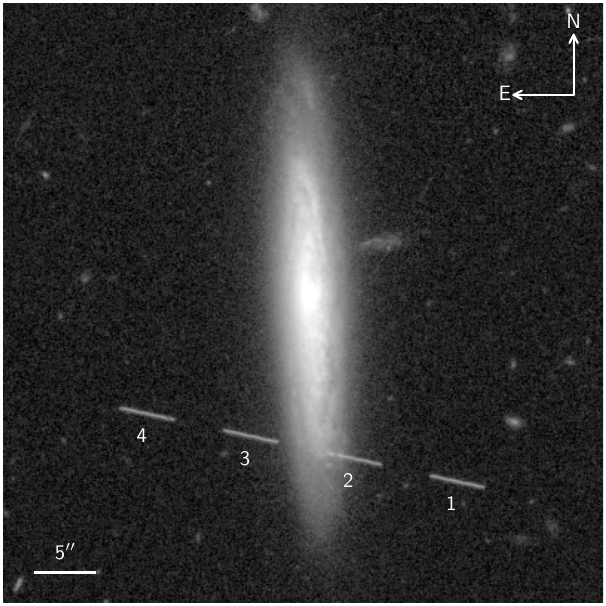}
    \caption{Asteroid (110482) 2001~TG$_{59}$ passing an edge-on disc galaxy in field 66244. The image is the weighted mean of the four 566-s VIS exposures of the field, taken over about 63\,min on 26 December 2023, each resampled once from its own astrometric solution onto a common grid of \ang{;;0.1} pixels. North is up, and east is to the left. The intensity scale is an asinh stretch. Since the stack is fixed on the sky, the asteroid appears as four streaks, one from each exposure, numbered in time order. Because the image is a mean of four exposures, each streak is about a quarter as bright as in its own exposure. Where at least three exposures overlap, we rejected pixels that stand out in only one exposure, such as image artefacts, except along the asteroid's predicted streak in its own exposure. \texttt{StreakDet} detected streaks in exposures one, three, and four, but not in the second, whose streak lies on the galaxy's edge.}
    \label{sso_galaxy}
\end{figure}

Asteroids move during each exposure and appear as streaks (Fig.\,\ref{sso_galaxy}). The asteroid detection pipeline consists of the \texttt{StreakDet} software and a post-processing script to link streaks between exposures. The detection pipeline takes the astrometrically calibrated 566-s VIS images as input. In simulations, \texttt{StreakDet} detected virtually no streaks shorter than approximately nine pixels, or \ang{;;0.9} \citep{Pontinen20}, which in these exposures corresponds to the trail of an object moving at about 6\,arcsec\,h$^{-1}$. We therefore do not run our pipeline on the 95-s short VIS exposures, in which an object would have to move at about 35\,arcsec\,h$^{-1}$ to leave such a trail, but we use them for the VIS photometry. The pipeline outputs asteroid catalogues and cutout images that visualise the detected objects.

Before feeding images to \texttt{StreakDet}, the pipeline splits each multi-extension exposure file into single-extension files, one per CCD quadrant, and adds the header keywords that \texttt{StreakDet} requires. With four exposures, one visit comprises 576 quadrant images.

\subsubsection{\label{sc:SD}\texttt{StreakDet}}

\texttt{StreakDet} is software developed to detect space-debris streaks in images from ground-based or space-based telescopes \citep{virtanen2016}. It works on single images, not on stacks. The software first segments the original greyscale image into a binary image (black-and-white) to minimise processing time, then performs several feature-detection steps before returning to more delicate streak fitting on the original greyscale data. \citet{Pontinen20} optimised the program parameters for detecting asteroid streaks in simulated VIS images and developed a dedicated post-processing algorithm for linking streaks across the four primary VIS exposures of a single field.

\texttt{StreakDet} writes a catalogue of the detected streaks for each image. Its parameters for VIS images have been optimised to find as many streaks as possible, without trying to minimise false positives. To reduce the number of false positives, the catalogues are given as input to the next step of the pipeline, the inter-exposure streak linking.

\subsubsection{\label{sc:Linking}Inter-exposure streak linking}

We used an improved version of the inter-exposure streak linking algorithm developed by \citet{Pontinen20}. The original version, which was developed and tuned using simulated images, produced too many false positives on real data, primarily from long and numerous diffraction spikes of bright stars. Therefore, we tightened the linking requirements by requiring streaks in three exposures instead of two; added new steps to further test linked streaks for consistent lengths, fluxes, and motion; and developed an `image-stationarity check' to remove remaining diffraction-spike segments. 

The algorithm first removes `static streaks', defined as those that overlap closely in multiple exposures, since real SSOs move between exposures. A streak is removed when its midpoint lies within \ang{;;0.5} of the midpoint of a similar streak in another exposure. Similarity is judged by the same length, flux-per-unit-length, and point-spread function (PSF) width tolerances as in the linking, where a streak's PSF width is the one fitted by \texttt{StreakDet}. To remove static streaks whose streak fits vary between exposures, we also remove streaks with differing properties, but only if they coincide in at least three exposures.

The algorithm then attempts to link the remaining streaks across the four VIS exposures and produce tracklets. The updated linking procedure is carried out in four stages. In the first stage, each streak in the first two exposures that does not yet belong to a tracklet is taken in turn as the start of a new tracklet. For each later exposure, the procedure adds the best-matching streak that passes the filters and agrees with all streaks picked so far, without revisiting earlier choices. Two streaks in different exposures are candidates for linking when their directions and the line joining their midpoints agree, their separation is consistent with steady motion over the time interval between the exposures, and their lengths, fluxes per unit length, and PSF widths are sufficiently similar. Tolerances are broad for these properties, since \texttt{StreakDet} does not always measure them accurately. We allow the lengths, fluxes per unit length, and PSF widths of the two streaks to differ by up to 45\%, 29\%, and 44\% of the larger value, respectively.

If the first stage selects an unsuitable continuation streak, for example, one with an overestimated length, the correct streaks in subsequent exposures may fail the tests against it, resulting in a tracklet with fewer than three streaks. The second stage retries the starting streaks of such failed tracklets. In each subsequent exposure, it selects the best candidate based solely on comparison with the starting streak, rather than with previously chosen streaks, and then retains the largest mutually consistent group of at least three streaks. This approach allows for the exclusion of the exposure containing the unsuitable streak.

In the third stage, three-streak tracklets are completed by fitting a constant velocity to their midpoints and looking for a fourth streak near the predicted position and within \ang{;;0.3} of the predicted path. This search uses more relaxed photometric tolerances to allow for inaccurate length measurements or actual changes in brightness. The linking keeps a tracklet only if at least three of the four exposures contribute a streak.

The fourth stage builds tracklets from the streaks that are still unlinked. It accepts three or more streaks whose directions agree with each other and with the line fitted to their midpoints within \ang{3}, whose midpoints lie within \ang{;;0.3} of that line and advance along it at a constant rate, and whose lengths agree with this motion for all but at most one streak. It sets only broad limits on their total fluxes and PSF widths and has no flux-per-unit-length tolerance, so it can link streaks whose flux per unit length differs between exposures. A diffraction spike can break into pieces that line up the same way, but it typically leaves several of them along its line, whereas an asteroid leaves only one streak per exposure. We therefore reject a tracklet when, in the exposures that hold its streaks, more than one further streak lies within \ang{;;0.3} of its line and within \ang{3} of its direction, between its first and last streaks or within one exposure-to-exposure step beyond either. The search of the third stage then runs on these tracklets as well.

When the links have been made, an image-stationarity check removes tracklets that consist of diffraction-spike segments or other features that are fixed on the sky, since such streaks can line up and mimic a moving object. For each streak, the check projects its position into the other exposures and tests whether a meaningful amount of flux remains there. A real moving object has moved elsewhere and leaves none of its own flux there, while a stationary source reappears at the same location in different exposures. As a rule, a tracklet is removed when all, or all but one, of its streaks show such flux. Further rules are used to distinguish compact sources, such as stars and galaxies, from diffraction spikes and other line-like stationary features, to avoid dropping SSO streaks that happen to blend with field objects.

Finally, the pipeline flags (without removing) streaks that are affected by image edges or field objects. A streak is flagged as `edge-cut' when one of its endpoints is close to a CCD quadrant edge, which may have truncated the streak. It is flagged as a `static blend' when the stationarity check finds flux from a fixed source, such as a star or a galaxy, along its path in the other exposures.

\subsubsection{\label{sc:Identification}Identifying known objects}

We identify known asteroids and comets among the detected objects with Sky Body Tracker \citep[\skybot;][]{berthier2006, berthier2016} in two ways. First, a tracklet takes the identity of a known object if one of its streaks lies within \ang{;;1} of the object's predicted position. Second, we compare each whole tracklet with the predicted path of every known object in the field: the direction and rate of motion of the predicted and observed streaks must agree, but for the position, we allow for a constant offset consistent with the \skybot positional uncertainty. This second method assigns each object to at most one tracklet of the visit and only adds objects that the first method missed. A tracklet identified this way counts as known if the offset is at most \ang{;;25}. With a larger offset, it counts as known only if we confirm the identity independently.

\subsection{\label{sc:Runs}Pipeline runs}

For the EES, we used the same \texttt{StreakDet} parameters that \citet{Pontinen20} optimised with simulated VIS data. When \texttt{StreakDet} crashed on an image (due to a software issue that has since been fixed), the pipeline reran it, using a lower segmentation-density parameter if necessary. This parameter sets the target fraction of pixels marked as candidate streak pixels in the initial binary segmentation, and lowering it makes the segmentation more selective. This way, we processed all 576 quadrant images for each visit. Visit 66333 yielded no tracklets, however, because the telescope pointing had apparently drifted during at least one exposure, leaving too few sharp stars for the astrometric calibration.

We ran the \texttt{StreakDet} detections used in this work on ESA Datalabs \citep{Datalabscite} in October 2025. During 2026, we reran the later steps (inter-exposure linking and identification of known objects) on the same detections several times, with improved versions of the algorithms. Two linkings appear in this paper (Table~\ref{tab:runs}): the October 2025 linking and the final catalogue. The final catalogue comes from the last 2026 rerun, in November 2026, which added the fourth linking stage. The detection metrics, completeness, astrometric accuracy, inter-visit linking, orbits, and photometry use the final catalogue. The forced NISP photometry, however, was measured at positions predicted from the October 2025 tracklets, so the tracklets that the final linking added have no forced NISP magnitudes. The taxonomy needs NISP magnitudes, so it uses the October 2025 tracklets, but with the identifications of the final catalogue.

\begin{table}
\caption{The two tracklet sets used in this paper. Both come from the same \texttt{StreakDet} detections of October 2025.}
\label{tab:runs}
\centering
\begin{tabular}{@{}lrp{4.3cm}@{}}
\hline\hline
\noalign{\vskip 1pt}
Linking & Tracklets & Used for (Sect.) \\
\noalign{\vskip 1pt}
\hline
\noalign{\vskip 1pt}
October 2025 & 13\,568 & \raggedright forced NISP photometry (\ref{sc:Photometry_NISP}); colours and taxonomy (\ref{sc:Taxonomy}) \tabularnewline
Final, 2026 & \pdcTracklets & \raggedright detection metrics, completeness, astrometric accuracy (\ref{sc:Results_det}--\ref{sc:Results_astro}); linking across visits and orbits (\ref{sc:Orbits}, \ref{sc:Results_orbit}); photometry (\ref{sc:Results_photo}) \tabularnewline
\noalign{\vskip 1pt}
\hline
\end{tabular}
\end{table}

\subsection{\label{sc:Orbits}Inter-visit linking and orbit computation}

We used the \texttt{linkTracklets} method for inter-visit linking of tracklets \citep{kubica2007}. The method links tracklets in the RA--Dec--time space by using linear and/or quadratic fits. Since the \texttt{linkTracklets} implementation cannot ingest spacecraft coordinates, we assumed that the observer is at the centre of the Earth, and confirmed through tests that the assumption is reasonable. As input, we used the tracklets of the final catalogue (Table~\ref{tab:runs}). Because a wrongly fitted length can shift a streak's midpoint along the trail, we removed streaks whose lengths differed by more than 15\% from those of all other streaks in the same tracklet. We used two kinds of positions: the midpoints of the long-exposure streaks, and the positions of LE2 catalogue sources matched to the tracklet in the short VIS exposures, where the predicted midpoint fell on a detector, and the source lay within the middle fifth of the predicted trail and had no extraction flags. To find streaks whose lengths were still wrong, we fitted a robust straight line in time through the ends of each tracklet's streaks and its short-exposure positions, and left out a streak when either of its ends lay more than \ang{;;0.3} from the line along the motion. We also left out static blends, edge-cut streaks (Sect.\,\ref{sc:Linking}), streaks whose length could not be checked, and the streaks of the first exposure of field 66310 with a broken astrometric solution.

We computed probability-density functions (PDFs) for orbital elements of the detected objects using the statistical-ranging method available in the \texttt{OpenOrb} software package \citep{granvik2009}. We started by computing orbital-element PDFs for the tracklets, that is, the positions of one object linked within one visit: up to four streak midpoints from the long exposures and up to three positions from the short exposures. Because we use only the midpoint of each streak, not its ends, statistical ranging needs a tracklet with at least two positions. We note that most of the directional and rate-of-motion information is indirectly obtained when including multiple positions in the orbit fitting.

\subsection{\label{sc:Photometry}Photometry}

We obtained the VIS magnitudes of the detected objects from the \Euclid LE2 source catalogues of the short VIS exposures. We measured their NISP magnitudes using forced photometry on \Euclid LE1 NISP images, that is, photometry at positions fixed in advance from the VIS tracklets.

\subsubsection{\label{sc:Photometry_VIS}VIS photometry}

The VIS magnitudes we use for photometry and colours are LE2 MAG\_AUTO values from the short exposures, corrected for the light their apertures miss on a trail and for LE2's background error, as described at the end of this section. The zero point derived below applies only to the magnitudes we measured on the long VIS exposures, that is, those from \texttt{StreakDet} and the aperture magnitudes we use to test them.

The zero-point magnitude, ZP, defined as the source magnitude corresponding to 1 count\,s$^{-1}$, was determined at the quadrant level for each CCD of the VIS focal plane and for each observation analysed, by calibrating against stars of \textit{Gaia} EDR3 \citep{gaia2016, gaiaEDR3}. The best estimate of the instrumental magnitude of a source is obtained in an aperture with a radius of 50 pixels. However, such a large aperture is affected by spurious effects such as cosmic rays and the flux from nearby sources. We therefore measured the instrumental magnitude in a smaller aperture with a radius of 13 pixels and corrected it to 50 pixels with an aperture correction, the difference between the magnitudes in the two apertures. The sources used for the aperture correction were identified in each quadrant with the \texttt{DAOFIND} algorithm \citep{stetson1987}. We selected bright sources with roundness and sharpness parameters in the ranges $[-1,1]$ and $[0.2,1]$, respectively, avoiding saturated stars and keeping only sources more than ten pixels from any quadrant border. Since the aperture correction is also noisy and contaminated by the same effects, we used the $3\,\sigma$-clipped mean of the aperture corrections of the sources in the quadrant. For each source matched to a \textit{Gaia} star, the reference magnitude as it would be observed in the VIS filter was predicted from the \textit{Gaia} $G$ magnitude and $G_{\rm BP}-G_{\rm RP}$ colour with the colour table of \citet[][Appendix~A]{DR1-TP002}. The source zero point is the difference between this reference magnitude and the corrected instrumental magnitude. The zero point of a quadrant is the median of its source zero points in each exposure, and then the median of these over the exposures, each after $3\,\sigma$ clipping. The median over the 144 quadrants is ${\rm ZP}=24.52$, with a standard deviation of 0.04\,mag between quadrants, and we use this value for all quadrants.

\texttt{StreakDet} measures the flux of each streak as part of its streak fit, adapted from \citet{verev2012}. We convert the flux to a magnitude with
\be \label{eq_mag}
m_{\rm SD} = -2.5\,\logten \left(\frac{F}{t}\right) + {\rm ZP}\,,
\ee
where $m_{\rm SD}$ is the apparent magnitude in the VIS band, $F$ and $t$ are the numerical values of the fitted streak flux in counts and of the exposure time in seconds, and ZP is the median zero point across all quadrants. We use the \texttt{StreakDet} fluxes in the inter-exposure linking stage.

To test how much flux \texttt{StreakDet}'s streak fit recovers, we measured the fluxes of a subset of our detected streaks using our processed LE1 VIS images with our own implementation of the pill-shaped aperture of \texttt{TRIPPy} \citep{fraser2016}. We summed the pixel values within \ang{;;1} of the fitted streak and subtracted the sky level, for which we used the $3\,\sigma$-clipped median of the pixels \ang{;;4}--\ang{;;6} from the streak. We converted the flux to an aperture magnitude using Eq.\,(\ref{eq_mag}), with the same $t$ and ZP and without aperture correction. We selected a streak for this analysis if its aperture and sky ring area were fully within the image area, the aperture had no masked pixels, and the ring had at least 50 non-masked ones. In addition, we ignored streaks with edge-cut or static-blend flags and those with non-positive aperture flux. To control for unrelated sources and errors in the sky level, we measured the same aperture \ang{;;15} and \ang{;;25} to either side of each accepted streak and took the median flux of these control apertures.

The streak fit misses part of the light, so $m_{\rm SD}$ is typically fainter than the LE2 magnitude of the same object. We therefore use the \texttt{StreakDet} magnitude $m_I = m_{\rm SD} - \pdcPhotSdMinusLe$, where \pdcPhotSdMinusLe{}\,mag is the median of $m_{\rm SD}$ minus the LE2 magnitude for the tracklets brighter than $m_{\rm SD} = 22.5$. Every tracklet has an $m_I$, so we use it for comparisons that include tracklets without an LE2 magnitude, such as between the known and unknown tracklets.

For the VIS magnitudes of the detected objects, we use the LE2 single-exposure source catalogues of the short VIS exposures from the DR1 processing (data product \texttt{DpdVisCalibratedFrameCatalog}; \citealt{DR1-TP002}). We predicted each object's position in the short exposures using a fit of constant-rate motion from our detected streak midpoints. Then, we matched the catalogue source closest to the predicted trail, within \ang{;;0.35} of it. We used MAG\_AUTO, the LE2 catalogue's AB magnitude in an elliptical aperture, corrected as described below. We accepted a match only when the predicted midpoint fell on a detector and the catalogue source was within the middle fifth of the predicted trail, had no extraction flags, and had a catalogue magnitude uncertainty below 0.1\,mag. The magnitude of a tracklet is the median over its accepted short exposures. We also tested using catalogue magnitudes from the LE2 long VIS exposures, but the LE2 pipeline does not accurately recover the long asteroid streaks. It often detects only part of a streak, so the positions and fluxes are incorrect. In the short exposures, the trails are about 6 times shorter, so their LE2 measurements are much more accurate. The longest trail with an accepted LE2 magnitude is about 20 pixels long.

On a trail, the Kron aperture of MAG\_AUTO misses part of the light, and LE2's background estimate adds an error of its own, so we corrected each magnitude for both. We injected synthetic sources, mostly trails, into the short exposures of one field and extracted them with \texttt{SourceExtractor} \citep{bertin1996}, using the settings of LE2. After the background correction described below, the recovered magnitudes of the trails were typically 0.03--0.12\,mag fainter than the injected ones, depending on brightness and rate of motion. LE2 takes the local sky level from \texttt{SourceExtractor}, which estimates it from the median and the mean of the pixel values in small patches of the image. In the short exposures, these values cluster at intervals of about one raw count. As the sky level changes from patch to patch, the mean follows it smoothly, but the median stays near one cluster and then jumps to the next. LE2 therefore subtracts too much or too little sky, by an amount that varies between and within quadrants. We measured this error at the position of each source and corrected its flux. Together, the two corrections make the accepted magnitudes a median of \pdcPhotLeTotalCorr{}\,mag brighter. The uncertainty of the correction itself has a median of \pdcPhotLeTotalCorrErr{}\,mag and adds in quadrature to the catalogue uncertainty. We kept only the magnitudes for which the background correction changed the measured flux by less than 20\% and the injections calibrate the correction at that magnitude and rate of motion. This rejected \pdcPhotLeFlaggedRows matches that pass our other cuts, 95\% of them with an uncorrected MAG\_AUTO of 22 or fainter. Section\,\ref{sc:Results_photo_VIS} compares the \texttt{StreakDet}, aperture, and LE2 magnitudes.

\subsubsection{\label{sc:Photometry_NISP}NISP photometry}

\begin{figure}
\centering
\includegraphics[width=\hsize]{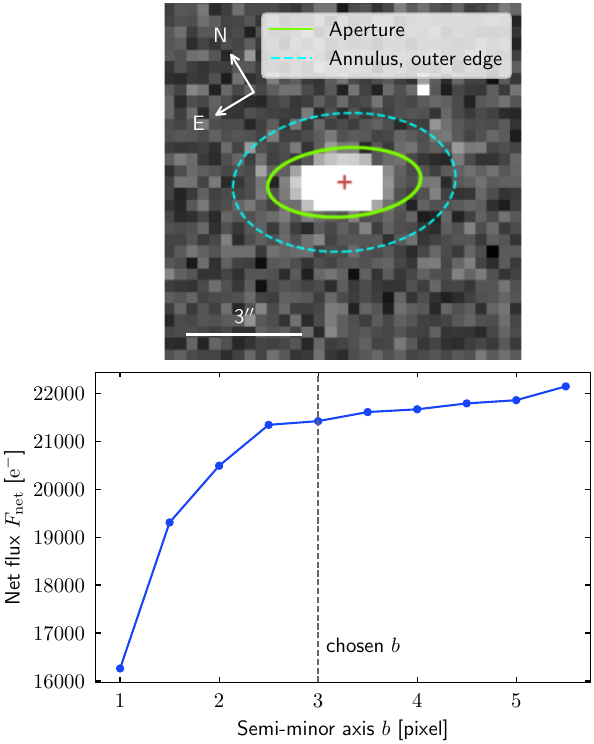}
\caption{Curve-of-growth photometry for asteroid (142255) 2002~RQ$_{106}$ in the \HE{} exposure of the fourth dither of visit 66210. \emph{Top}: NISP cutout with the selected elliptical aperture and the outer edge of the background annulus, aligned with the trajectory of the object. \emph{Bottom}: net flux as a function of the semi-minor axis $b$. The dashed line indicates the selected aperture ($b = 3.0$ pixels), where the plateau condition is met.}
\label{fig:nisp_cog}
\end{figure}

NISP operates in the NIR spectral range, conducting wide-field photometry and slitless spectroscopy. The focal plane (FP) of NISP consists of a $4\times4$ array of Teledyne Hawaii-2RG (H2RG) mercury-cadmium-telluride (HgCdTe) detectors, each made of $2048\times2048$ pixels, including a 4-pixel-wide non-light-sensitive border to provide baseline reference levels for detector monitoring and bias corrections \citep{gillard2024}. In each of the four dithers of the ROS \citep{battaglia2024}, the spectroscopic exposure taken in parallel with the 566-s VIS exposure is followed by one photometric exposure per filter (\YE, 949.6--1212.3\,nm; \JE, 1167.6--1567.0\,nm; and \HE, 1521.5--2021.4\,nm). Since the two instruments share a common field of view \citep{EuclidSkyOverview}, we use the coordinates derived by the VIS detection pipeline to determine the expected position of a candidate object on the NISP-FP in the LE1 acquisitions.

For each object and each exposure, the tracklet catalogue of the SSO detection pipeline provides, among other things, the visible photometry measured by VIS, the start, middle, and end exposure times, and the predicted position on the NISP-FP. The latter includes the predicted dither, detector, and coordinates of the pixels affected by the object at the three exposure times. SSOs are moving objects, so they appear as trails on the NISP-FP. The length of the trail is derived from the difference between the starting and ending coordinates, also allowing the quantification of the apparent velocity of the object in pixels per second. During each dither of the ROS, NISP acquires one image per filter (\JE, \HE, \YE), so an object is expected to appear up to 12 times in the catalogue. However, an object can be missing from some exposures, for example when it moves beyond the edge of the FP.

Once the SSOs are localised in the NISP images, their fluxes are measured with aperture photometry. For moving sources, the onboard processing of the detector reads biases these fluxes high. We correct the resulting magnitudes as described at the end of this section. Since the length and orientation of an SSO's trail depend on its apparent motion, the photometric analysis of each SSO is conducted by building an elliptical aperture aligned with the direction of the motion, with axes set by the trail length and a curve of growth. In practice, the ellipse is centred at the position predicted at mid-exposure and is rotated based on the angle that the trail forms with the horizontal axis of the detector. The size of the aperture is chosen with a curve of growth (Fig.\,\ref{fig:nisp_cog}). Specifically, the semi-minor axis, $b$, is increased from 1.0 to 5.5 pixels in steps of 0.5 pixels, and the semi-major axis $A$ is lengthened according to
\be \label{eq_nisp_axis}
A = \frac{L}{2} + b + 1.5\,,
\ee
where $L$ is the trail length, and 1.5 is the threshold in pixels used to consider the light spreading beyond the two edges of the trail. The value is derived following the full width at half maximum of the NISP PSF in single exposures \citep[approximately 1.2 pixels;][]{DR1-TP005}. After each step of 0.5 pixel, the net flux within the ellipse is measured. The operation ends when, during a new step, either (i) the flux increment is less than 1.5\% of the flux measured in the previous step, or (ii) the flux increment is at least 2.5 times that of the previous step and exceeds 10\% of the maximum increment along the entire curve. In the first case, the entire object is considered to be included within the aperture, and the selected value of $b$ corresponds to the step at which the first criterion is met. On the other hand, the second condition accounts for the possibility that a nearby source (e.g., a star or a high-energy cosmic ray) is included within the ellipse. In this case, the selected value of $b$ corresponds to the step immediately preceding the one at which the second criterion is met, since the latter is expected to include the nearby source. If neither condition is met, the largest value, 5.5 pixels, is used. The net flux, $F_\mathrm{net}$, is then computed inside the obtained ellipse as
\be \label{eq_nisp_flux}
F_\mathrm{net} = \sum_{i \in \varepsilon} C_i - N_\varepsilon\,\tilde{B}\,,
\ee
where $\varepsilon$ is the set of pixels inside the aperture, $N_\varepsilon$ their number, and $C_i$ the intensity of pixel $i$ in electrons. The background $\tilde{B}$ is computed as the median of the counts of the pixels included in an annulus that extends from the ellipse to semi-axes three pixels larger (i.e., $A+3$ and $b+3$; Fig.\,\ref{fig:nisp_cog}). Both net flux and background are computed in electrons by converting the analogue-to-digital units (ADU) used to express the NISP acquisition through
\be \label{eq_nisp_adu}
\mathrm{electrons} = \left(\mathrm{ADU} - 1024\right)\,\mathrm{gain}\,.
\ee
The gain is between 1.81 and 1.97 electrons per ADU, depending on the detector. Apart from this conversion, the LE1 acquisitions are used as they are.

We approximate the uncertainty of the net flux by the Poisson noise of all the electrons in the aperture, from the object and the background,
\be \label{eq_nisp_fluxerr}
\sigma_F = \sqrt{\sum_{i \in \varepsilon} C_i} = \sqrt{F_\mathrm{net} + N_\varepsilon\,\tilde{B}}\,,
\ee
where the second form follows from Eq.\,(\ref{eq_nisp_flux}). These are the Poisson-noise terms of the CCD equation \citep{howell1989}.
Finally, the AB magnitude, $m_\mathrm{AB}$, is obtained by dividing the net flux by the effective integration time of the exposure, $t_\mathrm{exp} = 87.24$\,s, and adding the zero point $\mathrm{ZP}_\mathrm{AB}$, so that
\be \label{eq_nisp_mag}
m_\mathrm{AB} = -2.5\,\logten\left(\frac{F_\mathrm{net}}{t_\mathrm{exp}}\right) + \mathrm{ZP}_\mathrm{AB}\,.
\ee
Here $F_\mathrm{net}$ and $t_\mathrm{exp}$ are numerical values in electrons and seconds. The values of the zero point, specific to each band, are derived from the nominal values presented in \citet{Schirmer-EP18}: 25.04, 25.26, and 25.21 for \YE, \JE, and \HE, respectively, with an uncertainty $\sigma_\mathrm{ZP} = 0.05$. The uncertainty of the magnitude, $\sigma_m$, is computed by combining that of the net flux and of the zero point, following the equation
\be \label{eq_nisp_magerr}
\sigma_m = \sqrt{\left(\frac{2.5}{\ln 10}\,\frac{\sigma_F}{F_\mathrm{net}}\right)^2 + \sigma_\mathrm{ZP}^2}\,.
\ee
For $F_\mathrm{net}$ equal to zero or below, the magnitude is not defined.

For moving sources, the magnitudes of Eq.\,(\ref{eq_nisp_mag}) are biased by how NISP processes its detector reads on board. NISP reads its detectors non-destructively and sends one signal value per pixel to the ground, estimated on board from 64 reads averaged in four groups \citep[equations~5--7 of][]{EU-Cogato}. The estimator assumes a constant flux in the pixel. It is built on the squared differences between consecutive group averages. For the same signal between the first and the last group, it returns a larger value when the charge arrives unevenly. This is the case for a moving source, whose light crosses a pixel during only part of the exposure (Fig.~\ref{fig:macctrail}). The NISP fluxes of SSOs are therefore overestimated, whereas steady sources such as stars, and the zero points derived from them, are unaffected. We call this bias the `over-read', $o = 2.5\,\logten(F_\mathrm{est}/F_\mathrm{lin})$, where $F_\mathrm{est}$ is the onboard estimate and $F_\mathrm{lin}$ the difference between the mean of the last and that of the first group of reads, both summed over the same aperture after background subtraction. On average, it is positive for a moving source, and adding it to a measured magnitude corrects that magnitude. 

We compute the correction with a model of the estimator that has no free parameter. Simulated trails, read out through the estimator and measured in the elliptical aperture and background annulus, give $o$ as a function of band, true magnitude (16 to 23.5), apparent speed (10 to 80\,arcsec\,h$^{-1}$), and $b$ (1.5 to 3.5 pixels). For the measurements outside these ranges, we use the nearest value in the grid. For each measurement, that is, one object in one exposure, we interpolate these values and solve $m = m_\mathrm{obs} + o(m)$ for the true magnitude $m$, where $m_\mathrm{obs}$ is the magnitude of Eq.\,(\ref{eq_nisp_mag}) minus its median difference from the LE2 catalogue magnitude, per band and $b$, which stands in for an aperture correction. We then add $o$ to $m_\mathrm{AB}$ itself, without that offset. In \YE, \JE, and \HE, the median $o$ of our measurements is 0.23, 0.21, and 0.20\,mag at $m_\mathrm{obs}$ of 16--19 and falls to 0.11, 0.09, and 0.08\,mag at 21--22 and to 0.08, 0.07, and 0.06\,mag at 22--22.5. The correction is a mean for a given magnitude, speed, and aperture.

The spacecraft transmits the 64 reads of only one science row per detector, as housekeeping data, which lets us test the model. At 41 visually selected crossings of these rows by trails of SSOs brighter than NISP magnitude 21.5, the best-fitting scale between the excess $F_\mathrm{est}/F_\mathrm{lin}-1$ computed from the reads and that predicted by the same model is $0.979\pm0.015$ (Appendix~\ref{app:hk_rows}). At 37 of these crossings, the over-read from forward-model fits of the whole trail with \texttt{macctrail} \citep{Copin-macctrail} differs from our $o$ by $-0.004$\,mag in the median and 0.027\,mag RMS (Appendices~\ref{app:macctrail} and \ref{app:whole_trails}). For trails fainter than magnitude 21.5, the correction is a simulation prediction. We adopt a systematic uncertainty for $o$: 3\% of $o$ for the uncertainty of the model's scale, common to all bands, added in quadrature to 0.015\,mag, common to the measurements of a band but independent between bands. Neither part averages down over repeated measurements, and neither is included in $\sigma_m$. The LE2 NISP magnitudes are corrected in the same way, with $o$ computed over a stamp of $31\times31$ pixels as a stand-in for the catalogue's aperture and with 0.02\,mag in place of 0.015\,mag.

\section{\label{sc:Performance}Results}

We analysed the performance of the detection pipeline by comparing the detected objects to previously known asteroids and comets, identified as described in Sect.\,\ref{sc:Identification}. We first describe the detected tracklets, their completeness for known objects, and their astrometric accuracy, then the orbits and the photometry of the detected objects, and finally their colours and taxonomic classes. Table~\ref{tab:runs} shows which tracklet set each section uses.

\subsection{\label{sc:Results_det}Detection metrics}

We detected \pdcDetections individual streaks in \pdcTracklets tracklets. Of those, \pdcKnownDetections (\pdcKnownDetectionsPercent) streaks in \pdcKnownTracklets tracklets belong to \pdcKnownObjects known objects. \skybot identified 96\% of these tracklets. We identified the objects of the remaining tracklets with Jet Propulsion Laboratory (JPL) Horizons ephemerides for \Euclid \citep{giorgini1996} and the JPL Small-Body Identification service,\footnote{\url{https://ssd.jpl.nasa.gov/tools/sb_ident.html}} or with \skybot predictions that have large positional uncertainties, or with a joint orbit fit of the object's Minor Planet Center observations and our tracklets. These objects include comet 472P/NEAT-LINEAR and asteroids whose tracklets \skybot left unmatched or only probably matched. The remaining \pdcUnknownDetections streaks (\pdcUnknownDetectionsPercent) in \pdcUnknownTracklets tracklets do not match known objects, suggesting that they are from previously unknown objects. Of the tracklets, \pdcFourStreakTracklets have streaks in all four exposures and \pdcThreeStreakTracklets in three. On average, there are \pdcDetectionsPerKnownObject streaks for each known object.

\begin{figure}
    \centering
    \includegraphics[width=\hsize]{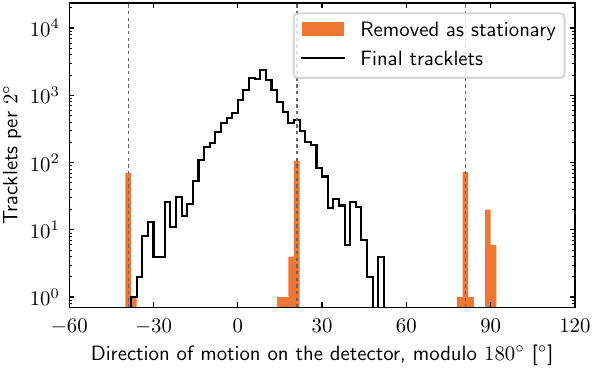}
    \caption{Direction of motion of the tracklets on the VIS detector, modulo \ang{180}, measured from the pixel rows towards the columns, per \ang{2} bin on a logarithmic scale: the final tracklets (black line) and those removed by the image-stationarity check (orange). The dotted lines mark the diffraction-spike directions, at \ang{-39}, \ang{21}, and \ang{81} on the detector (position angles of \ang{20}, \ang{80}, and \ang{140} on the sky). The roll of the focal plane changed by less than \ang{1} during the survey.}
    \label{detector_angles_plot}
\end{figure}

\begin{figure}
    \centering
    \includegraphics[width=\hsize]{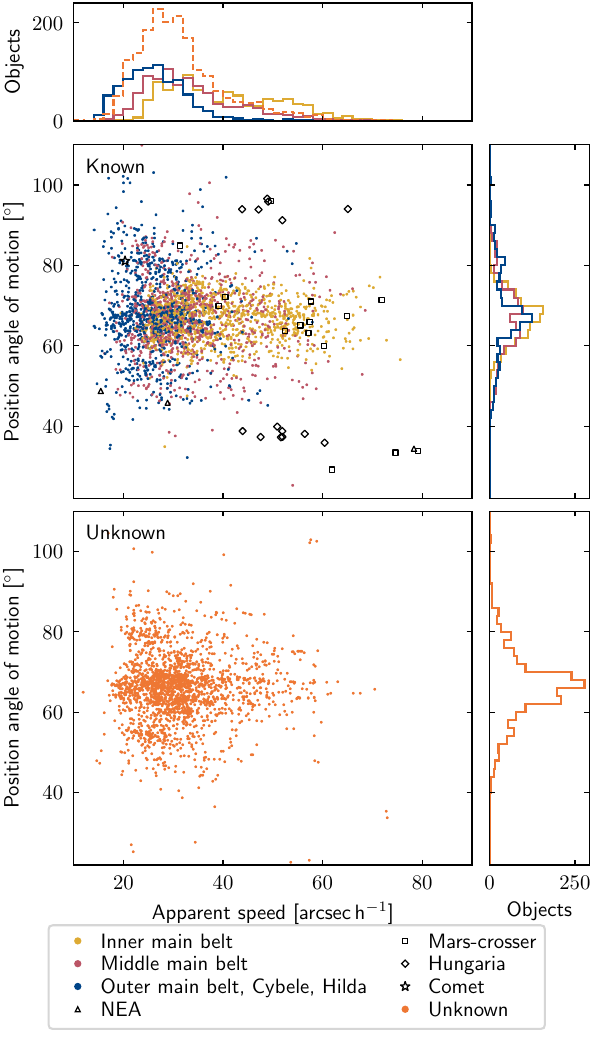}
    \caption{Position angle of motion, measured east of north, against apparent speed, one point per object at the median over its tracklets, each tracklet's motion taken from its first to its last detection. The distributions above and on the right count objects, and the one above also shows the unknown objects (dashed). \emph{Top}: known objects, coloured by orbital class (Table\,\ref{tab:orbit_classes}); the few NEAs, Mars-crossers, Hungarias, and the comet are drawn as open symbols over the other points and are not counted in the distribution panels. \emph{Bottom}: unknown objects. Unknown tracklets that we linked between visits count as one object, and every other unknown tracklet as one, so an object observed in several visits but never linked can count more than once. 2024~AF$_2$, at a median of 226\,arcsec\,h$^{-1}$, lies outside the plotted range.}
    \label{dispersion_ang_vel_plot}
\end{figure}

Even after tightening the inter-exposure linking requirements, some false-positive detections remained. These were associated with long diffraction spikes from bright stars. \texttt{StreakDet} detected shorter segments of a long diffraction spike, so different detected parts happened to align across consecutive exposures, creating the appearance of an approximately steadily moving object. The image-stationarity check (Sect.\,\ref{sc:Linking}) removed \pdcProbeRemovedTracklets tracklets in \pdcProbeRemovedVisits visits as stationary. Most of them lie along three axes, at position angles of about \ang{20}, \ang{80}, and \ang{140}, which are the directions of the diffraction spikes in these images, and 26 lie along the pixel columns of the detector (Fig.\,\ref{detector_angles_plot}). A visual review of the cutout images of all removed tracklets found one real object among them, the known asteroid (194890) 2002~AQ$_{83}$, which the fourth linking stage had linked and the check removed in error. Measured on the detector, no final tracklet moves within \ang{1} of the spikes at position angles \ang{20} and \ang{140}, whereas 429 move within \ang{1} of the spike at \ang{80}, which lies among the typical directions of asteroid motion (Fig.\,\ref{dispersion_ang_vel_plot}). A visual review of all remaining tracklets found \pdcFalsePositiveTracklets false positives, formed from diffraction-spike segments or from moving ghosts or reflections. Nineteen of them came from the fourth linking stage. The false-positive fraction is therefore \pdcFalsePositivePercent of all tracklets and \pdcFalsePositiveUnknownPercent of those not matched to known objects. We excluded these \pdcFalsePositiveTracklets false positives from our final catalogue and from all counts in this paper. Since the inter-exposure linking and the stationarity check were tuned on these data, the false-positive fraction may be higher in other \Euclid data.

The detections that \skybot identified were at a solar elongation of about \pdcSolarElongation, far from opposition. The phase angle is the angle between the directions to the Sun and to \Euclid as seen from the object, and it affects how much of the object's sunlit side \Euclid sees and how bright the object appears \citep[see, e.g.,][]{muinonen2010, xenos2026}. The phase angle of any known object changed little between its detections, by at most about \pdcPhaseMaxChange, so we describe each object by its median phase angle. These values range from \pdcPhaseMin to \pdcPhaseMax, the largest belonging to the NEA 2024~AF$_2$. Their median is \pdcPhaseMedian, with the central 90\% between \pdcPhasePercentileFive and \pdcPhasePercentileNinetyFive. The median is \pdcPhaseInner in the inner and \pdcPhaseOuter in the outer main belt, using \skybot classes.

Table~\ref{tab:orbit_classes} lists the known objects by their \skybot orbital class. We find that 2665 objects out of \pdcKnownObjects (98\%) are main-belt objects (MBOs). This predominance is consistent with the apparent motions in Fig.~\ref{dispersion_ang_vel_plot}: most detected objects have motions characteristic of MBOs (up to about 80\,arcsec\,h$^{-1}$). The apparent speed also separates the main-belt classes: inner-belt objects move fastest and outer-belt objects slowest. The Hungarias and many Mars-crossers move faster than most MBOs and in other directions, and two of the four NEAs move faster than any MBO. There are approximately three orders of magnitude more MBOs than NEOs in a given range of absolute magnitude $H_V$ \citep{jedicke2015}. Hence identifying four known NEOs is in broad agreement with the expectation. This comparison ignores two effects that act in opposite directions. NEOs are typically detected at smaller distances from both the observer and the Sun, so they appear brighter than MBOs with a similar $H_V$. They also move faster, so their recorded apparent brightness is more likely to suffer from trailing losses.

\begin{table}
    \caption{Detected known objects per \skybot orbital class.}
    \label{tab:orbit_classes}
    \centering
    \setlength{\tabcolsep}{4pt}
\begin{tabular}{@{}llrrr@{}}
\hline\hline
\noalign{\vskip 1pt}
Class & Limits & Objects & Tracklets & Speed \\
& [au] & & & [$^{\prime\prime}$\,h$^{-1}$] \\
\noalign{\vskip 1pt}
\hline
\noalign{\vskip 1pt}
\multicolumn{5}{@{}l}{Near-Earth asteroids} \\
\quad Apollo & $q < 1.017$ & 3 & 10 & 78 \\
\quad Amor & $1.017 \le q < 1.3$ & 1 & 4 & 226 \\
Mars-crosser & $1.3 \le q \le 1.666$ & 15 & 76 & 57 \\
Hungaria & $q > 1.666$ & 14 & 59 & 52 \\
\multicolumn{5}{@{}l}{Main belt} \\
\quad Inner & $2.0 \le a < 2.5$ & 954 & 4387 & 40 \\
\quad Middle & $2.5 \le a < 2.82$ & 887 & 3947 & 32 \\
\quad Outer & $2.82 \le a < 3.27$ & 824 & 3413 & 26 \\
Cybele & $3.27 \le a < 3.7$ & 10 & 40 & 20 \\
Hilda & $3.7 \le a < 4.6$ & 11 & 50 & 28 \\
Comet & \dots & 1 & 6 & 20 \\
\noalign{\vskip 1pt}
\hline
\noalign{\vskip 1pt}
All & & 2720 & 11\,992 & 32 \\
\noalign{\vskip 1pt}
\hline
\end{tabular}

    \tablefoot{Each object is counted once, with its tracklets and the median apparent speed of those tracklets, from each tracklet's first to its last detection. For \pdcClassFromSsodnetObjects objects that \skybot did not identify, we use the class that \ssodnet \citep{berthier2023} assigns, from the same set of class names as \skybot. Thirteen objects that \ssodnet does not list are classed from their JPL orbits. The limits are those of the \skybot population classes (\url{https://ssp.imcce.fr/webservices/skybot/}), on the semi-major axis $a$ or the perihelion distance $q$. The \skybot definitions also require $a$ between $1\au$ and $2\au$ for the first four classes, but \ssodnet places 2024~AF$_2$ ($a = 2.83$\,au) among the Amors.}
\end{table}

\begin{figure*}
    \centering
    \includegraphics[width=\textwidth]{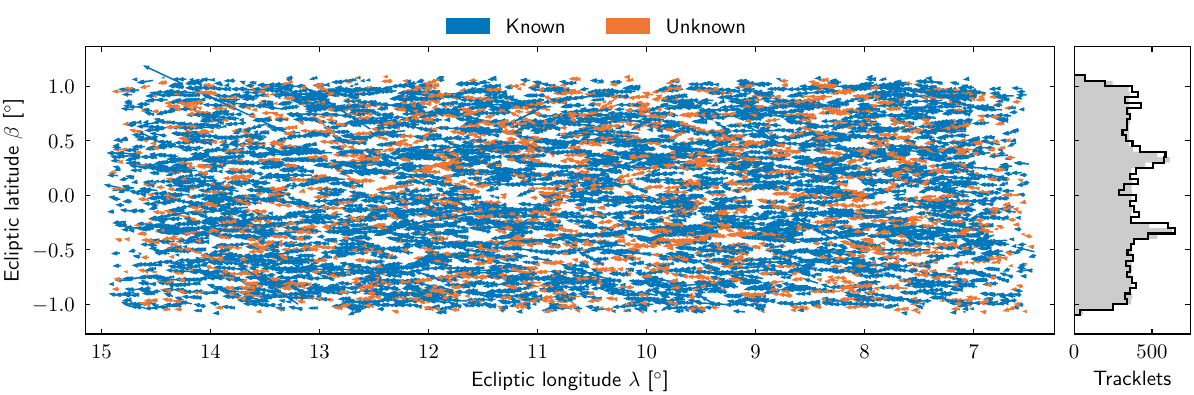}
    \caption{All detected tracklets in ecliptic coordinates (J2000 mean ecliptic), drawn as arrows from the first to the last detection, 10 times longer than the motion. \emph{Right}: number of detected tracklets per \ang{0.05} bin of ecliptic latitude (black line) and the number expected from the coverage of Fig.\,\ref{field_map_plot} alone, for a uniform latitudinal density, scaled to the same total (grey area).}
    \label{ecliptic_detections_plot}
\end{figure*}

\begin{figure}
    \centering
    \includegraphics[width=\hsize]{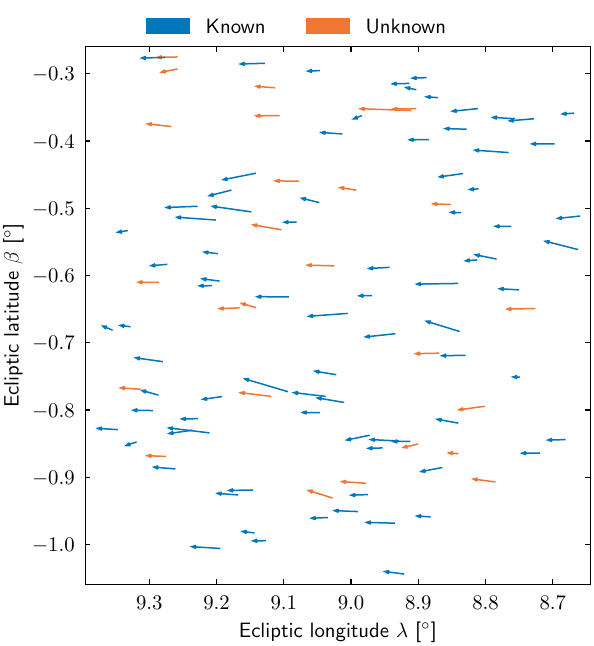}
    \caption{Tracklets detected in field 66244, drawn as arrows from the first to the last detection, 5 times longer than the motion.}
    \label{arr_graphs}
\end{figure}

Figure\,\ref{ecliptic_detections_plot} shows all detected tracklets on the sky, and Fig.\,\ref{arr_graphs} those of one field. The right panel of Fig.\,\ref{ecliptic_detections_plot} presents the number of detected tracklets as a function of ecliptic latitude. Detections increase substantially between \ang{0.2} and \ang{0.4} from the ecliptic plane. This increase is caused by the higher geometric coverage in that latitude range, because adjacent rows of the EES fields overlap there (Fig.\,\ref{field_map_plot}).

\begin{figure}
    \centering
    \includegraphics[width=\hsize]{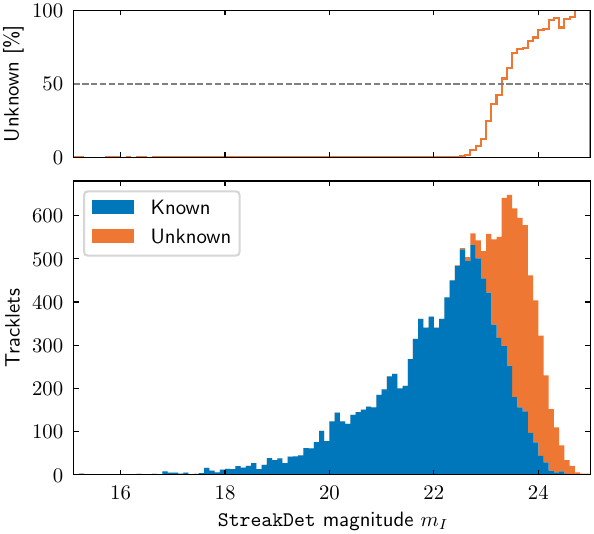}
    \caption{Detected tracklets against their \texttt{StreakDet} magnitude $m_I$, the median over the tracklet's streaks. \emph{Bottom}: tracklets per 0.1\,mag bin, stacked by whether they match a known object. \emph{Top}: unknown tracklets as a percentage of all tracklets in each bin; the dashed line marks 50\%. The counts are tracklets, so an object seen in several fields counts once in each.}
    \label{known_unknown_plot}
\end{figure}

The unknown tracklets are faint (Fig.\,\ref{known_unknown_plot}). To compare them with the known ones, we use the \texttt{StreakDet} magnitudes $m_I$, which every tracklet has, whereas many faint tracklets lack LE2 magnitudes. The median $m_I$ of the unknown tracklets is \pdcUnknownMedianMag, \pdcUnknownMinusKnownMedianMag{}\,mag fainter than that of the known tracklets, \pdcKnownMedianMag. Only \pdcUnknownBrightTracklets of the \pdcUnknownTracklets unknown tracklets have $m_I$ brighter than 23, while \pdcUnknownFaintPercent of all tracklets with $m_I$ fainter than 23.5 are unknown.

\begin{figure}%
    \centering
    \includegraphics[width=\hsize]{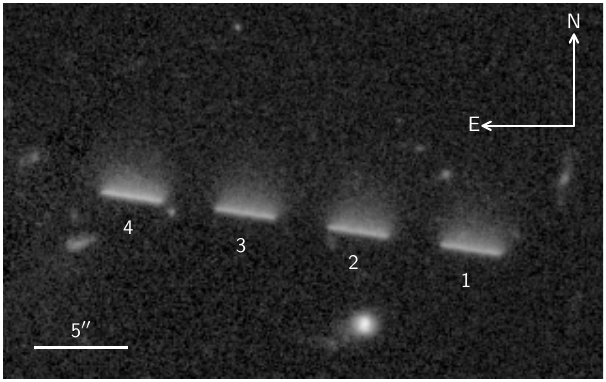}
    \caption{Comet 472P/NEAT-LINEAR in field 66295, stacked as in Fig.\,\ref{sso_galaxy} from the four 566-s VIS exposures of 28 December 2023, with the same upper limit of the asinh stretch. North is up, and east is to the left. Each of the four streaks, numbered in time order, has a fan of diffuse light to the north. Most of the fourth streak lies where only three exposures overlap, so there it is about a third as bright as in its own exposure, not a quarter. The pixel rejection spares the pixels within \ang{;;5} of the comet's predicted streak in its own exposure. \texttt{StreakDet} detected the comet in all four exposures.}
    \label{comet}
\end{figure}

One of the detected objects is the Jupiter-family comet 472P/NEAT-LINEAR (P/2002~T6; Fig.\,\ref{comet}). It appears in six fields and 19 exposures, with a visible tail in all of them. \skybot listed it under its provisional designation and did not match it, because its predicted position for \Euclid was \ang{;7.3;} off, although its geocentric prediction agrees with JPL Horizons to \ang{;;0.13}. JPL Horizons ephemerides \citep{giorgini1996} for \Euclid match our positions to \ang{;;0.45}--\ang{;;0.64}.

The streaks of 472P are also the widest in the catalogue: they are wider than streaks of similar brightness in the same exposures by \pdcWidthCometZMin--\pdcWidthCometZMax{} robust standard deviations (the robust standard deviation, or normalised median absolute deviation, is 1.4826 times the median absolute deviation from the median and equals the standard deviation for a Gaussian distribution). The next widest tracklet belongs to an unknown object whose streaks of consistent length, in the two visits where we found it, are \pdcWidthCandidateZMin--\pdcWidthCandidateZMax{} robust standard deviations wider. Its path, predicted from these two tracklets, crossed the fields of five visits in about 15\,h on 27 December 2023. Measured in the images at the predicted positions, the object is \pdcWidthCandidateRatioMin--\pdcWidthCandidateRatioMax{} times as wide as the median tracklet of similar brightness in each of these visits. Its $m_I$ is about 23.5, and it moves at about 12\,arcsec\,h$^{-1}$, more slowly than any other tracklet. Statistical ranging of its positions in these visits leaves the orbit poorly constrained but places the object 4--6\,au from the Sun. Its orbit is very unlikely to be that of a Jupiter Trojan or to lie inside that of Jupiter, as main-belt orbits do, and is most probably that of a Jupiter-family comet. Both its width and its orbit thus make it a candidate comet.

\subsection{\label{sc:Results_recall}Completeness for known objects}

\begin{figure}
    \centering
    \includegraphics[width=\hsize]{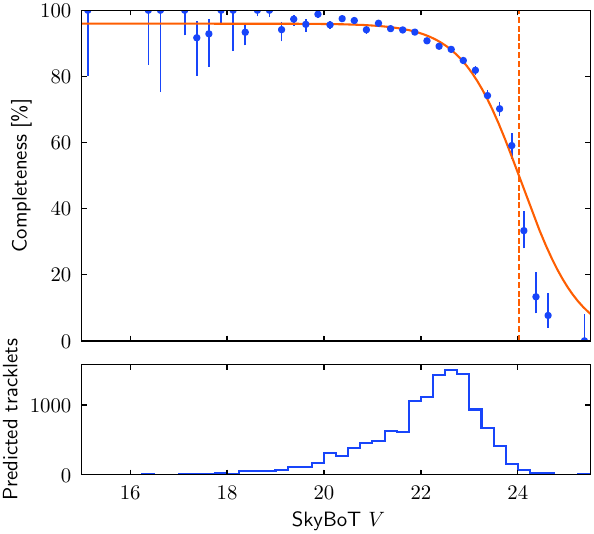}
    \caption{Completeness for known objects against their \skybot $V$ magnitude. \emph{Top}: fraction of predicted tracklets found per 0.25\,mag bin, with nominal 68\% Wilson score intervals that treat the predicted tracklets as independent. The solid line is the fitted curve of Eq.\,(\ref{eq_recall}), and the dashed line marks $V_{50}$, where the fitted completeness falls to 50\%. \emph{Bottom}: predicted tracklets per bin. Predicted tracklets with $V$ fainter than 25.5, none of which were found, are included in the fit but not shown.}
    \label{recall_plot}
\end{figure}

We measured the detection completeness of the known objects by using the \skybot predictions. For each known object in each field, the pipeline predicts the position and length of the trail in each of the four exposures based on the \skybot data. We call the predicted trails of one object in one field a `predicted tracklet'. An exposure is usable when at least 80\% of the trail falls on the CCDs, the trail is at least nine pixels long, and part of it lies at least 20 pixels inside a quadrant. The reasons are that \texttt{StreakDet} detects virtually no streaks shorter than nine pixels \citep{Pontinen20} and its detection rate drops sharply near the top and bottom edges of each quadrant, where rows of empty pixels distort its local background estimate. A predicted tracklet is detectable when at least three of its exposures are usable, which is the minimum that the inter-exposure linking requires. Our completeness sample contains only detectable predicted tracklets. We excluded comet 472P, whose \skybot position for \Euclid was \ang{;7.3;} off, and field 66333, which yielded no tracklets.

\skybot lists the known objects predicted in a field at a given epoch with one query, whereas a JPL Horizons ephemeris request requires a specified target. We therefore took the objects from \skybot, but each object's position and $3\,\sigma$ positional uncertainty (the larger of the RA and Dec values) in each usable exposure from JPL Horizons ephemerides for \Euclid \citep{giorgini1996}, because for some objects the \skybot uncertainties differed greatly from those of JPL. We dropped the \pdcRecallJplDroppedVisits predicted tracklets whose Horizons $3\,\sigma$ positional uncertainty exceeded \ang{;;10} in at least one usable exposure, because for them a missing detection could also mean a wrong prediction. This left \pdcRecallVisits predicted tracklets of \pdcRecallObjects objects. We applied an upper limit of \pdcSkybotQueryErrPosArcsec{}$''$ to the \skybot positional uncertainty when selecting the objects, so the sample contains no objects with larger \skybot uncertainties. Because the sample starts from predictions rather than our detections, it is a slightly different set from the \pdcKnownObjects detected known objects. The prediction set includes objects that we did not find and omits found objects that fail one of its cuts. Most of the omitted ones are objects that \skybot did not return and that we identified with JPL ephemerides.

A predicted tracklet is counted as found when one of our tracklets lies on the predicted trail in at least two usable exposures, that is, inside a box that extends beyond the trail on every side by \ang{;;1} plus the $3\,\sigma$ uncertainty. We match the whole trail rather than just its midpoint, because \texttt{StreakDet} sometimes identifies one or both streak endpoints, and thus the midpoint, incorrectly. An identified tracklet that matches several predicted tracklets counts towards the one that is both the closest and the least uncertain. If no predicted tracklet is both, it counts towards none of them, which leaves \pdcRecallContestedVisits predicted tracklets not found.

We define the completeness as the fraction of the predicted tracklets in the sample that are found. Many objects appear in several fields, so the predicted tracklets are not independent. Therefore, we estimate the 68\% uncertainties from 500 bootstrap resamplings of whole objects, that is, a cluster bootstrap over objects \citep{efron1993}. Of the \pdcRecallVisits predicted tracklets, \pdcRecallFoundVisits are found, resulting in a completeness of \pdcRecallPercent, with an uncertainty of \pdcRecallPercentUnc percentage points. Counted by object, \pdcRecallFoundObjects of the \pdcRecallObjects objects (\pdcRecallFoundObjectsPercent) are found in at least one field. This number is higher than the completeness per predicted tracklet because most objects appear in several fields, giving our pipeline multiple opportunities to detect them. The completeness depends on the magnitude distribution of the sample, so we describe it as a function of the \skybot magnitude $V$ (Fig.\,\ref{recall_plot}) using a three-parameter logistic function \citep[their equation~15]{jedicke2016},
\be \label{eq_recall}
R(V) = \frac{p}{1 + \exp\left[(V - V_{\rm mid})/w\right]}\,,
\ee
where $R(V)$ is the probability that a predicted tracklet of magnitude $V$ is found, $p$ is the plateau that $R$ approaches for bright objects, $V_{\rm mid}$ is the magnitude at which $R$ has fallen to $p/2$, and $w$ is the width of the drop in magnitudes. We fitted $p$, $V_{\rm mid}$, and $w$ to the individual found and missed predicted tracklets using maximum likelihood, without binning. The plateau $p$ is \pdcRecallPlateauPercent, the width $w$ is \pdcRecallWidthMag{}\,mag, and the completeness falls to 50\% at $V_{50} = V_{\rm mid} + w \ln(2p - 1) = \pdcRecallHalfMag \pm \pdcRecallHalfMagUnc$, slightly brighter than $V_{\rm mid}$ because $p$ is below 1. To check that uncertain orbits do not bias the fit, we repeated the fit with only the predicted tracklets whose $3\,\sigma$ uncertainty is at most \ang{;;1} in every usable exposure, which gives nearly the same result, $p = \pdcRecallPreciseOrbitPlateauPercent$ and $V_{50} = \pdcRecallPreciseOrbitHalfMag$. For predicted tracklets with $V$ fainter than about 24, the measured completeness falls faster than the fit (Fig.\,\ref{recall_plot}).

Trailing causes a fast object's light to spread over more pixels, and longer trails more frequently reach a quadrant edge. Therefore, we applied the fit in three ranges of apparent speed, with all three parameters of Eq.\,(\ref{eq_recall}) refitted independently in each range. We calculated the apparent speed as the great-circle separation of JPL's predicted positions at the earliest and latest usable exposures of the visit, divided by the elapsed time. The ranges were selected to facilitate comparison with the slow-speed range of the simulations of \citet{Pontinen20}, while ensuring sufficient predicted tracklets in each range. The ranges, in arcsec\,h$^{-1}$, are up to \pdcRecallSlowMaxSpeed{} (\pdcRecallSlowVisits predicted tracklets of \pdcRecallSlowObjects objects), \pdcRecallSlowMaxSpeed{}--\pdcRecallFastMinSpeed{} (\pdcRecallMidVisits of \pdcRecallMidObjects), and above \pdcRecallFastMinSpeed{} (\pdcRecallFastVisits of \pdcRecallFastObjects). An object observed at different speeds in different fields is counted in each relevant range. The 50\% magnitude decreases as speed increases, from $V_{50} = \pdcRecallSlowHalfMag \pm \pdcRecallSlowHalfMagUnc$ in the slowest range, through $\pdcRecallMidHalfMag \pm \pdcRecallMidHalfMagUnc$, to $\pdcRecallFastHalfMag \pm \pdcRecallFastHalfMagUnc$ in the fastest range. If we keep only predicted tracklets with a $3\,\sigma$ uncertainty of at most \ang{;;1}, the three values are \pdcRecallSlowPreciseOrbitHalfMag, \pdcRecallMidPreciseOrbitHalfMag, and \pdcRecallFastPreciseOrbitHalfMag; the largest change occurs in the fastest range and exceeds its bootstrap uncertainty. The uncertainties are object-bootstrap uncertainties and are conditional on the sample, the predicted magnitudes, and the fitted curve. They do not account for the choice of ranges. These values characterise the recovery of the entire pipeline, from detection to linking and matching, within each range, rather than the loss from a single trailed exposure.

To analyse why bright objects are missed, we inspected the \pdcRecallBrightMissVisits predicted tracklets with $V$ brighter than 20 that were not found (\pdcRecallBrightMissObjects objects), both in cutout images and in the \texttt{StreakDet} output catalogues before linking. None of them had three clean streaks. In 19 of them, fewer than three exposures had a streak that matched the predicted trail. In the remaining one, one of the three streaks of (34126) Cornaa lay directly on a galaxy that was also detected in other exposures, so the removal of static streaks deleted it. Of the missed tracklets, \pdcRecallBrightMissEdgeZone lost a streak near a quadrant edge, \pdcRecallBrightMissStarSpike crossed or touched a diffraction spike or ghost of a bright star, \pdcRecallBrightMissGalaxyBlend lay on or next to a galaxy, \pdcRecallBrightMissAstrometry had an astrometric problem, and \pdcRecallBrightMissCosmicRay touched a cosmic-ray hit.

The inspection above covers only the missed tracklets with $V$ brighter than 20. To separate losses in the detection from losses in the linking at all magnitudes, we also used our own tracklets as predictions in a `re-detection test'. We extrapolated each known or unknown tracklet of the final catalogue at its measured rate of motion to the exposures of every other visit within 1.2\,d. We kept the predictions with at least three usable exposures, as defined above: \pdcRedetPredictions predictions from \pdcRedetTracklets tracklets. Each prediction has the magnitude $m_I$ of its tracklet. At each predicted position, we searched all streaks detected in the October 2025 \texttt{StreakDet} run, whether or not the linking used them. We count a streak as consistent with the prediction if it lies within \ang{;;10} of the predicted position, if its length differs from that of the tracklet by at most 45\% of the larger of the two, and if its direction is within \ang{10} of the tracklet's motion. A detected streak with a badly fitted length therefore counts as not detected. With the predictions shifted by \ang{;;60}, a consistent streak was found by chance in \pdcRedetChancePercent of the usable exposures. We did not correct the fractions below for this. A prediction counts as matched if a tracklet of the final catalogue lies within \ang{;;10} of it at the mean epoch of the visit's exposures.

Unlike in the \skybot test, every object in the re-detection test has already been detected in another visit, which favours objects that are easy to detect. The match also differs: it uses a single separation instead of trail boxes in at least two usable exposures. Even so, for known objects the re-detection test reproduces the binned completeness of Fig.\,\ref{recall_plot} to within \pdcRedetRecallMaxDiff in every 0.25\,mag bin brighter than $V = 23.75$ that contains at least 50 predictions. In a usable exposure, \texttt{StreakDet} detects a consistent streak of a known object with a probability of \pdcRedetExposureBright at $m_I$ brighter than 21, \pdcRedetExposureFaintA at $m_I$ between 23.5 and 24, and \pdcRedetExposureFaintB between 24 and 24.5. The linking requires streaks in at least three exposures. The probability that at least three usable exposures hold a consistent streak is \pdcRedetThreeBright, \pdcRedetThreeFaintA, and \pdcRedetThreeFaintB in the same ranges. Of the predictions of known objects with consistent streaks in at least three usable exposures, the fraction matched by a tracklet is \pdcRedetLinkBright, \pdcRedetLinkFaintA, and \pdcRedetLinkFaintB in the same ranges. The linking therefore loses almost none of the bright objects for which the detection provides three consistent streaks, and at the faint end, most missed predictions lack three consistent streaks.

Of the known objects that \skybot predicts slower than 10\,arcsec\,h$^{-1}$ in at least one visit, \pdcSlowObjects have predicted positions on our detectors (field 66333 was not checked). Of these, \pdcSlowKbos are Kuiper belt objects (KBOs) with predicted $V$ magnitudes of \pdcSlowKboVmin--\pdcSlowKboVmax. These KBOs move at most \pdcSlowKboMaxRate{}\,arcsec\,h$^{-1}$, less than one pixel during a long VIS exposure, so they appear as point sources rather than streaks. Their predicted trails are too short for the completeness test above, and none of them is among our tracklets. We therefore searched for them in the LE2 single-exposure catalogues of VIS and NISP, around their positions predicted by JPL Horizons. We discarded sources that recur at the same position in at least two exposures taken after the object had moved on, and accepted the remaining sources only if, together, they follow the predicted motion better than a fixed position. We found matches for all \pdcSlowKbos KBOs, \pdcSlowKboMultiVisit of them in more than one visit, with \pdcSlowKboDetections catalogue detections in total.

\subsection{\label{sc:Results_astro}Astrometric accuracy}

\begin{figure}
    \centering
    \includegraphics[width=\hsize]{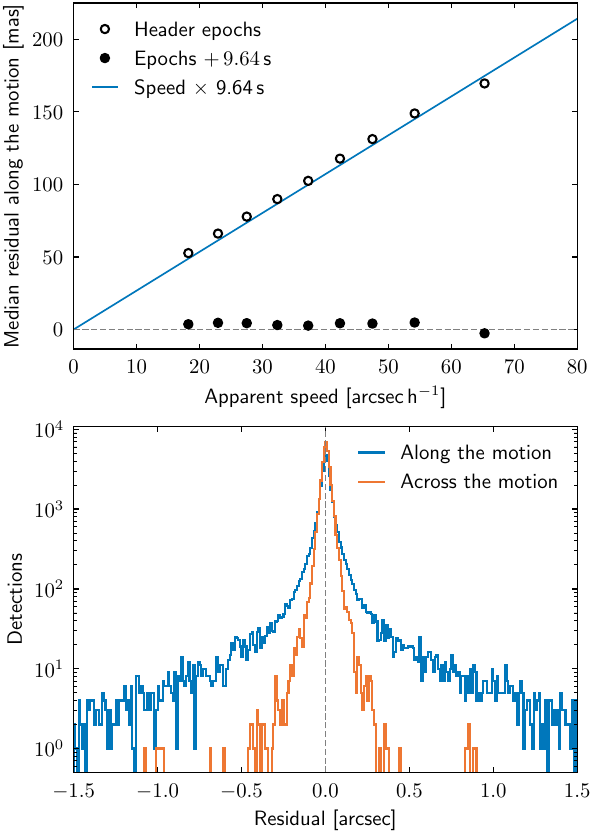}
    \caption{\emph{Top}: median difference along the direction of motion against apparent speed, in bins with edges at 10, 20, 25, 30, 35, 40, 45, 50, 60, and 80\,arcsec\,h$^{-1}$, drawn at the mean speed of each bin, with the epochs of the image headers (open circles) and with the start-up delay of \pdcVisDelay{}\,s added (filled circles). The line is the apparent speed multiplied by the delay, and the dashed line marks zero. A further delay fitted to the corrected differences is $(-0.31 \pm 0.26)$\,s (bootstrap uncertainty). \emph{Bottom}: differences between our streak midpoints and the JPL Horizons positions (ours minus JPL), along the direction of motion predicted by JPL (positive in the direction of motion) and across it (positive to the left of the motion). The differences are for the \pdcAstroDetections streaks in the astrometry sample, that is, the streaks of the identified tracklets that match the predicted tracklets found in Sect.\,\ref{sc:Results_recall}. The bins are \ang{;;0.01} wide, and the dashed line marks zero. Outside the plotted range lie 560 streaks along the motion and 17 across it. The box used in this match limits the differences across the motion.}
    \label{coord_error_plot}
\end{figure}

We compared the detected streak midpoints to the positions of known objects from JPL Horizons ephemerides for \Euclid \citep{giorgini1996}, at each exposure's mid-time, corrected for the VIS exposure start-up delay described below. We used the streaks of the identified tracklets that match the predicted tracklets found in the completeness analysis, in the usable exposures, except the first exposure of field 66310, whose astrometry is worse than in the other exposures. This left us with \pdcAstroDetections streaks of \pdcAstroObjects objects. The mean coordinate difference, ours minus JPL's, is $-1$\,mas in RA (multiplied by the cosine of Dec) and 2\,mas in Dec. Of the streaks, \pdcAstroOutlierPercent lie more than \ang{;;0.5} from the predicted position, well beyond the scatter of single streaks (see below).

The image headers do not give the exposure mid-time directly. The time stamp, \mbox{MJD-OBS}, marks the start of the VIS instrument sequence. Between \mbox{MJD-OBS} and the moment the shutter is fully open, the CCDs are flushed, a commanding delay passes, and the shutter opens \citep[][Appendix~C]{DR1-TP002}. The exposure time, $\mathrm{EXPTIME}=560.52\,\mathrm{s}$, counts only the time the shutter is fully open. The shutter takes 2.74\,s to open and as long to close \citep{EuclidSkyVIS}. We call the interval from \mbox{MJD-OBS} until the shutter is fully open the start-up delay. The mid-time is then \mbox{MJD-OBS} plus this delay plus half of \mbox{EXPTIME}. 

We calculated the VIS exposure start-up delay using the housekeeping telemetry logs. Over 620 long VIS exposures from the PDC campaign, taken between 23 and 31 December 2023, the average delay was \pdcVisDelay{}\,s, with a standard deviation of 0.1\,s between exposures. We added this mean delay to every long exposure, and the corresponding mean of 9.56\,s to the short exposures, for the JPL positions in this section and in Sects.\,\ref{sc:Results_det} and~\ref{sc:Results_recall}. Without this correction, the median difference along the motion would be $+92$\,mas instead of $+4$\,mas, and it would grow with the speed of the object, as expected from a timing offset (Fig.\,\ref{coord_error_plot}, top). We did not correct the NISP exposure epochs, since we did not measure their delays.

Figure\,\ref{coord_error_plot} shows the differences along and across the direction of motion. They are larger along the motion, and almost all streaks more than \ang{;;0.5} from the predicted position are farther off along the motion than across it. Sometimes, \texttt{StreakDet} detects only a shorter part of the streak, causing errors in the endpoint coordinates that can shift the midpoint along the trail. \texttt{StreakDet} can also overextend a streak, for example when its end blends into a star or a galaxy, which shifts the midpoint too.

The differences above include ephemeris errors. To measure how well our positions repeat, we compared streaks of the same object with each other, which cancels errors common to both positions, including the shared part of the ephemeris error. For two consecutive streaks $k$ and $k+1$ of a visit, we computed
\be \label{eq_pair}
d_k = \frac{x_{k+1} - x_k}{\sqrt{2}}\,,
\ee
where $x_k$ is the position of streak $k$ minus the JPL position, along or across the motion. If both streaks had independent errors of equal size, $d_k$ would have the same standard deviation as the error of one streak. The robust standard deviation of $d_k$ is \pdcAstroDetScatterAlong{}\,mas along the motion and \pdcAstroDetScatterAcross{}\,mas across it. We then repeated this for whole visits. For each visit, we averaged the object's differences from JPL over its streaks, and applied Eq.\,(\ref{eq_pair}) to the averages of consecutive visits in which the object was found. Over \pdcAstroVisitPairs pairs of visits of \pdcAstroVisitObjects objects, the robust standard deviation is \pdcAstroVisitScatterAlong{}\,mas along the motion and \pdcAstroVisitScatterAcross{}\,mas across it. Averaging the streaks of a visit thus reduces the scatter across the motion but not along it.

\subsection{\label{sc:Results_orbit}Orbits}

We first optimised the \texttt{linkTracklets} parameters for our case using a set of 23\,037 \Euclid detections of known SSOs identified by \skybot. The detections used contain 7313 tracklets belonging to 2286 tracks (unique objects). We required at least four detections per accepted track and set the linear, quadratic, and fit thresholds to 0.004, 0.002, and $10^{-6}$\,rad, respectively. For all other parameters we used default values. Our test set contains 2061 tracks that have at least four detections. With the modified parameters, we found 2047 (99.3\%) of them, as well as 86 tracks with two or more different objects, which implies that 96.0\% of the found tracks are correct.

We then ran \texttt{linkTracklets} with the optimised parameters on all 68\,627 detections (43\,885 long-exposure streaks and 24\,742 short-exposure sources) distributed into 15\,415 tracklets, and found 3981 tracks with at least four detections. Of these, 3725 are composed of two or more tracklets, and the other 256 are the tracklets with four or more detections that were not linked to any other tracklet. Based on the characterisation of \texttt{linkTracklets}, we assume that (i) about 150 of the found tracks should be false positives; and (ii) we are unable to correctly link about 25 tracks.

\begin{figure*}
    \centering
    \includegraphics[width=0.49\linewidth]{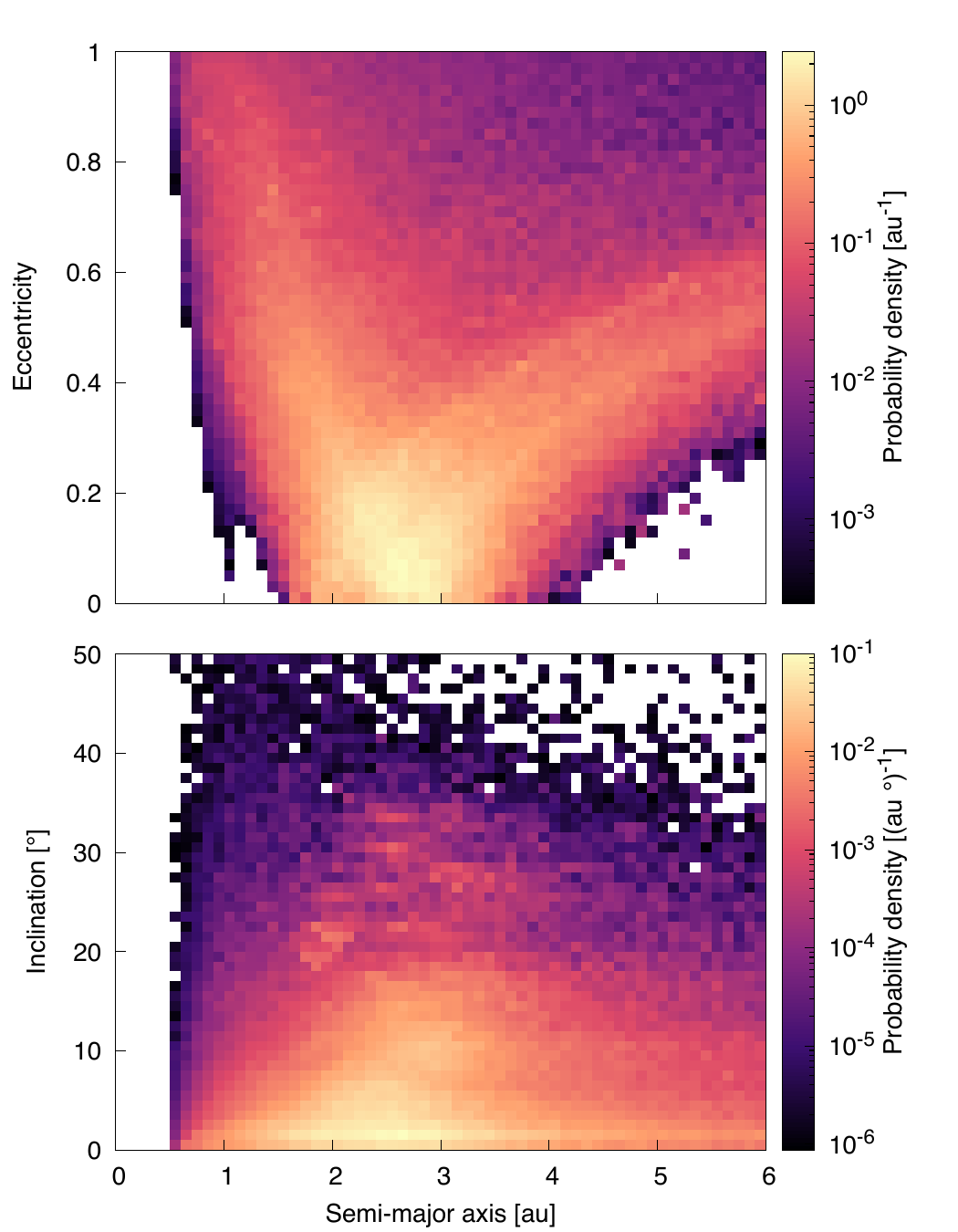}
    \hspace{0.01\linewidth}
    \includegraphics[width=0.49\linewidth]{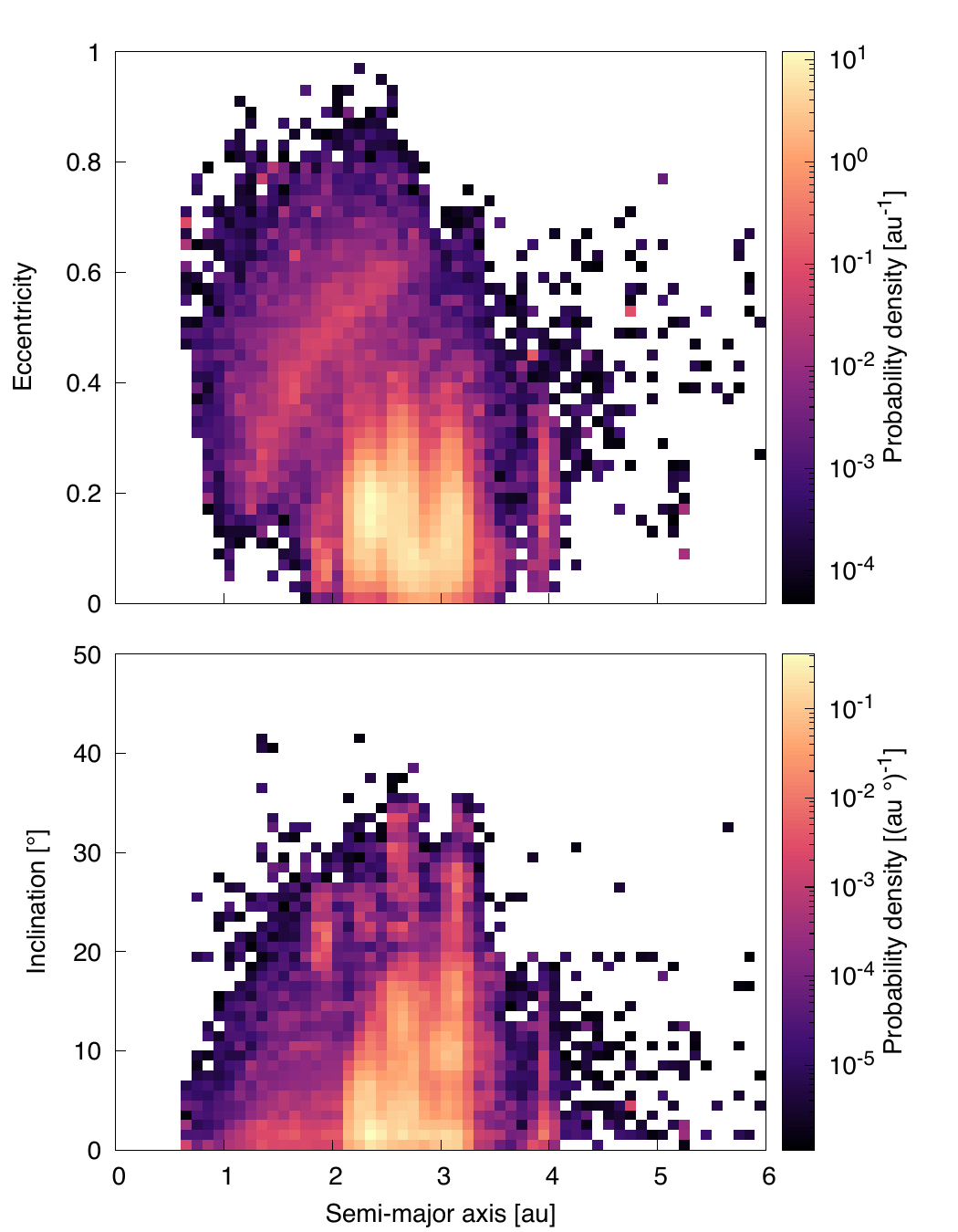}
    \caption{Stacked, three-dimensional orbital-element PDFs based on \Euclid astrometry only. \emph{Left}: with a flat prior distribution. \emph{Right}: with a prior distribution based on all known small bodies in the Solar System as of 21 August 2026, applied on a per-object basis before stacking. The plotted probability density amounts to 99.999\% of the total probability in the area shown.}
    \label{fig:orbitdistribution}
\end{figure*}

Next we computed orbital-element PDFs with statistical ranging for the 3981 tracks. Due to the short observational timespans considered, we used a two-body dynamical model. For the astrometric uncertainties, we assumed a $1\,\sigma$ error ellipse for each position, aligned with the direction of motion, which sets the correlation between the RA and Dec errors. For the long-exposure midpoints, its semi-axes depend on the \texttt{StreakDet} magnitude $m_{\rm SD}$. We computed them with Eq.\,(\ref{eq_pair}) for pairs of consecutive streaks of objects identified by \skybot, taking the offsets from the \skybot positions. We kept only streaks whose ends agree with the motion of their tracklet, rejected outliers, and took the RMS in bins of the pair's mean $m_{\rm SD}$. They grow along the motion from \ang{;;0.019} brighter than $m_{\rm SD} = 20$ to \ang{;;0.083} at 24 and fainter, and stay at \ang{;;0.014}--\ang{;;0.020} across it. For the short-exposure positions, we used the RMS offset of the LE2 positions from those predicted by the constant-rate fit to the long-exposure midpoints (Sect.~\ref{sc:Photometry_VIS}), after rejecting outliers, in bins of uncorrected MAG\_AUTO: \ang{;;0.023}--\ang{;;0.140} along the motion and \ang{;;0.015}--\ang{;;0.025} across it. We removed observations as outliers if their astrometric residuals had a Mahalanobis distance greater than four. An orbital inversion is unsuccessful when not a single one of the $2\times10^5$ trial orbits of the track has both acceptable RA and Dec residuals, and a semi-major axis between the solar radius ($0.00465424\au$) and $1000\au$. We removed a total of 495 tracks: 470 because the inversion was unsuccessful and an additional 25 because they are probably erroneous based on systematic trends in the residuals. We identified the latter by manually analysing all those orbit solutions that had a zero likelihood of being an MBO, because we already know that most of the objects detected are indeed MBOs and erroneous linkages typically result in non-MBO orbits with extreme characteristics such as NEO orbits. The orbit solutions computed for the remaining 3486 tracks show that the overwhelming majority of the orbits are likely to correspond to MBOs (Fig.~\ref{fig:orbitdistribution}, left column). The observational time span of the tracks ranges from 0.017\,d to 1.13\,d, which is too short to substantially constrain the orbits of MBOs \citep{muinonen2006}. Hence the orbit solutions in ($a,e$) space have the typical slanted V-shape where the sharp end points to the zero-eccentricity solution, and the wings are the perihelion, $q$, and aphelion, $Q$, solutions corresponding to the semi-major axis of the zero-eccentricity solution, $a_0$, that is, $q\simeq a_0$ on one wing and $Q\simeq a_0$ on the other \citep[for examples, see][]{muinonen2016}.

Most of the solutions aligning with $q\simeq a_0$ or $Q\simeq a_0$ are spurious, because they overlap with strong orbital resonances that cannot retain stable MBO orbits or they populate regions of the orbital-element space that lack known objects. Since virtually no objects in the main belt originate from sources external to the belt, and virtually all are collisional remnants in the size range of interest for the present study, we do not expect \Euclid to discover small bodies in regions that completely lack somewhat larger objects. Hence the orbital distribution of larger, known MBOs should reasonably accurately track the general orbit distribution of smaller MBOs detected by \Euclid. To remove the spurious orbital solutions, we therefore multiplied the normalised orbital-element PDF of each object by an informative, normalised prior. The prior is composed of the orbits of all known small bodies in the Solar System, that is, some 1.5 million unique objects. We then stacked the resulting PDFs and found that most moving objects in our data set are, indeed, MBOs (Fig.~\ref{fig:orbitdistribution}, right column).

To evaluate the effectiveness of linking and track removal, we compared each track with the identifications of its tracklets in the final catalogue. Among the 3725 linked tracks, 222 combine tracklets from two or more known objects. The failed orbital inversions and the residual check eliminated 203 of these, but also 163 of the 2475 linked tracks whose tracklets all belong to a single known object. Of the 2483 known objects with at least two tracklets of two or more detections each, 2473 (99.6\%) have a track that holds all of these tracklets and only tracklets of that object, and 2310 (93.0\%) have such a track among the accepted ones. Among the linked tracks whose tracklets all belong to a single object outside the main belt (classified as in Table~\ref{tab:orbit_classes}), the accepted ones include 11 of the 12 Mars-crosser tracks, all 12 Hungaria tracks, and the tracks of comet 472P and the NEAs 2024~AF$_2$ and (481457). The track of the NEA 2015~XR$_{55}$, which included six tracklets, was correctly linked, but then rejected because its automated orbital inversion was unsuccessful. A manual orbital inversion later confirmed the link, but with two outlier observations.

\begin{figure}
    \centering

    \includegraphics[width=0.49\linewidth]{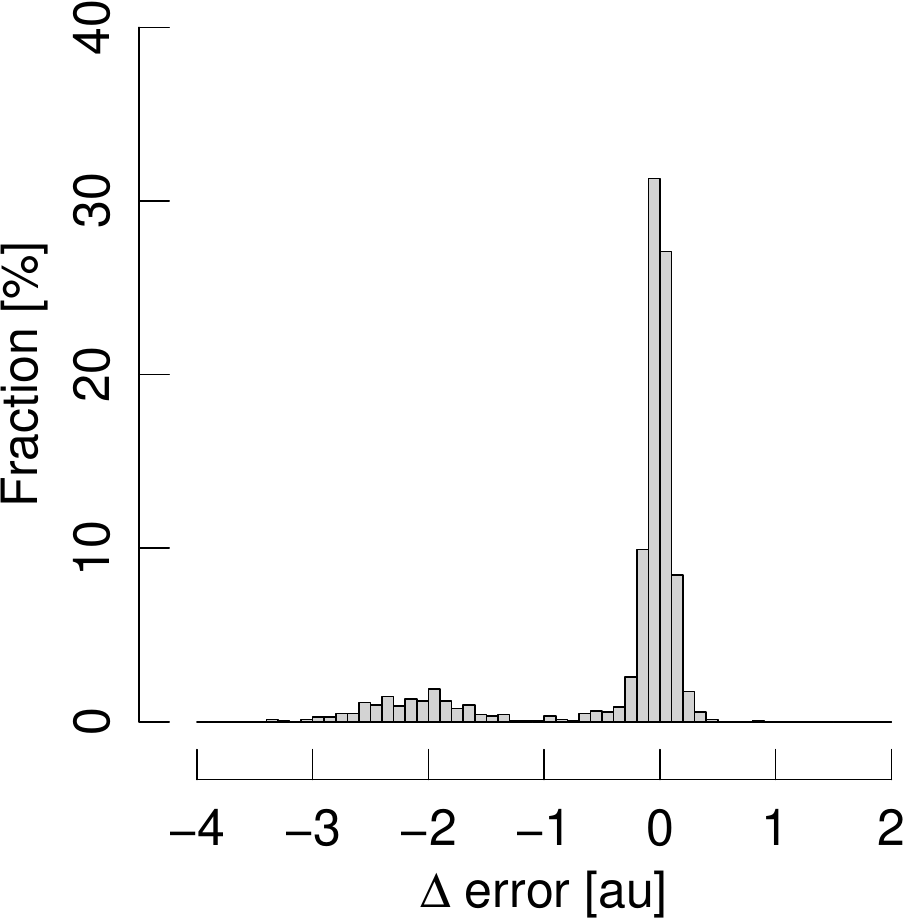}
    \includegraphics[width=0.49\linewidth]{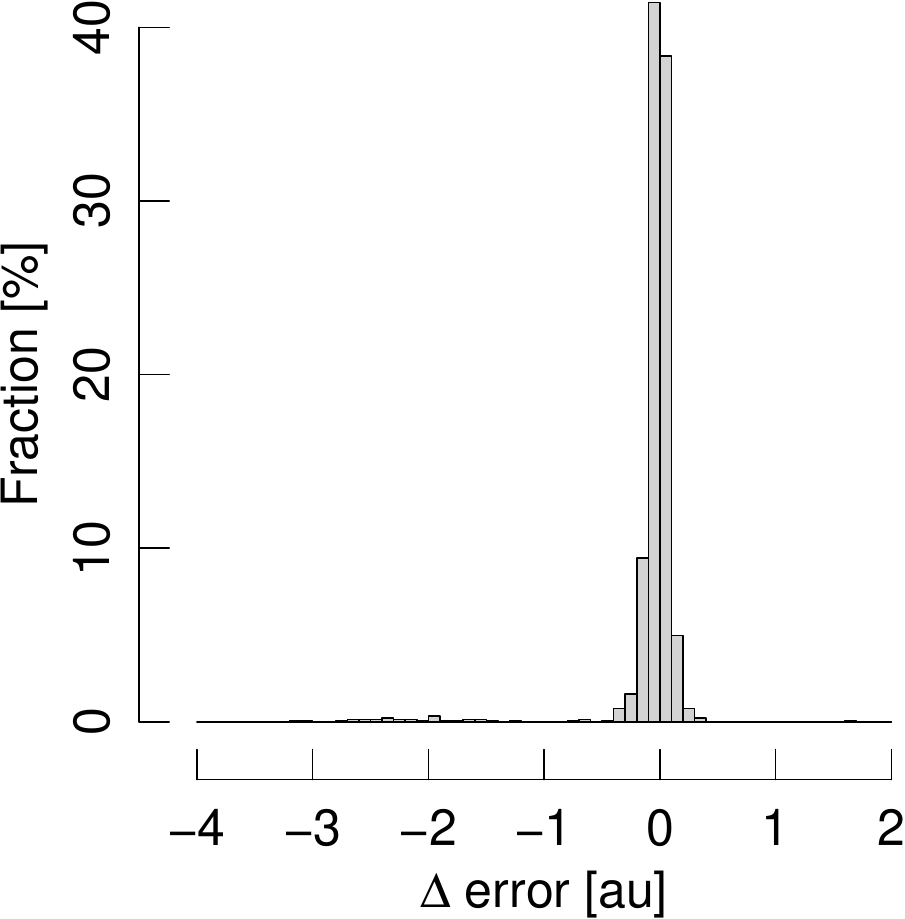}\vspace{3mm}

    \includegraphics[width=0.49\linewidth]{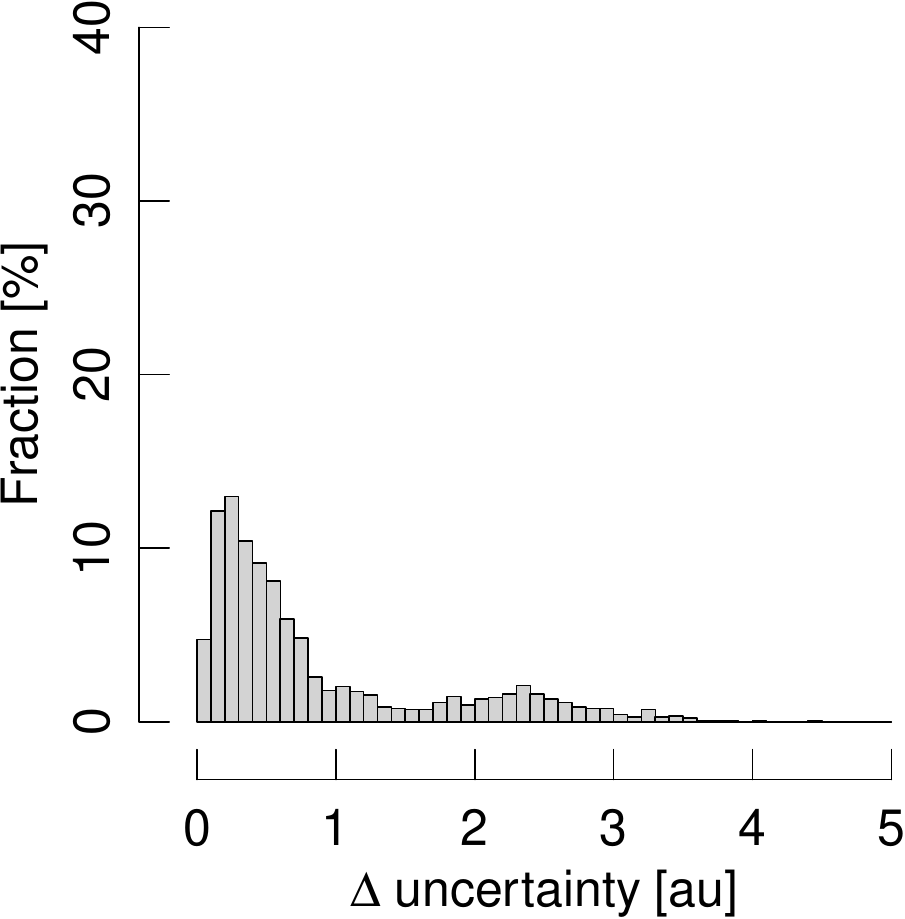}
    \includegraphics[width=0.49\linewidth]{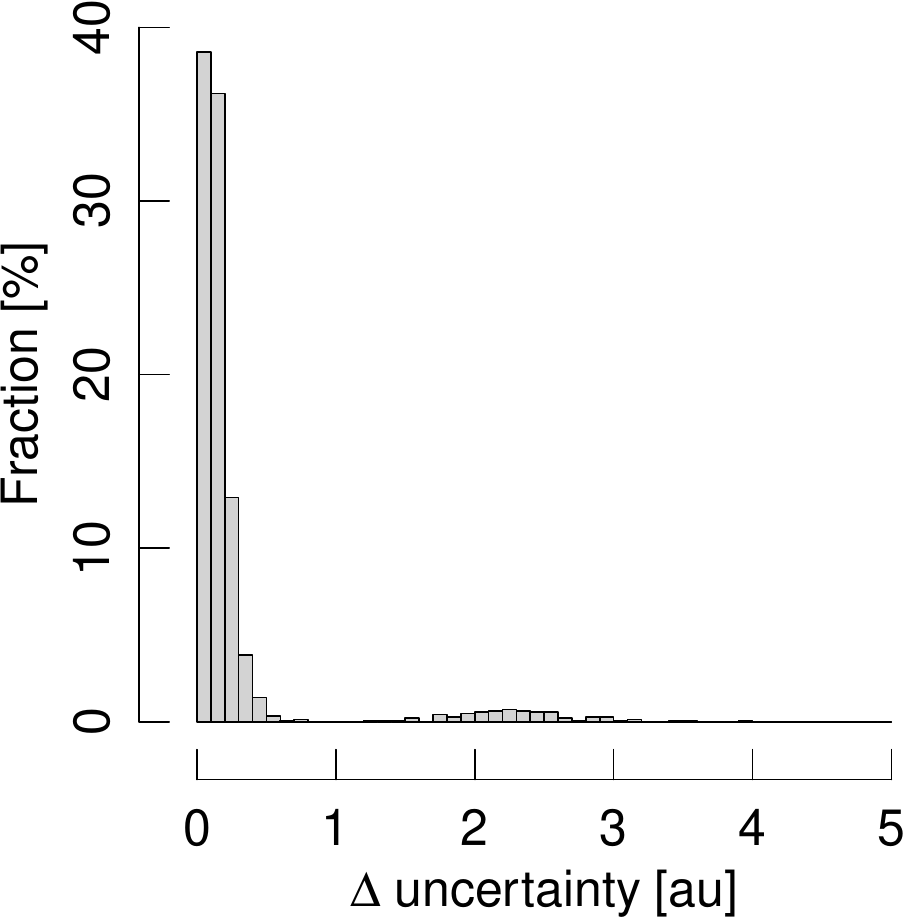}\vspace{3mm}
    
    \includegraphics[width=0.49\linewidth]{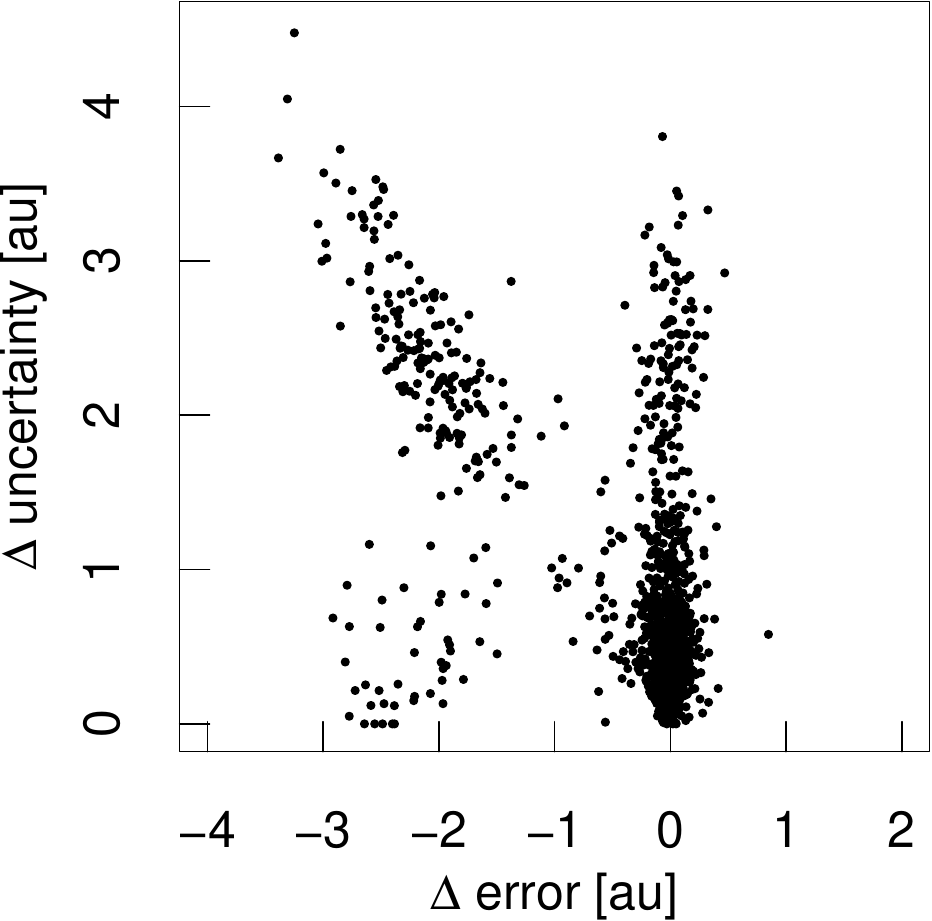}
    \includegraphics[width=0.49\linewidth]{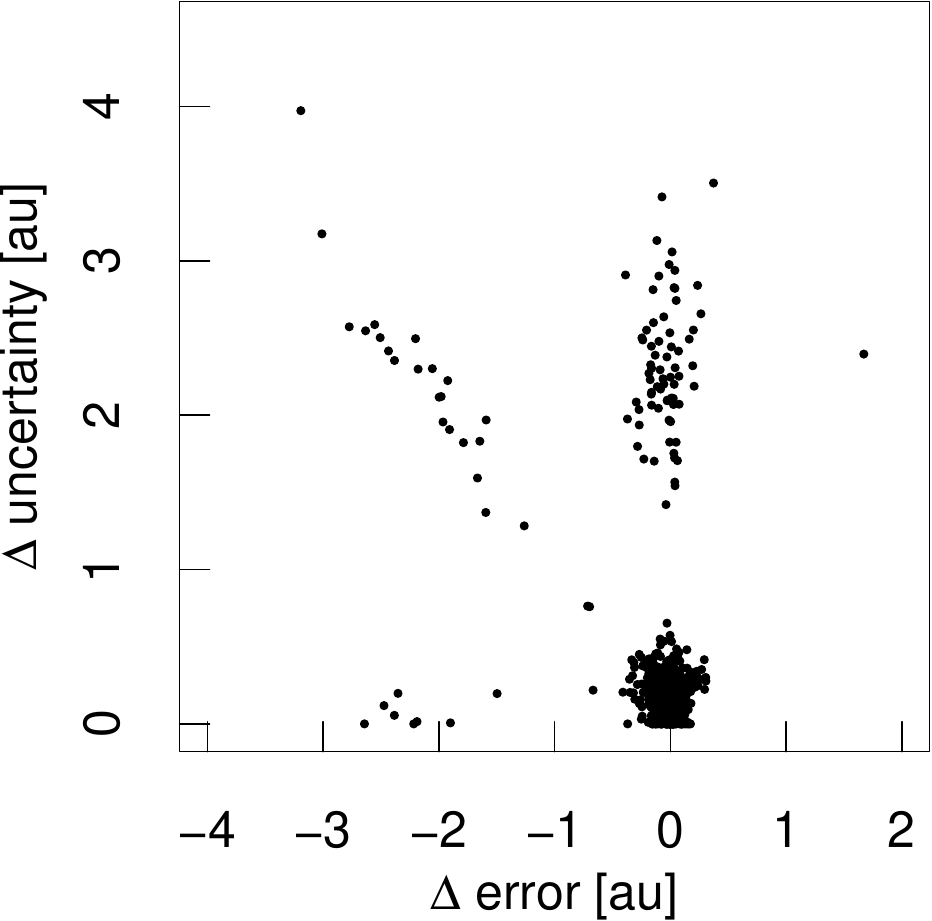}    
    \caption{Formal $1\,\sigma$-equivalent uncertainties (the central 68\% of the total probability) and actual errors for the topocentric distance, $\Delta$, for known objects detected by \Euclid. The nominal distance estimate from \Euclid and the associated uncertainties are computed based on \Euclid astrometry only. The uncertainty distributions are multiplied by a prior distribution. \emph{Left}: flat prior. \emph{Right}: prior based on all known small bodies in the Solar System as of 21 August 2026, applied on a per-object basis. \emph{Top}: errors. \emph{Middle}: uncertainties. \emph{Bottom}: uncertainties against errors. The bin width used in the histograms is $0.1\au$.}
    \label{fig:topocentric_distance}
\end{figure}

The visual absolute magnitude, $H_V$, is defined as the visual apparent magnitude at phase angle $\alpha=0\deg$, topocentric (here, \Euclid-centric) distance $\Delta=1\au$, and heliocentric distance $r=1\au$. To compute an accurate estimate for $H_V$, one needs photometry at $\alpha\simeq0\deg$, extensive coverage of $\alpha$ over a larger range, or prior knowledge of the slope of the photometric phase curve. Here, the geometry and cadence of the EES limit the phase-angle coverage for individual objects to a very narrow range at relatively large $\alpha$. The first two options are thus ruled out. However, the phase-curve slopes correlate with taxonomic type, which can be derived from EES photometry. Assuming that the photometry can be extracted accurately, the remaining major sources of uncertainty are distances $r$ and $\Delta$. Since the uncertainties for the distances are correlated, we choose to focus here only on the uncertainty in topocentric distance. We compute the distances for known objects detected by \Euclid so that we can compare the predicted uncertainties and errors with the known distances. Similarly to the orbit distributions, we compute uncertainties with both (i) a flat prior distribution and (ii) an informative prior based on the known distribution of small bodies in the Solar System. Although the error, that is, the difference between the most likely distance and the known distance (Fig.~\ref{fig:topocentric_distance}, top left), is reasonably well constrained in the former case, the uncertainty is considerably larger (Fig.~\ref{fig:topocentric_distance}, middle left). Somewhat of a concern is also the finding that the error is much larger than the formal uncertainty suggests for a non-negligible fraction of the objects (Fig.~\ref{fig:topocentric_distance}, bottom left). The mode of the error does not change substantially when the prior is applied (Fig.~\ref{fig:topocentric_distance}, top right), but the majority of the solutions placing the objects close to \Euclid are rejected. The mode of the uncertainty shrinks substantially when the prior is applied (Fig.~\ref{fig:topocentric_distance}, middle right), and most of the uncertainties are equal to or larger than the absolute error (Fig.~\ref{fig:topocentric_distance}, bottom right).

\subsection{\label{sc:Results_photo}Photometry}  

\subsubsection{\label{sc:Results_photo_VIS}VIS photometry}

\begin{figure}
    \centering
    \includegraphics[width=\hsize]{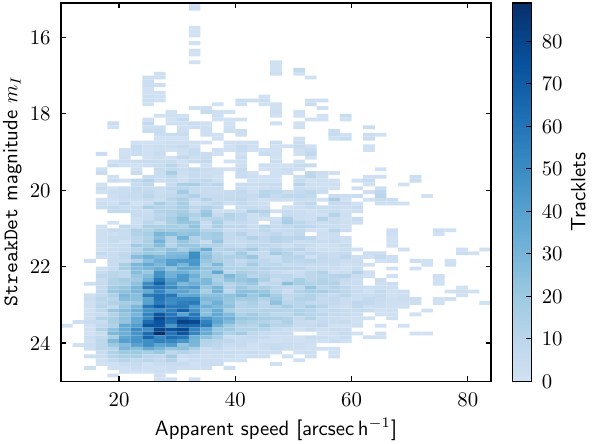}
    \caption{\texttt{StreakDet} magnitude $m_I$ against apparent speed for the tracklets of the photometric sample, in 2\,arcsec\,h$^{-1}$ by 0.1\,mag cells. White cells hold no tracklets. Four tracklets faster than 90\,arcsec\,h$^{-1}$ lie outside the plot.}
    \label{mag_vel_plot}
\end{figure}

We matched the LE2 magnitudes of the short VIS exposures to the tracklets of the October 2025 linking of the same \texttt{StreakDet} detections and to most of the tracklets that the final linking added (Sect.\,\ref{sc:Photometry_VIS}). Our photometric sample consists of the \pdcPhotTracklets final tracklets other than those of comet 472P. All of them have at least two streaks with reliable astrometry, as needed to determine the apparent speed. Of the sample tracklets, \pdcPhotLeTracklets (\pdcPhotLeTrackletsPercent) have at least one LE2 magnitude that passes our cuts. Among faint tracklets of similar \texttt{StreakDet} magnitude, faster ones less often have one: their trails in the short exposures are longer, and their corrections are less often calibrated. The median catalogue uncertainty of the retained magnitudes is \pdcPhotLeMagErr{}\,mag. For the tracklets with retained magnitudes in both the first and the second short exposure, taken \pdcPhotLeDitherMinutes{}\,min apart, the difference between the two magnitudes has a robust standard deviation of \pdcPhotLeDitherScatter{}\,mag, which includes the effect of the asteroids' rotation.

Using the zero point of Sect.\,\ref{sc:Photometry_VIS}, the \texttt{StreakDet} magnitudes $m_{\rm SD}$ of the tracklets brighter than $m_{\rm SD} = 22.5$ that have an LE2 magnitude are \pdcPhotSdMinusLe{}\,mag fainter than the LE2 VIS magnitudes (median over tracklets), with a robust standard deviation of \pdcPhotSdMinusLeScatter{}\,mag. LE2 provides a magnitude for \pdcPhotLeBrightPercent of the tracklets of the photometric sample brighter than $m_{\rm SD} = 22.5$. Among fainter tracklets, fewer have an LE2 magnitude, and the median difference of those that do is larger, as expected if LE2 keeps mainly those that appear bright in the short exposures. The offset of the bright tracklets hardly depends on speed: from the slowest to the fastest quarter of them, it changes by \pdcPhotSdMinusLeSpeedChange{}\,mag. The aperture photometry of Sect.\,\ref{sc:Photometry_VIS} tests how much of this offset comes from \texttt{StreakDet}'s fitted flux. Using \pdcPhotPillImages long exposures of \pdcPhotPillFields fields, the \texttt{StreakDet} magnitudes of the \pdcPhotPillDetections accepted streaks with $m_{\rm SD}$ below 21 are a median of \pdcPhotSdMinusPill{}\,mag fainter than their respective aperture magnitudes, with a robust standard deviation of \pdcPhotSdMinusPillScatter{}\,mag. For these streaks, the median flux from control apertures is \pdcPhotPillControlPercent of the aperture flux, so unrelated sources contribute little to the typical difference. For fainter streaks, the control flux is a larger fraction of the aperture flux. After subtracting it, the median difference over the \pdcPhotPillCorrectedDetections accepted streaks of all magnitudes with a control and positive remaining flux is \pdcPhotSdMinusPillCorrected{}\,mag. For the \pdcPhotPillTracklets tracklets of the streaks with $m_{\rm SD}$ below 21 that have an LE2 magnitude, we take the aperture magnitude of a tracklet as the median over these streaks. This magnitude is \pdcPhotPillMinusLe{}\,mag fainter than the LE2 magnitude of the tracklet (median over tracklets), with a robust standard deviation of \pdcPhotPillMinusLeScatter{}\,mag. The \texttt{StreakDet} magnitudes of the same tracklets, taken as medians over all their streaks, are \pdcPhotPillSdMinusLe{}\,mag fainter than the LE2 magnitudes, close to the sum of the two aperture differences. For these bright tracklets, replacing \texttt{StreakDet}'s fitted flux by the aperture flux thus reduces the offset from LE2 from \pdcPhotPillSdMinusLe{} to \pdcPhotPillMinusLe{}\,mag. Where available, we therefore take the VIS magnitudes from LE2. Because the bright-tracklet offset hardly changes with speed, we subtract it from $m_{\rm SD}$ for every tracklet to obtain $m_I$ (Sect.\,\ref{sc:Photometry_VIS}). Our catalogue applies the same shift, and so do the long-exposure magnitudes we report to the MPC, before their conversion to Gaia $G$. For tracklets without an LE2 magnitude, $m_I$ is approximate.

For \pdcPhotLeVTracklets of the tracklets with an LE2 VIS magnitude, \skybot predicts $V$ magnitudes for known objects. The median of the LE2 magnitude minus $V$ is \pdcPhotLeMinusV{}\,mag, with a robust standard deviation of \pdcPhotLeMinusVScatter{}\,mag. Since $V$ is a prediction in another band, using the object's absolute magnitude and a fixed phase function, this comparison tests trends rather than the absolute calibration. The difference depends on the population: the median difference is \pdcPhotLeMinusVInner{}\,mag in the inner main belt and \pdcPhotLeMinusVOuter{}\,mag in the outer main belt (\skybot classes), which differ in their typical colours \citep{demeo2014} and, in our fields, in their phase angles and apparent speeds. From the slowest to the fastest quarter of the tracklets, the median changes by \pdcPhotLeMinusVSpeedChange{}\,mag. In our fields, the slowest tracklets are mostly outer-belt objects and the fastest mostly inner-belt objects, seen at larger phase angles, so this trend may partly reflect the colour and phase-angle differences between the two populations.

Figure\,\ref{mag_vel_plot} shows $m_I$ of the sample tracklets against the apparent speed. The faint edge of the distribution shifts towards brighter magnitudes at higher speeds, matching the lower detection sensitivity for faster objects, whose longer streaks spread their light over more pixels.

\subsubsection{\label{sc:Results_photo_NISP}NISP photometry}

Forced NISP photometry was measured at positions predicted from the tracklets of the October 2025 linking, so the tracklets that the final linking added have none. We use the same photometric sample. A NISP magnitude is retained if it passes the validity and uncertainty cuts (positive net flux, uncertainty below 0.1\,mag, and consistent flux, gain, and zero-point values); if its predicted position is at least six pixels from the image edge; and if it is not more than 1\,mag brighter than the median of the tracklet's other magnitudes in the same band that also pass the validity, uncertainty, and edge cuts. This brightness check is applied once, requires at least two such other magnitudes, and is omitted otherwise. The edge and brightness cuts together remove \pdcNispFlaggedPercent of the magnitudes that pass the validity and uncertainty cuts. Of the \pdcPhotTracklets sample tracklets, \pdcNispTracklets have a retained magnitude in at least one band, including the tracklets of \pdcNispObjects known objects. By band, \pdcNispTrackletsY, \pdcNispTrackletsJ, and \pdcNispTrackletsH tracklets (\pdcNispObjectsY, \pdcNispObjectsJ, and \pdcNispObjectsH known objects) have a retained magnitude in \YE, \JE, and \HE, respectively. The median magnitude uncertainty is \pdcNispMagErrY{}\,mag for all these bands, which incorporates the zero-point uncertainty from Eq.\,(\ref{eq_nisp_magerr}). For tracklets with retained magnitudes in both the first and second dithers, taken \pdcNispDitherMinutes{}\,min apart, the difference between the two magnitudes has a robust standard deviation of \pdcNispDitherScatterY, \pdcNispDitherScatterJ, and \pdcNispDitherScatterH{}\,mag in \YE, \JE, and \HE, respectively, which includes the effect of the asteroids' rotation.

The LE2 source catalogues for the NISP exposures provide a magnitude for only \pdcNispLeTracklets of the sample tracklets in at least one band, with a match within \ang{;;1.0} and the cuts of Sect.\,\ref{sc:Photometry_VIS} on position, flags, and uncertainty. In field 66210, 68\% of on-detector predicted NISP trails without an LE2 catalogue match have a cosmic-ray flag among the pixels sampled along the trail, compared with 2\% of those with a match. This association suggests that cosmic-ray rejection in the LE2 processing contributes to the missing NISP catalogue matches of SSOs. Two other features of the DR1 processing may also contribute. The NIR source catalogues require a null \texttt{SourceExtractor} quality flag, which excludes some detections, including blended ones \citep{DR1-TP003}, and persistence masks cover about 5\% of the pixels across the NISP focal plane \citep{DR1-TP026}. Similarly, in the LE2 VIS long-exposure images, asteroid streaks are often flagged as cosmic rays \citep{Irureta26}. In \YE, \JE, and \HE, respectively, \pdcNispPadovaMinusLeMeasurementsY, \pdcNispPadovaMinusLeMeasurementsJ, and \pdcNispPadovaMinusLeMeasurementsH measurements, each of a tracklet in a single exposure, have both a retained forced-photometry magnitude and an LE2 magnitude. For these, the forced-photometry magnitude is \pdcNispPadovaMinusLeY, \pdcNispPadovaMinusLeJ, and \pdcNispPadovaMinusLeH{}\,mag fainter than the LE2 magnitude (median over measurements), with a robust standard deviation of \pdcNispPadovaMinusLeScatterY, \pdcNispPadovaMinusLeScatterJ, and \pdcNispPadovaMinusLeScatterH{}\,mag. The median difference decreases as the aperture grows and approaches zero for the largest apertures, as expected if the small apertures, which have no aperture correction, miss part of the light. We therefore subtract the median difference per band and aperture-size bin from the forced-photometry magnitudes before computing colours.

\subsection{\label{sc:Taxonomy}Taxonomy}

We combine the SSO detections in both VIS and NISP images to derive their colours. From these colours, we then determine the taxonomic types of the known SSOs.

\subsubsection{\label{sc:Results_colors}Catalogue of VIS--NISP colours}

We follow a simple approach to determine the colours of all detected SSOs. We group the detections
by object and apply the approach separately to the SSOs identified with \skybot and JPL
and to those not identified.

To minimise the effect of intrinsic variability due to rotation \citep{carry2018}, we
compute the $\IE-\YE$, $\YE-\JE$, and $\JE-\HE$ colours from the two bands of the same dither,
which are taken at most 4.5\,min apart. 
In the NISP bands, we use the over-read-corrected forced magnitudes after subtracting, 
for each band and aperture-size bin, their median offset from the over-read-corrected 
LE2 magnitudes.
We then build the SSO colours by taking the median across all dithers,
and we estimate their uncertainty from the dispersion over all dithers.
This provides colours for \pdcColorKnownIEY, \pdcColorKnownYJ, and \pdcColorKnownJH
known SSOs in $\IE-\YE$, $\YE-\JE$, and $\JE-\HE$, respectively. Of these,
\pdcColorKnownThree have all three colours measured.
For unknown SSOs, the corresponding numbers are only \pdcColorUnknownIEY, \pdcColorUnknownYJ, and
\pdcColorUnknownJH, each colour from a single dither.
Nearly all unknown tracklets have $m_I$ fainter than 23,
and at these magnitudes, few known tracklets have colours either.
No unknown SSO has all three colours, which the classification below requires.
Of the \pdcColorKnownThree known SSOs with all three colours, \pdcColorGoodThree cluster in colour space,
and the remaining \pdcColorOutliers are outliers, most likely because of uncorrected rotational light curves.

We check the consistency of these measured colours with the colours expected for the main taxonomic
classes of \citet{mahlke2022}, using
the \ska\footnote{\url{https://space-ska.readthedocs.io/en/latest/}} software, which
relies on the Spanish Virtual Observatory (SVO) Filter Profile Service\footnote{\url{https://svo2.cab.inta-csic.es/theory/fps/}}
\citep{2012-IVOA-Rodrigo, 2020sea..confE.182R}.
For each SSO, we also build a four-band reflectance pseudo-spectrum $r_f$, normalised to the \IE{} band,
using the solar colours (subscript $\odot$) computed with \ska,
\begin{equation}
    r_f = r_{\IE{}}\,10^{-0.4 \left[ (m_f - \IE) - (m_f - \IE)_\odot\right]}\,,
\end{equation}
where $m_f$ is the magnitude in band $f$ and $r_{\IE}$ is the reflectance in the \IE{} band
(set arbitrarily to unity).

\begin{figure*}[ht]
    \input{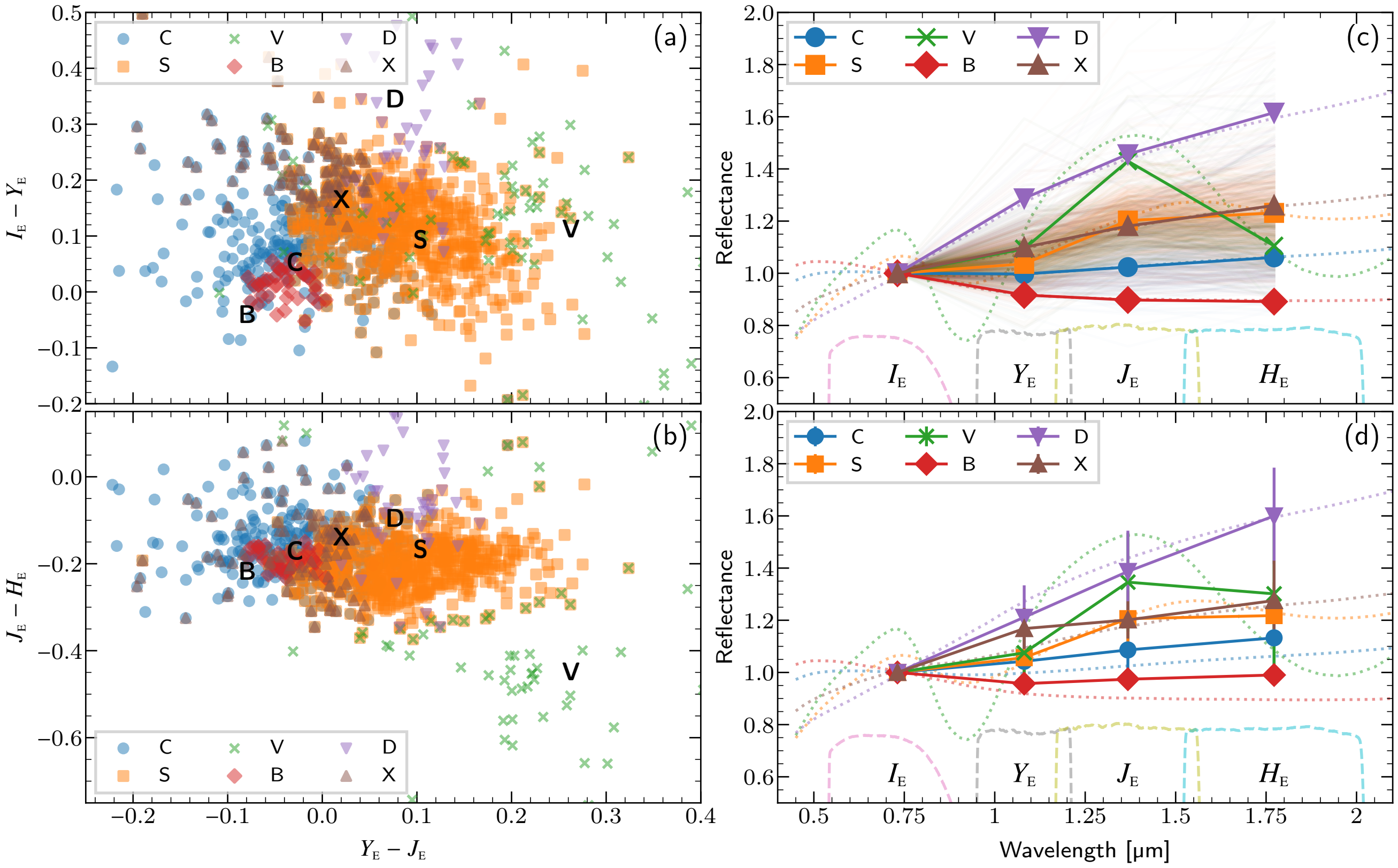}
    \caption{
(a) and (b): distribution of \Euclid colours with classification. Black letters
indicate the colours of the template classes of \citet{mahlke2022}.
(c): resulting reflectance pseudo-spectra (thin lines) and the median of
each class (thick lines with symbols), with template spectra (dotted lines).
(d): reference colours from the templates.
    }
    \label{fig:taxo:result}
\end{figure*}

\subsubsection{\label{sc:Results_taxonomy}Taxonomic classification}

Given the limited size of our sample of SSOs with \Euclid VIS--NISP colours,
we aim to classify these objects using SSOs of
known taxonomic class, rather than building an independent classification scheme.
Such an approach is less tailored to the specifics of \Euclid, but it has the advantage of being
fully compatible with previous schemes.
We first look up the known taxonomic classes of the SSOs in our catalogue in the
\ssodnet service \citep{berthier2023}.
We find \pdcColorTaxoAll SSOs with three \Euclid colours and a previously known class
\citep[from][]{carvano2010, rivkin2012,
       demeo2013, popescu2018,
       erasmus2018, erasmus2019,
       sergeyev2021, sergeyev2022,
       colazo2022}.
These classes were mostly derived from visible colours alone, but with
a classification scheme
compatible with the Bus--DeMeo and Mahlke taxonomies \citep{demeo2009, mahlke2022},
which cover both visible and NIR wavelengths.
However, because the albedo, which sets the absolute level of the reflectance, 
is unavailable for the vast majority of the SSOs presented here,
the classification scheme is closer to that of Bus--DeMeo than to the more recent and complete Mahlke
taxonomy \citep{mahlke2022}. As a result, we use the X class, which encompasses the very different mineralogies of the E, M, and P types \citep{tholen1984}.
A visual inspection of the distribution of known classes in colour space reveals
suspicious pairs of class and colour: objects whose colours place
them far from the locus of their class.
We remove those and build a consolidated catalogue of \pdcColorTaxoSel SSOs with known
classes (Table~\ref{tab:taxo:train} gives their distribution among the taxonomic classes).

\begin{table}[ht]
    \caption{Distribution of taxonomic types among the \pdcColorTaxoSel SSOs
    used for reference.}
    \label{tab:taxo:train}
    \centering
    \begin{tabular}{lccccccc}
         \hline\hline
\noalign{\vskip 1pt}
Class  &   S &   C &   X &   B &   V &   Q &   D\\
\noalign{\vskip 1pt}
\hline
\noalign{\vskip 1pt}
Number & 162 &  68 &  14 &   9 &   7 &   3 &   2\\
\noalign{\vskip 1pt}
\hline
    \end{tabular}
    \tablefoot{Classes from \ssodnet \citep{berthier2023}, after removing the objects whose colours place them far from the locus of their class. In brief \citep{demeo2009, mahlke2022}, the classes stand for: S, silicate-rich (stony) surfaces; C, usually dark surfaces with a nearly flat spectrum, typical of carbonaceous material; X, featureless spectra with a moderate red slope, which without albedos cannot be split into the E, M, and P types; B, like C but with a blue slope; V, basaltic surfaces like that of (4) Vesta; Q, S-like spectra of less space-weathered surfaces; D, dark surfaces with very red, featureless spectra.}
\end{table}

We build a simple classification procedure in the three-dimensional colour space (four filters provide
only three independent colours). Due to the limited size of the sample of known taxonomies
and the low dimensionality of the space, we use a
Gaussian naive Bayes (GNB) classifier \citep{zhang2004}, as implemented in
\sklearn\footnote{\url{https://scikit-learn.org/}} \citep{scikit-learn}.
We use 90\% of the \pdcColorTaxoSel SSOs for training and keep the other
10\% to test the classification.
The resulting accuracies on the training and test sets are
\gnbAccTrain and \gnbAccTest, respectively.
In our tests, GNB outperformed more complex classification methods,
such as Gaussian processes.

Of the \pdcColorGoodThree SSOs that cluster in colour space, \pdcColorTaxoNew have no previously known
class. For these, the GNB classifier gives new classifications based on \Euclid data only
(Fig.~\ref{fig:taxo:result}).
The classes behave as expected,
both in colour space and in the reflectance spectra.
Although the reference sample contains only seven V types, 
they are easily identified by their $\JE-\HE$ colour, which differs considerably from that of the bulk
of SSOs, classified as S types. The primitive types (B, C, X, and D) form a
semi-continuum of featureless spectra with increasing slopes.

\begin{figure}[ht]
    \input{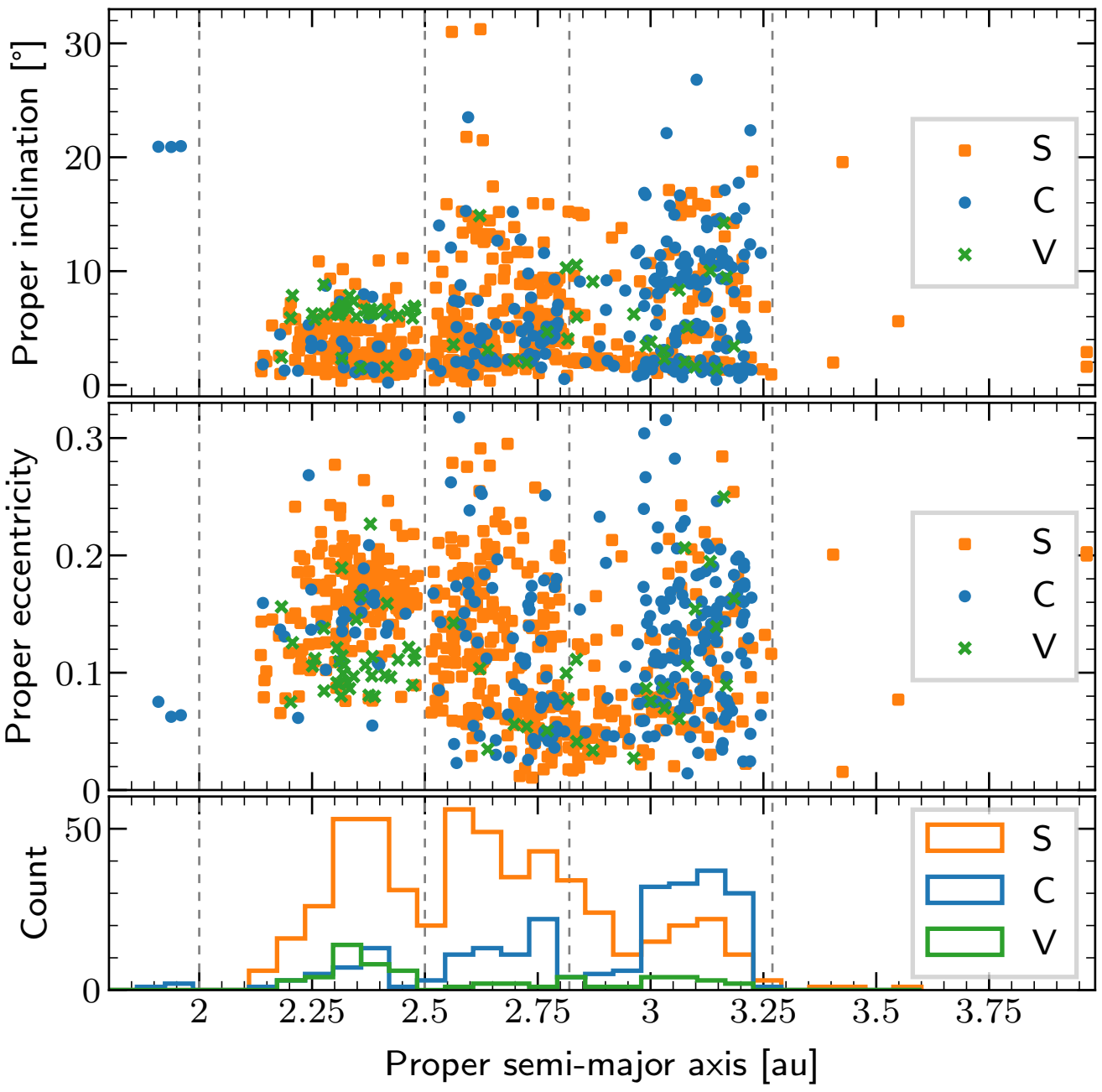}
    \caption{Proper elements of the known SSOs classified as S, C, and V types. The dashed lines mark the main-belt divisions of Table~\ref{tab:orbit_classes}, for reference. \emph{Top} and \emph{middle}: proper inclination and eccentricity against proper semi-major axis. \emph{Bottom}: number of objects per bin of proper semi-major axis.
    Proper elements are taken from \ssodnet \citep{berthier2023}.}
    \label{fig:taxo:aei}
\end{figure}

Figure~\ref{fig:taxo:aei} shows the distribution of the known SSOs
classified as S, C, and V types. The S types dominate the inner and middle belt, while the
number of C types increases with proper semi-major axis
\citep[as repeatedly shown by surveys;][]{GT1982, demeo2013}. The V types cluster
in the inner belt, in the Vesta family \citep{binzel1993}.
A couple of V types can be found at all semi-major axes, highlighting the limitations of
the very small reference sample used here.
The overdensity of SSOs visible at low inclination results from the observing geometry
of the EES \citep{DR1-TP027}.

\begin{figure}[ht]
    \input{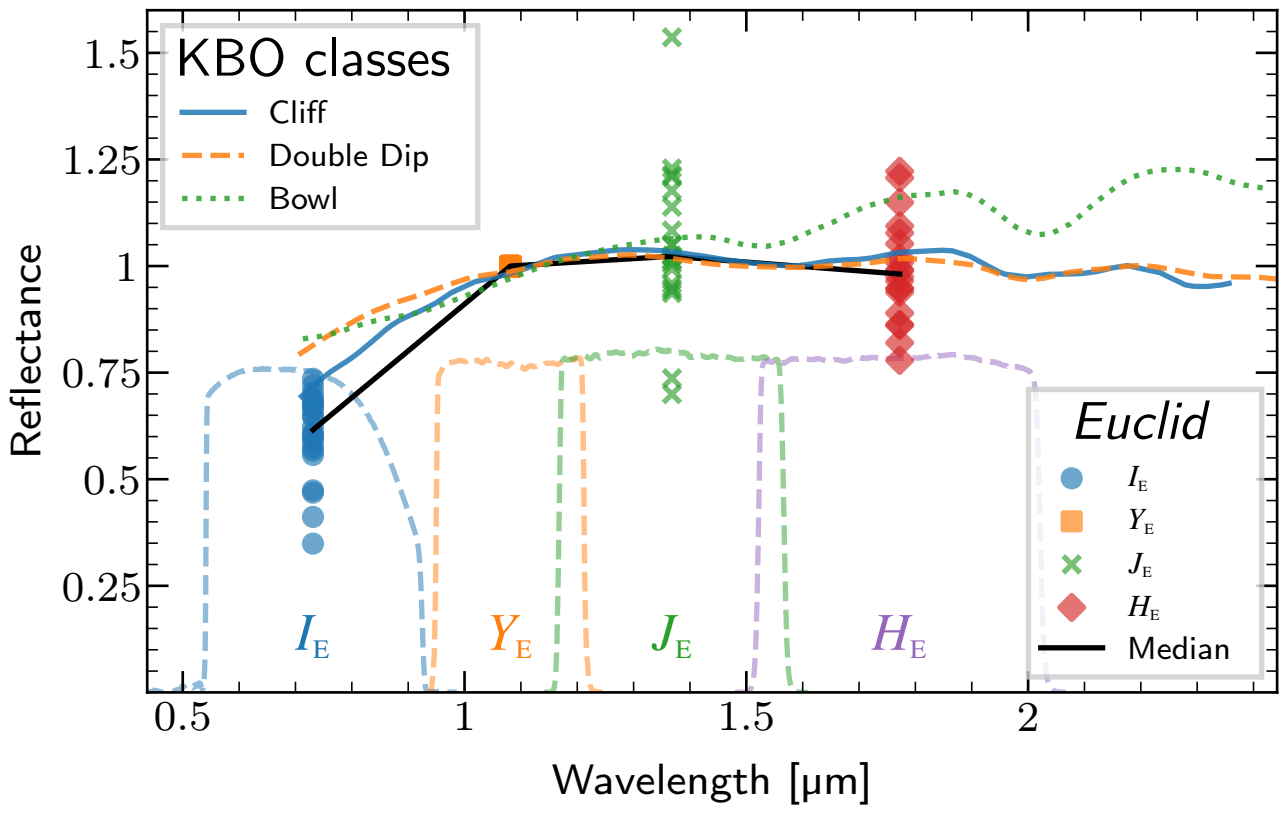}
    \caption{Reflectance colours of the \pdcColorKBO known KBOs with detections in all four bands.}
    \label{fig:taxo:kbo}
\end{figure}

We also present in Fig.~\ref{fig:taxo:kbo} the reflectance colours of 
\pdcColorKBO known KBOs of Sect.~\ref{sc:Results_recall} that have detections in all four bands.
We compare the photometry from \Euclid with the three archetypal KBO classes 
defined from the recent \textit{James Webb} Space Telescope (JWST) survey \citep[DiSCo,][]{pinilla_alonso2025}.
The overall NIR trend matches the JWST-derived colours.
The discrepancy between \Euclid and DiSCo classes in the visible
is probably only apparent:
many KBOs are known to be very red in the visible \citep[e.g.,][]{merlin2017}
and  
JWST spectra do not cover the shorter wavelengths of the \Euclid VIS band.

\section{\label{sc:Discussion}Discussion}

The EES images let us test, on real data, the pipeline that \citet{Pontinen20} developed and optimised on simulated VIS images. In those simulations, completeness for objects with streaks linked in at least two exposures decreased to 50\% at approximately magnitude 24 for objects moving at 9--33\,arcsec\,h$^{-1}$ and at approximately magnitude 23 for those moving at 72--80\,arcsec\,h$^{-1}$ \citep[figure~5]{Pontinen20}, since faster objects spread their light over longer streaks. The majority of objects in this study move more slowly than 50\,arcsec\,h$^{-1}$ (Fig.\,\ref{dispersion_ang_vel_plot}). For the simulation ranges nearest to ours, 9--33, 33--48, and 52--80\,arcsec\,h$^{-1}$, equal-weight averages of the cells of their figure 5 give 50\% completeness at about magnitude 24.1, 23.7, and 23.2. Our $V_{50}$ values in the corresponding ranges are \pdcRecallSlowHalfMag, \pdcRecallMidHalfMag, and \pdcRecallFastHalfMag (Sect.\,\ref{sc:Results_recall}). On real data, the pipeline thus reaches 50\% completeness at magnitudes comparable to those of the simulations. This comparison remains qualitative, since the simulations require two linked streaks and count objects visible in at least two exposures, whereas the present analysis requires three linked streaks and counts predicted tracklets with at least three usable exposures. Additionally, the simulated magnitudes lack a specified band, and the simulated images contained approximately half the expected galaxy density.

\citet{Pontinen20} maintained constant brightness for each simulated asteroid across all exposures and deferred measuring how brightness variations, such as those caused by rotation, affect detection. The first two stages of our linking use a 29\% flux tolerance (Sect.\,\ref{sc:Linking}), matching the value used in the referenced simulations. The flux per unit length of some real streaks varies more than this between exposures, so the fourth stage links streaks without such a tolerance. None of the bright objects that we missed was lost to the flux or length tolerances of the first two stages (Sect.\,\ref{sc:Results_recall}).

Where we can test them, the variations in flux per unit length are mostly real changes in brightness. In the final catalogue, \pdcRotGateSplitTracklets of the \pdcTracklets tracklets have no three streaks whose fluxes per unit length agree within the 29\% tolerance, so only the fourth stage could link them. For the brighter objects, the LE2 magnitudes give an independent test. We took the pairs of exposures of these tracklets in which the flux per unit length differs by more than the tolerance and LE2 measured the object in the short exposures of both, \pdcRotGatePairs pairs in all. In \pdcRotGateSameSignPercent of them, LE2 also finds the object brighter in the exposure in which \texttt{StreakDet} finds the higher flux per unit length. The same objects also have larger light-curve amplitudes in the EES \citep{Irureta26} than those whose fluxes agree, which is consistent with rotation, and smaller asteroids tend to have larger amplitudes \citep{waszczak2015,vavilov2025}. Most of the \pdcRotGateSplitTracklets tracklets have $m_I$ fainter than 23.5, where LE2 rarely measures them, so for them the cause is untested. Whatever the cause, the 29\% tolerance used in the simulations, where each asteroid kept a constant brightness, is too tight for real data: without the fourth stage, all \pdcRotGateSplitTracklets of these tracklets would have been lost.

In the re-detection test (Sect.\,\ref{sc:Results_recall}), most of the predictions with consistent streaks in at least three usable exposures but no matching tracklet fail the direction or the flux check of the fourth stage, and the evidence points to failed streak fits rather than to changes in brightness. The fourth stage still checks the total flux, but with a much wider tolerance: this flux check rejects a set of streaks only when one streak's total flux differs from the median of the set by more than 65\% of the larger value, which is about 1.1\,mag. For each of these predictions, we passed every set of three or four of its consistent streaks through three checks of the fourth stage that need no positions: the agreement of the streaks' directions with each other and the limits on total flux and PSF width. In \pdcRedetAngleStopPercent of these predictions, every set contains two streaks whose directions differ by more than \ang{3}, which the direction check does not allow. In another \pdcRedetFluxRailStopPercent, every set that passes the direction check fails the flux check. For each prediction of this second group, we took the streak whose total flux lies furthest from the median of all its consistent streaks. In nearly all of these predictions, this streak is more than 5 times brighter or fainter than the median. In \pdcRedetFluxRailNarrowPercent of the group, it is also fitted with less than half the tracklet's PSF width, which points to failed fits rather than to changes in brightness. Nearly all of these unmatched predictions have consistent streaks in exactly three exposures, against about two thirds of the matched ones, so a single failed fit leaves the fourth stage no set of three streaks that agree. We inspected the images of 154 of the unmatched predictions (53 objects in 11 visits). Where a usable exposure holds no consistent streak, the trail is usually faint, with no visible cause for the miss. The failed fits mostly overlap a star, a galaxy, or a diffraction spike, or lie close to another source that pulls them. The inspected images therefore point to streak fitting near other sources as a way to improve recovery.

On average, one EES visit yielded \pdcTrackletsPerSqDeg tracklets per deg$^2$ of the sky area that at least three of its exposures cover, which is the minimum for a tracklet to form. The average leaves out visit 66333, which yielded no tracklets. Deep ground-based observations of the ecliptic give similar numbers: \citet{heinze2019} found $207\pm8$ main-belt asteroids per deg$^2$ with $R$ brighter than 23.0 at opposition. The two numbers do not refer to a common sample, however, since theirs counts the main-belt asteroids brighter than a fixed magnitude, whereas our tracklets include other populations and our completeness falls gradually around a $V$ magnitude of \pdcRecallHalfMag. Also, our fields are at a solar elongation of about \pdcSolarElongation, and away from opposition the density is expected to drop quickly, since asteroids fade with increasing phase angle \citep{heinze2019}. In archival \HST\ (HST) images, \citet{kruk2022} found approximately 80 detected asteroids per deg$^2$ at the ecliptic for objects brighter than magnitude 24.5, with magnitudes measured in the filter of each HST observation.

Of our tracklets, \pdcUnknownTrackletsPercent do not match a known object, and they are a median of \pdcUnknownMinusKnownMedianMag{}\,mag fainter than the known ones (Sect.\,\ref{sc:Results_det}). \citet{kruk2022} could not identify 61\% of their asteroid trails, which were a median of 1.6\,mag fainter than the identified ones. The two fractions of unknown trails cannot be compared directly, because the studies differ in depth, in filter, and in the date of the census they used. Despite these differences, the unknown objects are about 1.5\,mag fainter than the known ones in both studies. In both, the known objects cluster near the magnitude at which the census of known objects becomes incomplete, and the unknown ones lie between that magnitude and the survey's limit. In the EES, half of the tracklets are unknown at $m_I = \pdcUnknownHalfMag$. Among the known tracklets within 0.1\,mag of this crossover that have a \skybot prediction, the median predicted $V$ is \pdcUnknownHalfMagV. This is \pdcUnknownHalfToRecallMag{}\,mag brighter than $V_{50} = \pdcRecallHalfMag$, where our fitted completeness for known objects falls to 50\% (Sect.\,\ref{sc:Results_recall}). The two groups overlap: \pdcUnknownBrighterThanHalfPercent of the unknown tracklets are brighter than the crossover, and \pdcKnownFainterThanHalfPercent of the known ones are fainter. The median $m_I$ of the known tracklets lies \pdcUnknownHalfAboveKnownMedian{}\,mag brighter than the crossover, and that of the unknown tracklets only \pdcUnknownHalfBelowUnknownMedian{}\,mag fainter. The \pdcUnknownMinusKnownMedianMag{}\,mag gap thus comes mainly from how bright the known objects are, not from how faint the unknown ones are.

The re-detection test (Sect.\,\ref{sc:Results_recall}) shows whether unknown objects are harder to detect than known ones of the same magnitude. Because it starts from our own tracklets, it covers unknown objects, which the \skybot sample cannot. For both groups, it counts only objects already detected in another visit. Within each $m_I$ bin, \texttt{StreakDet} finds a consistent streak of an unknown object in a usable exposure less often than one of a known object: by \pdcRedetUnknownExposureGapA at $m_I$ between 23 and 23.5, by \pdcRedetUnknownExposureGapB between 23.5 and 24, and by \pdcRedetUnknownExposureGapC between 24 and 24.5. Once consistent streaks are found in at least three usable exposures, a tracklet matches the prediction about as often for unknown as for known objects, with differences of \pdcRedetUnknownLinkGapA, \pdcRedetUnknownLinkGapB, and \pdcRedetUnknownLinkGapC. The difference between the two groups thus lies mostly in the detection. In this sample, the re-detection completeness of unknown objects is lower by \pdcRedetUnknownGapMin to \pdcRedetUnknownGapMax over this magnitude range (up to $\pm$\pdcRedetUnknownGapUnc from a bootstrap over objects). In other words, at the same re-detection completeness, the known tracklets are about \pdcRedetUnknownShiftMin to \pdcRedetUnknownShiftMax{}\,mag fainter than the unknown ones. The scatter of the magnitudes from visit to visit and the selection of magnitudes within the bins may contribute up to about \pdcRedetSelectionEstimate to the difference.

Prior to launch, \citet{carry2018} set out three expectations for \Euclid observations of SSOs. We now evaluate these expectations using EES data. First, since most SSOs appear trailed in VIS images, the primary challenge was anticipated to be the astrometry and photometry of these elongated sources. EES measurements illustrate these challenges: the positional repeatability of single streaks is \pdcAstroDetScatterAlong{}\,mas along the direction of motion, against \pdcAstroDetScatterAcross{}\,mas perpendicular to it (Sect.\,\ref{sc:Results_astro}). The fitted \texttt{StreakDet} fluxes are generally lower than the aperture fluxes of the same streaks, and among faint tracklets of similar \texttt{StreakDet} magnitude, faster-moving objects, whose trails are longer, less frequently have an accepted LE2 magnitude (Sect.\,\ref{sc:Results_photo}). Second, the hour-long observation duration for each field was expected to preclude orbit determination for newly discovered objects. EES data confirm this limitation even with repeated visits, since the tracks linked across visits cover at most 1.13\,d and leave main-belt orbits poorly constrained (Sect.\,\ref{sc:Results_orbit}). Third, the simulated \Euclid colours of \citet{carry2018} indicated that classes with distinctive NIR colours would be clearly separable, while the more clustered C, S, and X classes would be more difficult to distinguish. The reference sample of known classes consists primarily of S and C types (Table~\ref{tab:taxo:train}), so it mainly tests the more challenging case. A classifier trained on the measured colours recovers the known class for most objects in a test set from this sample (Sect.\,\ref{sc:Results_taxonomy}); however, the sample contains too few objects from other classes to test their separability.

Distances to the unknown objects, and with them their absolute magnitudes, can be estimated from our ranging with the prior (Sect.~\ref{sc:Results_orbit}) or, without fitting orbits to the short arcs, from the motions of known asteroids. \citet{burdanov2025} assigned each unknown asteroid the mean distance of nearby known asteroids that move most like it in apparent speed and position angle. For about 20\,000 known asteroids, these estimates differed from the true distances by a standard deviation of 0.24\,au. Near the ecliptic, as in the EES, known asteroids with similar motions are numerous, but in the EWS fields, away from the ecliptic, they are scarcer. We tested the method on the known objects of our catalogue, treating each in turn as unknown and estimating its distance from the 17 other known asteroids that move most like it, among those that \skybot predicts in nearby EES fields observed within a day. For 11\,512 tracklets of 2590 objects with a \skybot distance, the errors of the estimated \Euclid-centric distances, relative to the \skybot distances, had a median of +0.003\,au, a robust standard deviation of 0.12\,au, and a standard deviation of 0.30\,au. The large standard deviation comes mostly from 39 tracklets whose 17 nearest known asteroids in speed and position angle include KBOs or Centaurs. With KBOs and Centaurs excluded, the standard deviation drops to 0.15\,au. With this precision, the method can serve as an orbit-free check on the ranging distances of MBOs. Objects outside the main belt, however, get their distances pulled towards it. Hungarias, for example, are predicted to be a median of 0.7\,au too far.

A simpler estimate needs no known asteroids: the distance at which a body on a circular, prograde orbit, moving parallel to the ecliptic, would show the measured apparent speed \citep[e.g.,][]{ivezic2001}. For the same tracklets, except three of the NEA 2024~AF$_2$, which moves too fast for such an orbit anywhere beyond 0.01\,au, the errors of this estimate had a median of $-0.05$\,au, a robust standard deviation of 0.15\,au, and a standard deviation of 0.14\,au. Hungarias come out only 0.07\,au too close. Nearby known asteroids thus give the more precise distances for typical MBOs, while speed alone gives fewer large errors.

Nearby known asteroids also let us ask whether the unknown tracklets are faint because they are far away. Their median estimated \Euclid-centric distance is 2.42\,au, against 2.29\,au for the known tracklets. We corrected each tracklet's $m_I$ for distance and phase angle with the median correction over its 17 nearest known asteroids, using the $H,G_{12}$ phase function \citep{muinonen2010}. If all tracklets share one $G_{12}$, anywhere from 0 to 0.9, the unknown tracklets then remain 1.3\,mag fainter in median absolute magnitude than the known ones, against \pdcUnknownMinusKnownMedianMag{}\,mag in $m_I$. With distances and phase angles from speed alone, the gap is 1.24--1.26\,mag. This is consistent with the unknown objects being smaller or darker, rather than farther away. Where the \Euclid colours suggest a taxonomic class, an albedo typical of that class would convert these absolute magnitudes into rough sizes and, with completeness as a function of absolute magnitude, into a size distribution of the detected asteroids. We leave this to future work.

Candidate comets and NEOs found by \Euclid need prompt ground-based observations because the short arcs of a single visit, or even of the EES, leave their orbits poorly constrained. We reported comet C/2026~S1 (Euclid), found in LE1 images, to the Minor Planet Center, after which ten ground-based stations added astrometry \citep{MPEC2026T146}. We are preparing a larger submission of our EES astrometry and aim to report new candidates promptly. We also plan to share vetted detections from new observations through the Fink broker \citep{moller2021}. Besides comets and NEOs, follow-up could target candidate active objects singled out by unusually wide streaks (Sect.~\ref{sc:Results_det}) and known asteroids whose brightness changes strongly between exposures. If calibrated colours can be produced automatically, unusual colours could also be flagged for spectroscopy. Likewise, if light curves sampled along the streaks \citep{Irureta26} can be extracted automatically, candidate fast rotators could be flagged for time-series photometry.

The EWS avoids the sky within \ang{10} of the ecliptic \citep{Scaramella-EP1}, so the SSOs it observes tend to have higher inclinations \citep{carry2018}. The census of known asteroids is less complete at high inclinations, because most searches for SSOs have focused on the ecliptic \citep{mahlke2018}. Therefore, we expect a larger share of unknown objects in the EWS than in the EES.

A future \Euclid ecliptic campaign would benefit from following the same asteroids over several days. Such arcs would constrain the orbits of the unknown objects with less reliance on the prior from known orbits, and thus also test our estimate that they are fainter in absolute magnitude than the known objects. In the EES, each colour of an unknown object comes from a single dither, and no unknown object has all three colours, which the classification needs (Sect.~\ref{sc:Results_colors}). Repeated visits would give more chances to measure the missing colours. For objects with all three, a taxonomic class and an albedo typical of that class would give a rough size from the absolute magnitude. Less regular intervals between visits would also reduce the rotation-period aliases that the regular sampling of the EES can cause \citep{Irureta26}.

Other surveys will add to these data. LSST is expected to raise the number of known main-belt asteroids to about five million, about 70\% of which can be identified from its first two years of observations \citep{kurlander2025}. Where our detections of unknown objects can be linked to asteroids that LSST discovers, they become precovery observations. The EES already holds a precovery, because it recorded the NEA 2024~AF$_2$ in four visits on 30 and 31 December 2023, about a week before the earliest observation used in its JPL orbit, on 6 January 2024 (JPL Small-Body Database, checked on 23 November 2026). In the simulation of \citet{kurlander2025}, all main-belt asteroids bright enough for LSST pass through its survey area during the ten years, so LSST should also provide orbits for those that the EWS observes away from the ecliptic. SPHEREx surveys the whole sky at 0.75--5\,\micron{} with low spectral resolution \citep{crill2020}. It is expected to give useful flux measurements of about $10^5$ asteroids and high-quality spectra of close to $10^4$ of them \citep{ivezic2022}. For asteroids that both missions observe, these spectra can test the classes derived from the four \Euclid bands.

\section{\label{sc:Conclusions}Conclusions}

In this paper, we tested how well asteroids can be found and measured in real \Euclid images. We applied a detection pipeline, developed and optimised on simulated VIS images, to the 149 EES visits, starting from raw images that we reduced ourselves. We measured how often the pipeline found known asteroids that were detectable in the images, matched the detected objects to known ones, tested orbit calculations on detections linked between visits, and derived colours and taxonomic classes from the objects' VIS and NISP magnitudes.

The detection step of the pipeline carried over from simulated to real VIS images: the \texttt{StreakDet} parameters that \citet{Pontinen20} optimised on simulated images remained largely unchanged. In contrast, the linking step initially joined segments of diffraction spikes from bright stars into false tracklets, necessitating stricter criteria and the addition of an image-stationarity check. Following these modifications, almost no false positives remained. However, the adjustments were tuned using EES images, and the false-positive fraction for other \Euclid data sets remains to be determined. The linking also had to allow for changes in brightness. The flux per unit length of some real streaks varies between exposures by more than the 29\% that the first two linking stages allow, the same value as in the simulations, where each asteroid maintained a constant brightness. For the brighter objects that LE2 measured in several short VIS exposures, the LE2 magnitudes show that most of these variations are real changes in brightness, consistent with rotation. For the fainter majority, the cause is untested. A final linking stage without this tolerance links such streaks, at the cost of 19 more false positives, which the visual review removed. In total, we rejected \pdcFalsePositivePercent of tracklets as false positives in the visual review. The resulting pipeline finds most bright known objects in the completeness sample, and its completeness per predicted tracklet declines at magnitudes comparable to those in the simulations, although the comparison is only qualitative.

The missed detections of bright objects indicate areas for further improvement. Of the \pdcRecallBrightMissVisits predicted tracklets with $V$ brighter than 20 that we missed, \pdcRecallBrightMissEdgeZone lost a streak near a quadrant edge. Rows of empty pixels at the top and bottom of each quadrant distort the local background estimate of \texttt{StreakDet} and obscure streaks near these edges. The linking itself loses few objects. None of the bright misses we inspected had three clean streaks that matched the predicted trail, and in the re-detection test, most missed predictions lack three consistent streaks. Of the predictions with three consistent streaks, nearly all bright ones, about nine in ten at $m_I$ between 23.5 and 24, and three in four between 24 and 24.5 were linked into tracklets. Our inspection of the remaining linking failures points to streak fits near other sources as a second area for improvement.

Three findings regarding the measurements may benefit other users of \Euclid data. First, the \mbox{MJD-OBS} time stamp in VIS images records the start of the instrument sequence rather than the exposure itself. Omitting the delay until the shutter is fully open results in positional offsets from the JPL ephemerides along the direction of motion, with the size of the offset increasing with object speed. Accurate astrometry of moving objects from VIS images therefore requires epochs that account for this delay, which we measured only for the EES \citep[for later data, see][Appendix~C]{DR1-TP002}. Second, for determining asteroid magnitudes, the LE2 catalogues of short VIS exposures are preferable to those of long exposures, which often capture only part of a streak, but their MAG\_AUTO values of trails need corrections for the light outside the Kron aperture and for the background error. Many faint or fast objects lack accepted measurements in the short exposures. For them, subtracting the median offset measured on bright tracklets with LE2 magnitudes, \pdcPhotSdMinusLe{}\,mag, from the raw \texttt{StreakDet} magnitudes gives approximate values. Third, the onboard signal estimator of NISP assumes a constant flux in each pixel, so it overestimates the flux of a moving object, whose light crosses a pixel during only part of the exposure. Unless corrected for this overestimate, which we call the over-read, NISP magnitudes of asteroids, including those of the LE2 catalogues, are too bright. In \YE, \JE, and \HE, the median over-read falls from 0.23, 0.21, and 0.20\,mag for the brightest objects of our sample to 0.08, 0.07, and 0.06\,mag for the faintest. Stars, and the zero points derived from them, are unaffected. The LE2 NISP catalogues also lack many asteroids: they give a magnitude in at least one band for \pdcNispLeTracklets of our sample tracklets, against \pdcNispTracklets with forced photometry at the predicted positions, and their cosmic-ray rejection appears to contribute to the losses.

The arcs of the tracks linked between visits, at most about one day long, provide only weak orbital constraints and can yield spurious solutions unless supplemented with priors from known object orbits. For known asteroids, the classes derived from the four \Euclid bands reproduce established patterns in the main belt, with S types prevalent in the inner and middle belt, C types more common farther out in the belt, and V types associated with the Vesta family. Known objects too slow to leave streaks can still be measured from the LE2 single-exposure catalogues. All \pdcSlowKbos known KBOs that fell on the detectors appear in them, at the positions predicted from their orbits. The NIR colours of the \pdcColorKBO with detections in all four bands follow the overall trend of the JWST-derived colours of KBO classes.

In the EES, \pdcUnknownTrackletsPercent of the tracklets lack a known counterpart. With distances and phase angles estimated from the motions of nearby known asteroids, these tracklets remain 1.3\,mag fainter in median absolute magnitude than the known ones, consistent with smaller or darker objects rather than more distant ones. The EWS, focusing on regions away from the ecliptic, is expected to contain a higher proportion of previously unknown objects than the EES. Unknown objects may later be identified as LSST provides accurate orbits for more objects. Since the pipeline operates on LE1 images, which are available before the LE2 products, it can also find objects requiring rapid follow-up, as demonstrated with comet C/2026~S1.

\citet{Poentinen23}, using a test subset of the simulated images from \citet{Pontinen20}, found that a deep-learning pipeline detects asteroids 0.25--0.5\,mag fainter than the \texttt{StreakDet} pipeline, but cautioned that models trained solely on simulated data may underperform on real images. The detections reported here could supply real VIS streaks for training and evaluating such models.

\section*{Data availability}

The \Euclid data used in this study became public with the first data release, DR1, in November 2026 \citep{DR1cite}. We will make our results available at the CDS when the paper is accepted.

\begin{acknowledgements}

M.P. acknowledges funding from the Vilho, Yrjö and Kalle Väisälä Foundation of the Finnish Academy of Science and Letters and from Karman+. M.G. was partially funded by grant \#361233 from the Research Council of Finland.

This research has made use of the SVO Filter Profile Service ``Carlos Rodrigo'', funded by MCIN/AEI/10.13039/501100011033/ through grant PID2023-146210NB-I00.
The properties of Solar System objects are from the service \ssodnet of the Space Service (SE-OP) of Laboratoire Temps Espace at Paris Observatory through its Solar System Portal (\url{https://ssp.imcce.fr}).
This research used the Virtual Observatory tools
\skybot,\footnote{\url{https://ssp.imcce.fr/webservices/skybot/}}
\ssodnet
(and its \rocks Python client),\footnote{\url{https://rocks.readthedocs.io/}} and
\texttt{TOPCAT}.\footnote{\url{https://www.star.bris.ac.uk/~mbt/topcat/}} 
We thank their developers and maintainers.

This work has made use of data from the European Space Agency (ESA) mission \textit{Gaia} (\url{https://www.cosmos.esa.int/gaia}), processed by the \textit{Gaia} Data Processing and Analysis Consortium (DPAC, \url{https://www.cosmos.esa.int/web/gaia/dpac/consortium}). Funding for the DPAC has been provided by national institutions, in particular the institutions participating in the \textit{Gaia} Multilateral Agreement.

We thank Kristin Anett Remmelgas and Jaagup Kuhi for setting up the ESA Datalabs environment in which we ran the pipeline.

\AckDRone
\AckDatalabs
\AckEC

\end{acknowledgements}

\bibliographystyle{aa} %
\bibliography{Euclid,References}

\begin{thebibliography}{88}
\expandafter\ifx\csname natexlab\endcsname\relax\def\natexlab#1{#1}\fi

\bibitem[{Battaglia {et~al.}(2024)Battaglia, Sirignano, Dusini, Gregorio,
  Ligori, Medinaceli~Villegas, {et~al.}}]{battaglia2024}
Battaglia, P.~M., Sirignano, C., Dusini, S., {et~al.} 2024, in SPIE Conf. Ser.,
  Vol. 13092, Space Telescopes and Instrumentation 2024: Optical, Infrared, and
  Millimeter Wave, ed. L.~E. Coyle, S.~Matsuura, \& M.~D. Perrin (SPIE),
  130923H

\bibitem[{{Berthier} {et~al.}(2023){Berthier}, {Carry}, {Mahlke}, \&
  {Normand}}]{berthier2023}
{Berthier}, J., {Carry}, B., {Mahlke}, M., \& {Normand}, J. 2023, \aap, 671,
  A151

\bibitem[{{Berthier} {et~al.}(2016){Berthier}, {Carry}, {Vachier}, {Eggl}, \&
  {Santerne}}]{berthier2016}
{Berthier}, J., {Carry}, B., {Vachier}, F., {Eggl}, S., \& {Santerne}, A. 2016,
  \mnras, 458, 3394

\bibitem[{{Berthier} {et~al.}(2006){Berthier}, {Vachier}, {Thuillot},
  {Fernique}, {Ochsenbein}, {Genova}, {Lainey}, \& {Arlot}}]{berthier2006}
{Berthier}, J., {Vachier}, F., {Thuillot}, W., {et~al.} 2006, in ASP Conf.
  Ser., Vol. 351, Astronomical Data Analysis Software and Systems XV, ed.
  C.~{Gabriel}, C.~{Arviset}, D.~{Ponz}, \& E.~{Solano}, 367

\bibitem[{{Bertin}(2006)}]{bertin2006}
{Bertin}, E. 2006, in ASP Conf. Ser., Vol. 351, Astronomical Data Analysis
  Software and Systems XV, ed. C.~{Gabriel}, C.~{Arviset}, D.~{Ponz}, \&
  E.~{Solano}, 112

\bibitem[{{Bertin} \& {Arnouts}(1996)}]{bertin1996}
{Bertin}, E. \& {Arnouts}, S. 1996, \aaps, 117, 393

\bibitem[{{Binzel} \& {Xu}(1993)}]{binzel1993}
{Binzel}, R.~P. \& {Xu}, S. 1993, Science, 260, 186

\bibitem[{{Burdanov} {et~al.}(2025){Burdanov}, {de Wit}, {Bro{\v{z}}},
  {M{\"u}ller}, {Hoffmann}, {Ferrais}, {Micheli}, {Jehin}, {Parrott}, {Hasler},
  {Binzel}, {Ducrot}, {Kreidberg}, {Gillon}, {Greene}, {Grundy}, {Kareta},
  {Lagage}, {Moskovitz}, {Thirouin}, {Thomas}, \& {Zieba}}]{burdanov2025}
{Burdanov}, A.~Y., {de Wit}, J., {Bro{\v{z}}}, M., {et~al.} 2025, Nature, 638,
  74

\bibitem[{Carry(2018)}]{carry2018}
Carry, B. 2018, \aap, 609, A113

\bibitem[{{Carvano} {et~al.}(2010){Carvano}, {Hasselmann}, {Lazzaro}, \&
  {Moth{\'e}-Diniz}}]{carvano2010}
{Carvano}, J.~M., {Hasselmann}, P.~H., {Lazzaro}, D., \& {Moth{\'e}-Diniz}, T.
  2010, \aap, 510, A43

\bibitem[{{Chambers} {et~al.}(2016){Chambers}, {Magnier}, {Metcalfe},
  {Flewelling}, {Huber}, {Waters}, {et~al.}}]{chambers2016}
{Chambers}, K.~C., {Magnier}, E.~A., {Metcalfe}, N., {et~al.} 2016,
  arXiv:1612.05560

\bibitem[{{Colazo} {et~al.}(2022){Colazo}, {Alvarez-Candal}, \&
  {Duffard}}]{colazo2022}
{Colazo}, M., {Alvarez-Candal}, A., \& {Duffard}, R. 2022, \aap, 666, A77

\bibitem[{{Copin}(2026)}]{Copin-macctrail}
{Copin}, Y. 2026, {macctrail}: Forward-model photometry of moving Solar System
  objects in Euclid NISP images, version 0.3,
  \url{http://ycopin.pages.euclid-sgs.uk/macctrail/}

\bibitem[{{Crill} {et~al.}(2020){Crill}, {Werner}, {Akeson}, {Ashby}, {Bleem},
  {et~al.}}]{crill2020}
{Crill}, B.~P., {Werner}, M., {Akeson}, R., {et~al.} 2020, in SPIE Conf. Ser.,
  Vol. 11443, Space Telescopes and Instrumentation 2020: Optical, Infrared, and
  Millimeter Wave, 114430I

\bibitem[{{DeMeo} {et~al.}(2009){DeMeo}, {Binzel}, {Slivan}, \&
  {Bus}}]{demeo2009}
{DeMeo}, F.~E., {Binzel}, R.~P., {Slivan}, S.~M., \& {Bus}, S.~J. 2009,
  \icarus, 202, 160

\bibitem[{{DeMeo} \& {Carry}(2013)}]{demeo2013}
{DeMeo}, F.~E. \& {Carry}, B. 2013, \icarus, 226, 723

\bibitem[{DeMeo \& Carry(2014)}]{demeo2014}
DeMeo, F.~E. \& Carry, B. 2014, Nature, 505, 629

\bibitem[{Efron \& Tibshirani(1993)}]{efron1993}
Efron, B. \& Tibshirani, R.~J. 1993, {An Introduction to the Bootstrap}
  (Boston, MA: Springer US)

\bibitem[{Erasmus {et~al.}(2018)Erasmus, McNeill, Mommert, Trilling,
  Sickafoose, \& Van~Gend}]{erasmus2018}
Erasmus, N., McNeill, A., Mommert, M., {et~al.} 2018, ApJS, 237, 19

\bibitem[{{Erasmus} {et~al.}(2019){Erasmus}, {McNeill}, {Mommert}, {Trilling},
  {Sickafoose}, \& {Paterson}}]{erasmus2019}
{Erasmus}, N., {McNeill}, A., {Mommert}, M., {et~al.} 2019, \apjs, 242, 15

\bibitem[{{Euclid Collaboration: Cogato} {et~al.}(2026){Euclid Collaboration:
  Cogato}, {Kubik}, {Barbier}, {et~al.}}]{EU-Cogato}
{Euclid Collaboration: Cogato}, F., {Kubik}, B., {Barbier}, R., {et~al.} 2026,
  \aap, 715, A51

\bibitem[{{Euclid Collaboration: Cropper} {et~al.}(2025){Euclid Collaboration:
  Cropper}, {Al-Bahlawan}, {Amiaux}, {et~al.}}]{EuclidSkyVIS}
{Euclid Collaboration: Cropper}, M., {Al-Bahlawan}, A., {Amiaux}, J., {et~al.}
  2025, A\&A, 697, A2

\bibitem[{{Euclid Collaboration: da Silva} {et~al.}(2026){Euclid Collaboration:
  da Silva}, {Faustini}, {Polenta}, {et~al.}}]{DR1-TP005}
{Euclid Collaboration: da Silva}, R., {Faustini}, F., {Polenta}, G., {et~al.}
  2026, A\&A, submitted, arXiv:2611.16494

\bibitem[{{Euclid Collaboration: Jahnke} {et~al.}(2025){Euclid Collaboration:
  Jahnke}, {Gillard}, {Schirmer}, {et~al.}}]{EuclidSkyNISP}
{Euclid Collaboration: Jahnke}, K., {Gillard}, W., {Schirmer}, M., {et~al.}
  2025, A\&A, 697, A3

\bibitem[{{Euclid Collaboration: McCracken} {et~al.}(2026{\natexlab{a}}){Euclid
  Collaboration: McCracken}, {Benson}, {Cropper}, {et~al.}}]{DR1-TP002}
{Euclid Collaboration: McCracken}, H.~J., {Benson}, K., {Cropper}, M., {et~al.}
  2026{\natexlab{a}}, A\&A, submitted, arXiv:2611.15890

\bibitem[{{Euclid Collaboration: McCracken} {et~al.}(2026{\natexlab{b}}){Euclid
  Collaboration: McCracken}, {Benson}, {Dolding}, {et~al.}}]{Q1-TP002}
{Euclid Collaboration: McCracken}, H.~J., {Benson}, K., {Dolding}, C., {et~al.}
  2026{\natexlab{b}}, \aap, 711, A2

\bibitem[{{Euclid Collaboration: Mellier} {et~al.}(2025){Euclid Collaboration:
  Mellier}, {Abdurro'uf}, {Acevedo~Barroso}, {et~al.}}]{EuclidSkyOverview}
{Euclid Collaboration: Mellier}, Y., {Abdurro'uf}, {Acevedo~Barroso}, J.,
  {et~al.} 2025, A\&A, 697, A1

\bibitem[{{Euclid Collaboration: Polenta} {et~al.}(2026){Euclid Collaboration:
  Polenta}, {Frailis}, {Alavi}, {et~al.}}]{DR1-TP003}
{Euclid Collaboration: Polenta}, G., {Frailis}, M., {Alavi}, A., {et~al.} 2026,
  A\&A, submitted, arXiv:2611.16119

\bibitem[{{Euclid Collaboration: Scaramella} {et~al.}(2022){Euclid
  Collaboration: Scaramella}, {Amiaux}, {Mellier}, {et~al.}}]{Scaramella-EP1}
{Euclid Collaboration: Scaramella}, R., {Amiaux}, J., {Mellier}, Y., {et~al.}
  2022, \aap, 662, A112

\bibitem[{{Euclid Collaboration: Schirmer} {et~al.}(2022){Euclid Collaboration:
  Schirmer}, {Jahnke}, {Seidel}, {et~al.}}]{Schirmer-EP18}
{Euclid Collaboration: Schirmer}, M., {Jahnke}, K., {Seidel}, G., {et~al.}
  2022, \aap, 662, A92

\bibitem[{{Euclid Collaboration: Schirmer} {et~al.}(2026){Euclid Collaboration:
  Schirmer}, {Paterson}, {Alavi}, {et~al.}}]{DR1-TP026}
{Euclid Collaboration: Schirmer}, M., {Paterson}, K., {Alavi}, A., {et~al.}
  2026, A\&A, submitted, arXiv:2611.16546

\bibitem[{{Euclid Collaboration: Tereno} {et~al.}(2026){Euclid Collaboration:
  Tereno}, {Dinis}, {Dupac}, {et~al.}}]{DR1-TP027}
{Euclid Collaboration: Tereno}, I., {Dinis}, J., {Dupac}, X., {et~al.} 2026,
  arXiv preprint, arXiv:2611.17040

\bibitem[{{Euclid Data Release 1}(2026)}]{DR1cite}
{Euclid Data Release 1}. 2026, \url{https://doi.org/10.57780/esa-d079c51}

\bibitem[{Fraser {et~al.}(2016)Fraser, Alexandersen, Schwamb, Marsset, Pike,
  Kavelaars, Bannister, Benecchi, \& Delsanti}]{fraser2016}
Fraser, W., Alexandersen, M., Schwamb, M.~E., {et~al.} 2016, AJ, 151, 158

\bibitem[{{Gaia Collaboration: Brown} {et~al.}(2021){Gaia Collaboration:
  Brown}, {Vallenari}, {Prusti}, {et~al.}}]{gaiaEDR3}
{Gaia Collaboration: Brown}, A.~G.~A., {Vallenari}, A., {Prusti}, T., {et~al.}
  2021, \aap, 649, A1

\bibitem[{{Gaia Collaboration: Prusti} {et~al.}(2016){Gaia Collaboration:
  Prusti}, {de Bruijne}, {Brown}, {Vallenari}, {Babusiaux}, {Bailer-Jones},
  {Bastian}, {Biermann}, {Evans}, {Eyer}, {Jansen}, {Jordi}, {Klioner},
  {Lammers}, {Lindegren}, {Luri}, {Mignard}, {Milligan}, {Panem}, {Poinsignon},
  {Pourbaix}, {Randich}, {Sarri}, {Sartoretti}, {Siddiqui}, {Soubiran},
  {Valette}, {van Leeuwen}, {Walton}, {Aerts}, {Arenou}, {Cropper}, {Drimmel},
  {H{\o}g}, {Katz}, {Lattanzi}, {O'Mullane}, {Grebel}, {Holland}, {Huc},
  {Passot}, {Bramante}, {Cacciari}, {Casta{\~n}eda}, {Chaoul}, {Cheek}, {De
  Angeli}, {Fabricius}, {Guerra}, {Hern{\'a}ndez}, {Jean-Antoine-Piccolo},
  {Masana}, {Messineo}, {Mowlavi}, {Nienartowicz}, {Ord{\'o}{\~n}ez-Blanco},
  {Panuzzo}, {Portell}, {Richards}, {Riello}, {Seabroke}, {Tanga},
  {Th{\'e}venin}, {Torra}, {Els}, {Gracia-Abril}, {Comoretto},
  {Garcia-Reinaldos}, {Lock}, {Mercier}, {Altmann}, {Andrae}, {Astraatmadja},
  {Bellas-Velidis}, {Benson}, {Berthier}, {Blomme}, {Busso}, {Carry},
  {Cellino}, {Clementini}, {Cowell}, {Creevey}, {Cuypers}, {Davidson}, {De
  Ridder}, {de Torres}, {Delchambre}, {Dell'Oro}, {Ducourant}, {Fr{\'e}mat},
  {Garc{\'\i}a-Torres}, {Gosset}, {Halbwachs}, {Hambly}, {Harrison}, {Hauser},
  {Hestroffer}, {Hodgkin}, {Huckle}, {Hutton}, {Jasniewicz}, {Jordan},
  {Kontizas}, {Korn}, {Lanzafame}, {Manteiga}, {Moitinho}, {Muinonen},
  {Osinde}, {Pancino}, {Pauwels}, {Petit}, {Recio-Blanco}, {Robin}, {Sarro},
  {Siopis}, {Smith}, {Smith}, {Sozzetti}, {Thuillot}, {van Reeven}, {Viala},
  {Abbas}, {Abreu Aramburu}, {Accart}, {Aguado}, {Allan}, {Allasia},
  {Altavilla}, {{\'A}lvarez}, {Alves}, {Anderson}, {Andrei}, {Anglada Varela},
  {Antiche}, {Antoja}, {Ant{\'o}n}, {Arcay}, {Atzei}, {Ayache}, {Bach},
  {Baker}, {Balaguer-N{\'u}{\~n}ez}, {Barache}, {Barata}, {Barbier}, {Barblan},
  {Baroni}, {Barrado y Navascu{\'e}s}, {Barros}, {Barstow}, {Becciani},
  {Bellazzini}, {Bellei}, {Bello Garc{\'\i}a}, {Belokurov}, {Bendjoya},
  {Berihuete}, {Bianchi}, {Bienaym{\'e}}, {Billebaud}, {Blagorodnova},
  {Blanco-Cuaresma}, {Boch}, {Bombrun}, {Borrachero}, {Bouquillon}, {Bourda},
  {Bouy}, {Bragaglia}, {Breddels}, {Brouillet}, {Br{\"u}semeister},
  {Bucciarelli}, {Budnik}, {Burgess}, {Burgon}, {Burlacu}, {Busonero}, {Buzzi},
  {Caffau}, {Cambras}, {Campbell}, {Cancelliere}, {Cantat-Gaudin}, {Carlucci},
  {Carrasco}, {Castellani}, {Charlot}, {Charnas}, {Charvet}, {Chassat},
  {Chiavassa}, {Clotet}, {Cocozza}, {Collins}, {Collins}, {Costigan}, {Crifo},
  {Cross}, {Crosta}, {Crowley}, {Dafonte}, {Damerdji}, {Dapergolas}, {David},
  {David}, {De Cat}, {de Felice}, {de Laverny}, {De Luise}, {De March}, {de
  Martino}, {de Souza}, {Debosscher}, {del Pozo}, {Delbo}, {Delgado},
  {Delgado}, {di Marco}, {Di Matteo}, {Diakite}, {Distefano}, {Dolding}, {Dos
  Anjos}, {Drazinos}, {Dur{\'a}n}, {Dzigan}, {Ecale}, {Edvardsson}, {Enke},
  {Erdmann}, {Escolar}, {Espina}, {Evans}, {Eynard Bontemps}, {Fabre},
  {Fabrizio}, {Faigler}, {Falc{\~a}o}, {Farr{\`a}s Casas}, {Faye}, {Federici},
  {Fedorets}, {Fern{\'a}ndez-Hern{\'a}ndez}, {Fernique}, {Fienga}, {Figueras},
  {Filippi}, {Findeisen}, {Fonti}, {Fouesneau}, {Fraile}, {Fraser}, {Fuchs},
  {Furnell}, {Gai}, {Galleti}, {Galluccio}, {Garabato}, {Garc{\'\i}a-Sedano},
  {Gar{\'e}}, {Garofalo}, {Garralda}, {Gavras}, {Gerssen}, {Geyer}, {Gilmore},
  {Girona}, {Giuffrida}, {Gomes}, {Gonz{\'a}lez-Marcos},
  {Gonz{\'a}lez-N{\'u}{\~n}ez}, {Gonz{\'a}lez-Vidal}, {Granvik}, {Guerrier},
  {Guillout}, {Guiraud}, {G{\'u}rpide}, {Guti{\'e}rrez-S{\'a}nchez}, {Guy},
  {Haigron}, {Hatzidimitriou}, {Haywood}, {Heiter}, {Helmi}, {Hobbs},
  {Hofmann}, {Holl}, {Holland}, {Hunt}, {Hypki}, {Icardi}, {Irwin}, {Jevardat
  de Fombelle}, {Jofr{\'e}}, {Jonker}, {Jorissen}, {Julbe}, {Karampelas},
  {Kochoska}, {Kohley}, {Kolenberg}, {Kontizas}, {Koposov}, {Kordopatis},
  {Koubsky}, {Kowalczyk}, {Krone-Martins}, {Kudryashova}, {Kull}, {Bachchan},
  {Lacoste-Seris}, {Lanza}, {Lavigne}, {Le Poncin-Lafitte}, {Lebreton},
  {Lebzelter}, {Leccia}, {Leclerc}, {Lecoeur-Taibi}, {Lemaitre}, {Lenhardt},
  {Leroux}, {Liao}, {Licata}, {Lindstr{\o}m}, {Lister}, {Livanou}, {Lobel},
  {L{\"o}ffler}, {L{\'o}pez}, {Lopez-Lozano}, {Lorenz}, {Loureiro},
  {MacDonald}, {Magalh{\~a}es Fernandes}, {Managau}, {Mann}, {Mantelet},
  {Marchal}, {Marchant}, {Marconi}, {Marie}, {Marinoni}, {Marrese},
  {Marschalk{\'o}}, {Marshall}, {Mart{\'\i}n-Fleitas}, {Martino}, {Mary},
  {Matijevi{\v{c}}}, {Mazeh}, {McMillan}, {Messina}, {Mestre}, {Michalik},
  {Millar}, {Miranda}, {Molina}, {Molinaro}, {Molinaro}, {Moln{\'a}r},
  {Moniez}, {Montegriffo}, {Monteiro}, {Mor}, {Mora}, {Morbidelli}, {Morel},
  {Morgenthaler}, {Morley}, {Morris}, {Mulone}, {Muraveva}, {Musella},
  {Narbonne}, {Nelemans}, {Nicastro}, {Noval}, {Ord{\'e}novic},
  {Ordieres-Mer{\'e}}, {Osborne}, {Pagani}, {Pagano}, {Pailler}, {Palacin},
  {Palaversa}, {Parsons}, {Paulsen}, {Pecoraro}, {Pedrosa}, {Pentik{\"a}inen},
  {Pereira}, {Pichon}, {Piersimoni}, {Pineau}, {Plachy}, {Plum}, {Poujoulet},
  {Pr{\v{s}}a}, {Pulone}, {Ragaini}, {Rago}, {Rambaux}, {Ramos-Lerate},
  {Ranalli}, {Rauw}, {Read}, {Regibo}, {Renk}, {Reyl{\'e}}, {Ribeiro},
  {Rimoldini}, {Ripepi}, {Riva}, {Rixon}, {Roelens}, {Romero-G{\'o}mez},
  {Rowell}, {Royer}, {Rudolph}, {Ruiz-Dern}, {Sadowski}, {Sagrist{\`a}
  Sell{\'e}s}, {Sahlmann}, {Salgado}, {Salguero}, {Sarasso}, {Savietto},
  {Schnorhk}, {Schultheis}, {Sciacca}, {Segol}, {Segovia}, {Segransan},
  {Serpell}, {Shih}, {Smareglia}, {Smart}, {Smith}, {Solano}, {Solitro},
  {Sordo}, {Soria Nieto}, {Souchay}, {Spagna}, {Spoto}, {Stampa}, {Steele},
  {Steidelm{\"u}ller}, {Stephenson}, {Stoev}, {Suess}, {S{\"u}veges}, {Surdej},
  {Szabados}, {Szegedi-Elek}, {Tapiador}, {Taris}, {Tauran}, {Taylor},
  {Teixeira}, {Terrett}, {Tingley}, {Trager}, {Turon}, {Ulla}, {Utrilla},
  {Valentini}, {van Elteren}, {Van Hemelryck}, {van Leeuwen}, {Varadi},
  {Vecchiato}, {Veljanoski}, {Via}, {Vicente}, {Vogt}, {Voss}, {Votruba},
  {Voutsinas}, {Walmsley}, {Weiler}, {Weingrill}, {Werner}, {Wevers},
  {Whitehead}, {Wyrzykowski}, {Yoldas}, {{\v{Z}}erjal}, {Zucker}, {Zurbach},
  {Zwitter}, {Alecu}, {Allen}, {Allende Prieto}, {Amorim},
  {Anglada-Escud{\'e}}, {Arsenijevic}, {Azaz}, {Balm}, {Beck}, {Bernstein},
  {Bigot}, {Bijaoui}, {Blasco}, {Bonfigli}, {Bono}, {Boudreault}, {Bressan},
  {Brown}, {Brunet}, {Bunclark}, {Buonanno}, {Butkevich}, {Carret}, {Carrion},
  {Chemin}, {Ch{\'e}reau}, {Corcione}, {Darmigny}, {de Boer}, {de Teodoro}, {de
  Zeeuw}, {Delle Luche}, {Domingues}, {Dubath}, {Fodor}, {Fr{\'e}zouls},
  {Fries}, {Fustes}, {Fyfe}, {Gallardo}, {Gallegos}, {Gardiol}, {Gebran},
  {Gomboc}, {G{\'o}mez}, {Grux}, {Gueguen}, {Heyrovsky}, {Hoar}, {Iannicola},
  {Isasi Parache}, {Janotto}, {Joliet}, {Jonckheere}, {Keil}, {Kim},
  {Klagyivik}, {Klar}, {Knude}, {Kochukhov}, {Kolka}, {Kos}, {Kutka}, {Lainey},
  {LeBouquin}, {Liu}, {Loreggia}, {Makarov}, {Marseille}, {Martayan},
  {Martinez-Rubi}, {Massart}, {Meynadier}, {Mignot}, {Munari}, {Nguyen},
  {Nordlander}, {Ocvirk}, {O'Flaherty}, {Olias Sanz}, {Ortiz}, {Osorio},
  {Oszkiewicz}, {Ouzounis}, {Palmer}, {Park}, {Pasquato}, {Peltzer}, {Peralta},
  {P{\'e}turaud}, {Pieniluoma}, {Pigozzi}, {Poels}, {Prat}, {Prod'homme},
  {Raison}, {Rebordao}, {Risquez}, {Rocca-Volmerange}, {Rosen}, {Ruiz-Fuertes},
  {Russo}, {Sembay}, {Serraller Vizcaino}, {Short}, {Siebert}, {Silva},
  {Sinachopoulos}, {Slezak}, {Soffel}, {Sosnowska}, {Strai{\v{z}}ys}, {ter
  Linden}, {Terrell}, {Theil}, {Tiede}, {Troisi}, {Tsalmantza}, {Tur},
  {Vaccari}, {Vachier}, {Valles}, {Van Hamme}, {Veltz}, {Virtanen}, {Wallut},
  {Wichmann}, {Wilkinson}, {Ziaeepour}, \& {Zschocke}}]{gaia2016}
{Gaia Collaboration: Prusti}, T., {de Bruijne}, J.~H.~J., {Brown}, A.~G.~A.,
  {et~al.} 2016, \aap, 595, A1

\bibitem[{{Gaia Collaboration: Vallenari} {et~al.}(2023){Gaia Collaboration:
  Vallenari}, {Brown}, {Prusti}, {et~al.}}]{gaiaDR3}
{Gaia Collaboration: Vallenari}, A., {Brown}, A.~G.~A., {Prusti}, T., {et~al.}
  2023, \aap, 674, A1

\bibitem[{Gillard {et~al.}(2024)Gillard, Dusini, Jahnke, Prieto, Auricchio,
  Barbier, Balbi, {et~al.}}]{gillard2024}
Gillard, W., Dusini, S., Jahnke, K., {et~al.} 2024, in SPIE Conf. Ser., Vol.
  13092, Space Telescopes and Instrumentation 2024: Optical, Infrared, and
  Millimeter Wave, ed. L.~E. Coyle, S.~Matsuura, \& M.~D. Perrin (SPIE),
  130920O

\bibitem[{Giorgini {et~al.}(1996)Giorgini, Yeomans, Chamberlin, Chodas,
  Jacobson, Keesey, Lieske, Ostro, Standish, \& Wimberly}]{giorgini1996}
Giorgini, J.~D., Yeomans, D.~K., Chamberlin, A.~B., {et~al.} 1996, in
  AAS/Division for Planetary Sciences Meeting Abstracts, Vol.~28, 25.04

\bibitem[{{Gradie} \& {Tedesco}(1982)}]{GT1982}
{Gradie}, J. \& {Tedesco}, E. 1982, Science, 216, 1405

\bibitem[{Granvik {et~al.}(2009)Granvik, Virtanen, Oszkiewicz, \&
  Muinonen}]{granvik2009}
Granvik, M., Virtanen, J., Oszkiewicz, D., \& Muinonen, K. 2009, M\&PS, 44,
  1853

\bibitem[{{Heinze} {et~al.}(2019){Heinze}, {Trollo}, \& {Metchev}}]{heinze2019}
{Heinze}, A.~N., {Trollo}, J., \& {Metchev}, S. 2019, \aj, 158, 232

\bibitem[{Howell(1989)}]{howell1989}
Howell, S.~B. 1989, \pasp, 101, 616

\bibitem[{{Irureta-Goyena} {et~al.}(2026){Irureta-Goyena}, {Altieri}, {Kneib},
  {et~al.}}]{Irureta26}
{Irureta-Goyena}, B.~Y., {Altieri}, B., {Kneib}, J.-P., {et~al.} 2026, \aap,
  710, A27

\bibitem[{{Ivezi{\'c}} {et~al.}(2022){Ivezi{\'c}}, {Ivezi{\'c}}, {Moeyens},
  {Lisse}, {Bus}, {Jones}, {Crill}, {Dor{\'e}}, \& {Emery}}]{ivezic2022}
{Ivezi{\'c}}, {\v{Z}}., {Ivezi{\'c}}, V., {Moeyens}, J., {et~al.} 2022,
  \icarus, 371, 114696

\bibitem[{{Ivezi{\'c}} {et~al.}(2001){Ivezi{\'c}}, {Tabachnik}, {Rafikov},
  {Lupton}, {Quinn}, {Hammergren}, {Eyer}, {Chu}, {Armstrong}, {Fan},
  {Finlator}, {Geballe}, {Gunn}, {Hennessy}, {Knapp}, {Leggett}, {Munn},
  {Pier}, {Rockosi}, {Schneider}, {Strauss}, {Yanny}, {Brinkmann}, {Csabai},
  {Hindsley}, {Kent}, {Lamb}, {Margon}, {McKay}, {Smith}, {Waddel}, {York}, \&
  {SDSS Collaboration}}]{ivezic2001}
{Ivezi{\'c}}, {\v Z}., {Tabachnik}, S., {Rafikov}, R., {et~al.} 2001, AJ, 122,
  2749

\bibitem[{{Jedicke} {et~al.}(2016){Jedicke}, {Bolin}, {Granvik}, \&
  {Beshore}}]{jedicke2016}
{Jedicke}, R., {Bolin}, B., {Granvik}, M., \& {Beshore}, E. 2016, Icarus, 266,
  173

\bibitem[{{Jedicke} {et~al.}(2015){Jedicke}, {Granvik}, {Micheli}, {Ryan},
  {Spahr}, \& {Yeomans}}]{jedicke2015}
{Jedicke}, R., {Granvik}, M., {Micheli}, M., {et~al.} 2015, in Asteroids IV,
  ed. P.~{Michel}, F.~E. {DeMeo}, \& W.~F. {Bottke} (University of Arizona
  Press), 795

\bibitem[{Kruk {et~al.}(2022)Kruk, {Garc{\'\i}a Mart{\'\i}n}, Popescu,
  Mer{\'\i}n, Mahlke, Carry, Thomson, Karada{\u{g}}, Dur{\'a}n, Racero,
  {et~al.}}]{kruk2022}
Kruk, S., {Garc{\'\i}a Mart{\'\i}n}, P., Popescu, M., {et~al.} 2022, \aap, 661,
  A85

\bibitem[{{Kubica} {et~al.}(2007){Kubica}, {Denneau}, {Grav}, {Heasley},
  {Jedicke}, {Masiero}, {Milani}, {Moore}, {Tholen}, \&
  {Wainscoat}}]{kubica2007}
{Kubica}, J., {Denneau}, L., {Grav}, T., {et~al.} 2007, \icarus, 189, 151

\bibitem[{{Kubik} {et~al.}(2016){Kubik}, {Barbier}, {Chabanat}, {Chapon},
  {Clemens}, {Ealet}, {Ferriol}, {Gillard}, {Secroun}, {Serra}, {Smadja}, \&
  {Tilquin}}]{2016PASP..128j4504K}
{Kubik}, B., {Barbier}, R., {Chabanat}, E., {et~al.} 2016, \pasp, 128, 104504

\bibitem[{{Kurlander} {et~al.}(2025){Kurlander}, {Bernardinelli}, {Schwamb},
  {Juri{\'c}}, {Murtagh}, {Chandler}, {Merritt}, {Nesvorn{\'y}},
  {Vokrouhlick{\'y}}, {Jones}, \& et~al.}]{kurlander2025}
{Kurlander}, J.~A., {Bernardinelli}, P.~H., {Schwamb}, M.~E., {et~al.} 2025,
  \aj, 170, 99

\bibitem[{Lang {et~al.}(2010)Lang, Hogg, Mierle, Blanton, \& Roweis}]{Lang2010}
Lang, D., Hogg, D.~W., Mierle, K., Blanton, M., \& Roweis, S. 2010, AJ, 139,
  1782

\bibitem[{{Laureijs} {et~al.}(2011){Laureijs}, {Amiaux}, {Arduini},
  {Augu{\`e}res}, {Brinchmann}, {Cole}, {Cropper}, {Dabin}, {Duvet}, {Ealet},
  {Garilli}, {Gondoin}, {Guzzo}, {Hoar}, {Hoekstra}, {Holmes}, {Kitching},
  {Maciaszek}, {Mellier}, {Pasian}, {Percival}, {Rhodes}, {Saavedra Criado},
  {Sauvage}, {Scaramella}, {Valenziano}, {Warren}, {Bender}, {Castander},
  {Cimatti}, {Le F{\`e}vre}, {Kurki-Suonio}, {Levi}, {Lilje}, {Meylan},
  {Nichol}, {Pedersen}, {Popa}, {Rebolo Lopez}, {Rix}, {Rottgering},
  {Zeilinger}, {Grupp}, {Hudelot}, {Massey}, {Meneghetti}, {Miller}, {Paltani},
  {Paulin-Henriksson}, {Pires}, {Saxton}, {Schrabback}, {Seidel}, {Walsh},
  {Aghanim}, {Amendola}, {Bartlett}, {Baccigalupi}, {Beaulieu}, {Benabed},
  {Cuby}, {Elbaz}, {Fosalba}, {Gavazzi}, {Helmi}, {Hook}, {Irwin}, {Kneib},
  {Kunz}, {Mannucci}, {Moscardini}, {Tao}, {Teyssier}, {Weller}, {Zamorani},
  {Zapatero Osorio}, {Boulade}, {Foumond}, {Di Giorgio}, {Guttridge}, {James},
  {Kemp}, {Martignac}, {Spencer}, {Walton}, {Bl{\"u}mchen}, {Bonoli},
  {Bortoletto}, {Cerna}, {Corcione}, {Fabron}, {Jahnke}, {Ligori}, {Madrid},
  {Martin}, {Morgante}, {Pamplona}, {Prieto}, {Riva}, {Toledo}, {Trifoglio},
  {Zerbi}, {Abdalla}, {Douspis}, {Grenet}, {Borgani}, {Bouwens}, {Courbin},
  {Delouis}, {Dubath}, {Fontana}, {Frailis}, {Grazian}, {Koppenh{\"o}fer},
  {Mansutti}, {Melchior}, {Mignoli}, {Mohr}, {Neissner}, {Noddle}, {Poncet},
  {Scodeggio}, {Serrano}, {Shane}, {Starck}, {Surace}, {Taylor},
  {Verdoes-Kleijn}, {Vuerli}, {Williams}, {Zacchei}, {Altieri}, {Escudero
  Sanz}, {Kohley}, {Oosterbroek}, {Astier}, {Bacon}, {Bardelli}, {Baugh},
  {Bellagamba}, {Benoist}, {Bianchi}, {Biviano}, {Branchini}, {Carbone},
  {Cardone}, {Clements}, {Colombi}, {Conselice}, {Cresci}, {Deacon}, {Dunlop},
  {Fedeli}, {Fontanot}, {Franzetti}, {Giocoli}, {Garcia-Bellido}, {Gow},
  {Heavens}, {Hewett}, {Heymans}, {Holland}, {Huang}, {Ilbert}, {Joachimi},
  {Jennins}, {Kerins}, {Kiessling}, {Kirk}, {Kotak}, {Krause}, {Lahav}, {van
  Leeuwen}, {Lesgourgues}, {Lombardi}, {Magliocchetti}, {Maguire}, {Majerotto},
  {Maoli}, {Marulli}, {Maurogordato}, {McCracken}, {McLure}, {Melchiorri},
  {Merson}, {Moresco}, {Nonino}, {Norberg}, {Peacock}, {Pello}, {Penny},
  {Pettorino}, {Di Porto}, {Pozzetti}, {Quercellini}, {Radovich}, {Rassat},
  {Roche}, {Ronayette}, {Rossetti}, {Sartoris}, {Schneider}, {Semboloni},
  {Serjeant}, {Simpson}, {Skordis}, {Smadja}, {Smartt}, {Spano}, {Spiro},
  {Sullivan}, {Tilquin}, {Trotta}, {Verde}, {Wang}, {Williger}, {Zhao},
  {Zoubian}, \& {Zucca}}]{Laureijs11}
{Laureijs}, R., {Amiaux}, J., {Arduini}, S., {et~al.} 2011, ESA/SRE(2011)12,
  arXiv:1110.3193

\bibitem[{Mahlke {et~al.}(2018)Mahlke, Bouy, Altieri, Kleijn, Carry, Bertin,
  de~Jong, Kuijken, McFarland, \& Valentijn}]{mahlke2018}
Mahlke, M., Bouy, H., Altieri, B., {et~al.} 2018, \aap, 610, A21

\bibitem[{{Mahlke} {et~al.}(2022){Mahlke}, {Carry}, \& {Mattei}}]{mahlke2022}
{Mahlke}, M., {Carry}, B., \& {Mattei}, P.-A. 2022, \aap, 665, A26

\bibitem[{McCully {et~al.}(2018)McCully, Crawford, Kovacs, Tollerud, Betts,
  Bradley, Craig, Turner, Streicher, Sipocz, Robitaille, \& Deil}]{mccully2018}
McCully, C., Crawford, S., Kovacs, G., {et~al.} 2018, astropy/astroscrappy:
  v1.0.5 Zenodo Release, \url{https://doi.org/10.5281/zenodo.1482019}

\bibitem[{{Merlin} {et~al.}(2017){Merlin}, {Hromakina}, {Perna}, {Hong}, \&
  {Alvarez-Candal}}]{merlin2017}
{Merlin}, F., {Hromakina}, T., {Perna}, D., {Hong}, M.~J., \& {Alvarez-Candal},
  A. 2017, \aap, 604, A86

\bibitem[{{Minor Planet Center}(2026)}]{MPEC2026T146}
{Minor Planet Center}. 2026, Minor Planet Electronic Circulars, 2026-T146

\bibitem[{{Moffat}(1969)}]{1969A&A.....3..455M}
{Moffat}, A.~F.~J. 1969, \aap, 3, 455

\bibitem[{{M{\"o}ller} {et~al.}(2021){M{\"o}ller}, {Peloton}, {Ishida},
  {Arnault}, {Bachelet}, {Blaineau}, {Boutigny}, {Chauhan}, {Gangler},
  {Hernandez}, {Hrivnac}, {Leoni}, {Leroy}, {Moniez}, {Pateyron}, {Ramparison},
  {Turpin}, {Ansari}, {Allam}, {Bajat}, {Biswas}, {Boucaud}, {Bregeon},
  {Campagne}, {Cohen-Tanugi}, {Coleiro}, {Dornic}, {Fouchez}, {Godet}, {Gris},
  {Karpov}, {Nebot Gomez-Moran}, {Neveu}, {Plaszczynski}, {Savchenko}, \&
  {Webb}}]{moller2021}
{M{\"o}ller}, A., {Peloton}, J., {Ishida}, E. E.~O., {et~al.} 2021, \mnras,
  501, 3272

\bibitem[{{Muinonen} {et~al.}(2010){Muinonen}, {Belskaya}, {Cellino},
  {Delb{\`o}}, {Levasseur-Regourd}, {Penttil{\"a}}, \&
  {Tedesco}}]{muinonen2010}
{Muinonen}, K., {Belskaya}, I.~N., {Cellino}, A., {et~al.} 2010, \icarus, 209,
  542

\bibitem[{{Muinonen} {et~al.}(2016){Muinonen}, {Fedorets}, {Pentik{\"a}inen},
  {Pieniluoma}, {Oszkiewicz}, {Granvik}, {Virtanen}, {Tanga}, {Mignard},
  {Berthier}, \& et~al.}]{muinonen2016}
{Muinonen}, K., {Fedorets}, G., {Pentik{\"a}inen}, H., {et~al.} 2016, \planss,
  123, 95

\bibitem[{Muinonen {et~al.}(2006)Muinonen, Virtanen, Granvik, \&
  Laakso}]{muinonen2006}
Muinonen, K., Virtanen, J., Granvik, M., \& Laakso, T. 2006, \mnras, 368, 809

\bibitem[{{Navarro} {et~al.}(2024){Navarro}, {del Rio}, {Angel Diego},
  {Lopez-Caniego}, {Marinic}, {Kruk}, {Reerink}, \& {Arviset}}]{Datalabscite}
{Navarro}, V., {del Rio}, S., {Angel Diego}, M., {et~al.} 2024, in Space Data
  Management. Studies in Big Data, Vol. 141, 1--13

\bibitem[{{Nucita} {et~al.}(2025){Nucita}, {Conversi}, {Verdier}, {Franco},
  {Sacquegna}, {P{\"o}ntinen}, {Altieri}, {Carry}, {De Paolis}, {Strafella},
  {Orofino}, {Maiorano}, {Kansal}, {Vavrek}, {Miluzio}, {Granvik}, {Testa},
  {Aghanim}, {Andreon}, {Auricchio}, {Baldi}, {Bardelli}, {Branchini},
  {Brescia}, {Brinchmann}, {Camera}, {Capobianco}, {Carbone}, {Carretero},
  {Casas}, {Castellano}, {Castignani}, {Cavuoti}, {Cimatti}, {Congedo},
  {Conselice}, {Copin}, {Courbin}, {Courtois}, {Da Silva}, {Degaudenzi}, {Di
  Giorgio}, {Dinis}, {Dubath}, {Dupac}, {Dusini}, {Farina}, {Farrens},
  {Ferriol}, {Frailis}, {Franceschi}, {Fumana}, {Galeotta}, {Gillis},
  {Giocoli}, {G{\'o}mez-Alvarez}, {Grazian}, {Grupp}, {Haugan}, {Hoar},
  {Holmes}, {Hormuth}, {Hornstrup}, {Hudelot}, {Jahnke}, {Jhabvala},
  {Keih{\"a}nen}, {Kermiche}, {Kiessling}, {Kilbinger}, {Kohley}, {Kubik},
  {K{\"u}mmel}, {Kurki-Suonio}, {Laureijs}, {Ligori}, {Lilje}, {Lindholm},
  {Lloro}, {Maiorano}, {Mansutti}, {Marggraf}, {Markovic}, {Martinet},
  {Marulli}, {Massey}, {Masters}, {Medinaceli}, {Mei}, {Mellier}, {Meneghetti},
  {Meylan}, {Moresco}, {Moscardini}, {Nakajima}, {Niemi}, {Padilla}, {Paltani},
  {Pasian}, {Pedersen}, {Pettorino}, {Pires}, {Polenta}, {Poncet}, {Popa},
  {Pozzetti}, {Raison}, {Rebolo}, {Renzi}, {Rhodes}, {Riccio}, {Romelli},
  {Roncarelli}, {Rossetti}, {Saglia}, {Sapone}, {Sartoris}, {Schirmer},
  {Schneider}, {Secroun}, {Seidel}, {Serrano}, {Sirignano}, {Sirri},
  {Skottfelt}, {Stanco}, {Steinwagner}, {Tallada-Cresp{\'\i}}, {Taylor},
  {Tereno}, {Toledo-Moreo}, {Torradeflot}, {Tutusaus}, {Valenziano},
  {Vassallo}, {Verdoes Kleijn}, {Veropalumbo}, {Wang}, {Weller}, {Zacchei},
  {Zucca}, {Bolzonella}, {Burigana}, \& {Scottez}}]{nucita2025}
{Nucita}, A.~A., {Conversi}, L., {Verdier}, A., {et~al.} 2025, \aap, 694, A116

\bibitem[{Pedregosa {et~al.}(2011)Pedregosa, Varoquaux, Gramfort, Michel,
  Thirion, Grisel, Blondel, Prettenhofer, Weiss, Dubourg, Vanderplas, Passos,
  Cournapeau, Brucher, Perrot, \& Duchesnay}]{scikit-learn}
Pedregosa, F., Varoquaux, G., Gramfort, A., {et~al.} 2011, JMLR, 12, 2825

\bibitem[{{Pinilla-Alonso} {et~al.}(2025){Pinilla-Alonso}, {Brunetto}, {De
  Pr{\'a}}, {Holler}, {H{\'e}nault}, {Feliciano}, {Lorenzi}, {Pendleton},
  {Cruikshank}, {M{\"u}ller}, \& et~al.}]{pinilla_alonso2025}
{Pinilla-Alonso}, N., {Brunetto}, R., {De Pr{\'a}}, M.~N., {et~al.} 2025, Nat.
  Astron., 9, 230

\bibitem[{{P{\"o}ntinen} {et~al.}(2020){P{\"o}ntinen}, {Granvik}, {Nucita},
  {et~al.}}]{Pontinen20}
{P{\"o}ntinen}, M., {Granvik}, M., {Nucita}, A.~A., {et~al.} 2020, \aap, 644,
  A35

\bibitem[{{P{\"o}ntinen} {et~al.}(2023){P{\"o}ntinen}, {Granvik}, {Nucita},
  {et~al.}}]{Poentinen23}
{P{\"o}ntinen}, M., {Granvik}, M., {Nucita}, A.~A., {et~al.} 2023, \aap, 679,
  A135

\bibitem[{Popescu {et~al.}(2018)Popescu, Licandro, Carvano, Stoicescu,
  de~Le{\'o}n, Morate, Boac{\u{a}}, \& Cristescu}]{popescu2018}
Popescu, M., Licandro, J., Carvano, J., {et~al.} 2018, \aap, 617, A12

\bibitem[{Popescu {et~al.}(2016)Popescu, Licandro, Morate, de~Le{\'o}n,
  Nedelcu, Rebolo, McMahon, Gonzalez-Solares, \& Irwin}]{popescu2016}
Popescu, M., Licandro, J., Morate, D., {et~al.} 2016, \aap, 591, A115

\bibitem[{{Reddy} {et~al.}(2015){Reddy}, {Dunn}, {Thomas}, {Moskovitz}, \&
  {Burbine}}]{reddy2015}
{Reddy}, V., {Dunn}, T.~L., {Thomas}, C.~A., {Moskovitz}, N.~A., \& {Burbine},
  T.~H. 2015, in Asteroids IV, ed. P.~{Michel}, F.~E. {DeMeo}, \& W.~F.
  {Bottke} (University of Arizona Press), 43

\bibitem[{{Rivkin}(2012)}]{rivkin2012}
{Rivkin}, A.~S. 2012, \icarus, 221, 744

\bibitem[{{Rodrigo} \& {Solano}(2020)}]{2020sea..confE.182R}
{Rodrigo}, C. \& {Solano}, E. 2020, in XIV.0 Scientific Meeting (virtual) of
  the Spanish Astronomical Society, 182

\bibitem[{Rodrigo {et~al.}(2012)Rodrigo, Solano, \& Bayo}]{2012-IVOA-Rodrigo}
Rodrigo, C., Solano, E., \& Bayo, A. 2012, {SVO Filter Profile Service Version
  1.0}, {IVOA Note}, International Virtual Observatory Alliance

\bibitem[{Schlafly {et~al.}(2019)Schlafly, Meisner, \& Green}]{Schlafly_2019}
Schlafly, E.~F., Meisner, A.~M., \& Green, G.~M. 2019, ApJS, 240, 30

\bibitem[{{Sergeyev} \& {Carry}(2021)}]{sergeyev2021}
{Sergeyev}, A.~V. \& {Carry}, B. 2021, \aap, 652, A59

\bibitem[{{Sergeyev} {et~al.}(2022){Sergeyev}, {Carry}, {Onken}, {Devillepoix},
  {Wolf}, \& {Chang}}]{sergeyev2022}
{Sergeyev}, A.~V., {Carry}, B., {Onken}, C.~A., {et~al.} 2022, \aap, 658, A109

\bibitem[{{Stetson}(1987)}]{stetson1987}
{Stetson}, P.~B. 1987, \pasp, 99, 191

\bibitem[{Tholen(1984)}]{tholen1984}
Tholen, D.~J. 1984, PhD thesis, The University of Arizona

\bibitem[{van Dokkum(2001)}]{vandokkum2001}
van Dokkum, P.~G. 2001, \pasp, 113, 1420

\bibitem[{{Vavilov} \& {Carry}(2025)}]{vavilov2025}
{Vavilov}, D.~E. \& {Carry}, B. 2025, \aap, 693, A66

\bibitem[{Vere{\v{s}} {et~al.}(2012)Vere{\v{s}}, Jedicke, Denneau, Wainscoat,
  Holman, \& Lin}]{verev2012}
Vere{\v{s}}, P., Jedicke, R., Denneau, L., {et~al.} 2012, PASP, 124, 1197

\bibitem[{Virtanen {et~al.}(2016)Virtanen, Poikonen, Säntti, Komulainen,
  Torppa, Granvik, Muinonen, Pentikäinen, Martikainen, Näränen, Lehti, \&
  Flohrer}]{virtanen2016}
Virtanen, J., Poikonen, J., Säntti, T., {et~al.} 2016, AdSpR, 57, 1607

\bibitem[{{Waszczak} {et~al.}(2015){Waszczak}, {Chang}, {Ofek}, {Laher},
  {Masci}, {Levitan}, {Surace}, {Cheng}, {Ip}, {Kinoshita}, {Helou}, {Prince},
  \& {Kulkarni}}]{waszczak2015}
{Waszczak}, A., {Chang}, C.-K., {Ofek}, E.~O., {et~al.} 2015, \aj, 150, 75

\bibitem[{{Xenos} {et~al.}(2026){Xenos}, {Carry}, {Peloton}, {Mahlke},
  {Berthier}, \& {Mattei}}]{xenos2026}
{Xenos}, K.~O., {Carry}, B., {Peloton}, J., {et~al.} 2026, \aap, 713, A45

\bibitem[{Zhang(2004)}]{zhang2004}
Zhang, H. 2004, in Proceedings of the Seventeenth International Florida
  Artificial Intelligence Research Society Conference (FLAIRS 2004), ed.
  V.~Barr \& Z.~Markov (AAAI Press), 562

\end{thebibliography}

\begin{appendix}
\section{Forward-model photometry of moving sources in NISP images}
\label{app:macctrail}

\begin{figure}
  \centering
  \includegraphics[width=\columnwidth]{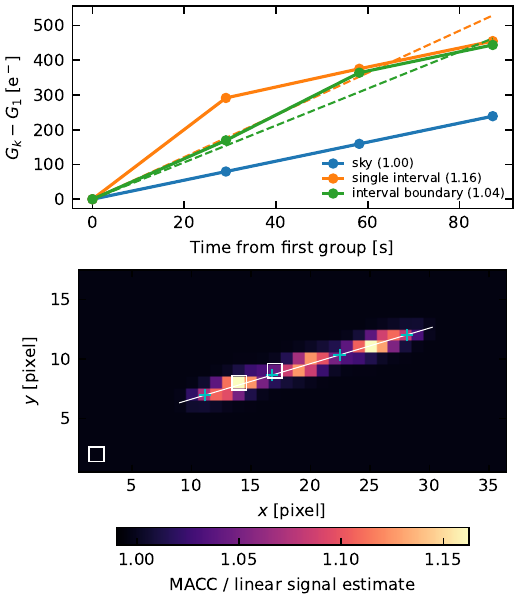}
  \caption{MACC over-read of the trail of 2024~AF$_2$, computed from the fitted
    model.  \emph{Top:} Noise-free group means $G_{k} - G_{1}$ of three pixels
    (squares in the bottom panel): a sky pixel, a trail pixel mostly
    illuminated during a single group interval, and a trail pixel illuminated
    across two intervals.  The dashed lines end at the onboard signal
    estimates, to be compared with the linear estimates $G_{N} - G_{1}$ (last
    points); their ratio is given in the legend.  \emph{Bottom:} Ratio of the onboard
    and linear signal estimates of each pixel, with the source positions at
    the four group mean times (crosses).  The over-read is largest between
    these positions, and is diluted by the sky background.}
  \label{fig:macctrail}
\end{figure}

The NISP detectors \citep{EuclidSkyNISP} are read in multiple accumulated
sampling (MACC) mode, with $N = 4$ groups of 16 frames separated by 4 dropped
frames, and the signal estimated on board for each pixel from its group means
$G_{k}$ is downlinked; individual reads are downlinked for only one science row
per detector (Appendix~\ref{app:hk_rows}).  At high signal, this non-linear $\chi^{2}$
estimator \citep{2016PASP..128j4504K, EU-Cogato} essentially reduces to $(N - 1)$ times
the \emph{quadratic} mean of the group differences $d_{k} = G_{k+1} - G_{k}$,
rather than their arithmetic mean.  For a static source, all $d_{k}$ are
equal up to noise, and both means coincide.  For a moving source, however,
each pixel is only illuminated during part of the ramp, the $d_{k}$ vary
strongly, and the estimate of each pixel along the trail is biased high
by an amount depending on the time spent by the source on the
pixel (Fig.~\ref{fig:macctrail}).  The calibrated (LE2) image of a trail is
thus not flux-conserving, and standard PSF or aperture photometry
systematically overestimates the flux of the moving source.

As a cross-check of the over-read correction of Sect.~\ref{sc:Photometry_NISP}
(Appendix~\ref{app:whole_trails}), SSO trails were also fitted with the Python
package \texttt{macctrail} \citep{Copin-macctrail},\footnote{\url{https://gitlab.euclid-sgs.uk/ycopin/macctrail}}
which fits the LE2 science image, in a region of interest around the predicted
trail, with a full forward model of the observation, computed in three steps:
(i)~the incident flux on each pixel during each of the 76~frames of the ramp,
for a source of flux $f$ moving linearly on the detector between positions
$\vec{z}_{1}$ and $\vec{z}_{2}$ at first and last read, on top of a uniform
sky background $s$; (ii)~the noise-free MACC group means of each pixel; and
(iii)~the onboard signal estimate of each pixel from its group means, with
the MACC parameters, gain, and read-out noise used on board.  Since the NISP
PSF is undersampled, it is described by a circular Moffat profile
\citep{1969A&A.....3..455M} integrated over pixels.  The model parameters
($\vec{z}_{1}$, $\vec{z}_{2}$, $f$, $s$, and the Moffat scale and index) are
adjusted by non-linear least squares, using the LE2 RMS layer as pixel errors,
and their covariance matrix is estimated from the Jacobian of the model at the
solution.  Bad pixels are masked from the LE2 quality layer, except for the
flags set on the trail itself by the onboard and ground-based rejection of
non-stationary signals; cosmic rays are instead rejected a posteriori, by
masking pixels flagged as such \emph{and} deviating by more than $10\,\sigma$
from a first fit.  The AB magnitude follows from the fitted flux and the
photometric zero point of the frame, while the apparent rate of motion and
position angle are derived from $\vec{z}_{1}$ and $\vec{z}_{2}$ through the
LE2 astrometric solution and the read times, with full error propagation.

For comparison, the same fit is performed with a `linear' model, in which the
onboard estimator is replaced by the charge collected between the first and
last groups, $G_{N} - G_{1}$, which is equivalent to standard photometry with
a trail-shaped PSF.  For instance, for 2024~AF$_2$ moving at
218\,arcsec\,h$^{-1}$ (approximately 22~pixels during the ramp), the MACC
fit yields $\JE = 20.51 \pm 0.05$ ($\chi^{2} = 894$ for 916 degrees of
freedom), while the linear model yields a magnitude brighter by
0.17\,mag, i.e., more than 3 times the statistical error.

\section{\label{app:overread}Tests of the NISP over-read correction}

Our correction of the NISP magnitudes for the over-read (Sect.~\ref{sc:Photometry_NISP}) comes from simulated trails, read out through a model of the onboard estimator with no free parameter. We tested it in two ways. On single detector rows, whose individual reads are transmitted, we compared the measured over-read with the simulated one. On whole trails, we compared our correction with fits by \texttt{macctrail}.

\subsection{\label{app:hk_rows}Housekeeping rows}

For one science row of each detector, the spacecraft transmits all 64 reads as housekeeping data. In one exposure, that in \JE in the first dither of visit 66210, the onboard values of this row match the estimator's equation applied to its reads, after fitting an offset and a scale, with an RMS residual of 1.6\,ADU. They match it also in the pixels where the charge arrived most unevenly, in which a linear estimate is off by hundreds of ADU.

We measured these rows at 73 predicted crossings by trails of SSOs with a measured NISP magnitude brighter than 21.5. On visual inspection, 41 crossings show a clean trail: the charge added between successive groups of reads peaks in successive columns, as the trail moves along the row. Of the others, 25 show no trail and 7 look contaminated by a cosmic ray or a static source. At each clean crossing, we computed the onboard and the linear estimates from the reads, summed each over the pixels of the trail, and took the excess $F_\mathrm{est}/F_\mathrm{lin}-1$. We compared it with the excess that our simulation predicts for this crossing from the predicted position and motion and the measured magnitude of the object. The best-fitting scale between the measured and the simulated excess is $0.979\pm0.015$ (bootstrap over object--visit pairs). Other selections of crossings give 0.91, with an automatic selection instead of the visual one, to 1.03, with the contaminated crossings included.

\subsection{\label{app:whole_trails}Whole trails}

We fitted \texttt{macctrail} version 0.3, with its default settings, to cutouts of the LE2 images around the trails of the 41 clean crossings. Each trail was fitted with both the MACC and the linear model of Appendix~\ref{app:macctrail}. The linear fit, like aperture photometry, takes the image at face value, so the magnitude from the MACC fit minus that from the linear fit is the over-read of the whole trail. Both fits finished within our time limit of 15\,min per crossing at 40 crossings, but not at the one whose trail ends on a pixel flagged as a cosmic ray. We kept the 37 crossings where the MACC fit has a reduced $\chi^2$ below 5 ($N_\mathrm{dof}=418$--642), of 28 asteroids in 24 visits, with measured NISP magnitudes of 17.2--21.5. The cutouts of the other three contain a star or another neighbouring source.

For these 37 trails, the whole-trail over-read from \texttt{macctrail} minus our $o$ for the elliptical aperture has a median of $-0.004$\,mag and an RMS of 0.027\,mag, while $o$ itself ranges from 0.07 to 0.32\,mag. Of the 37 differences, 26 are within 0.02\,mag. Part of the scatter is expected, because our $o$ is a mean for the magnitude, speed, and aperture of a measurement, whereas \texttt{macctrail} fits each trail.

Our simulation and \texttt{macctrail} model the same onboard estimator, so this agreement does not test the estimator itself, but the reads of the housekeeping rows do (Appendix~\ref{app:hk_rows}). It shows that our correction, computed in an aperture from simulated trails, agrees with the over-read found by fitting the observed trails. For 2024~AF$_2$ (Fig.~\ref{fig:macctrail}), whose speed lies far outside our grid, the over-read from \texttt{macctrail} is 0.17\,mag, against our 0.21\,mag, computed at the grid's highest speed, 80\,arcsec\,h$^{-1}$. For trails fainter than magnitude 21.5, the correction remains a simulation prediction.

The fits also pass the housekeeping-row test. A fit sees the onboard values of that row, as part of the image, but not its reads. From the fitted trail, we predicted the excess $F_\mathrm{est}/F_\mathrm{lin}-1$ along the row. On the same 37 crossings, the best-fitting scale between the measured excess and this prediction is $0.997\pm0.023$, against $0.984\pm0.016$ for our simulation.
\end{appendix}

\end{document}